\documentclass[11pt]{article}

\usepackage{amsmath,amssymb,amsthm,mathrsfs,mathtools}
\usepackage{geometry}
\title{Operatorial Representations of $\Gamma(s)\zeta(s)$, Path Integrals, and the Berry--Keating Hamiltonian}
\author{Sair E. Arquez M.}
\date{}

\theoremstyle{plain}
\newtheorem{lemma}{Lemma}[section]
\newtheorem{proposition}[lemma]{Proposition}
\theoremstyle{definition}
\newtheorem{definition}[lemma]{Definition}
\newtheorem{example}[lemma]{Example}
\theoremstyle{remark}
\newtheorem{remark}[lemma]{Remark}

\begin{document}

\maketitle

\begin{abstract}
In this work we develop an operatorial representation of structures
involving the product $\Gamma(s)\zeta(s,a)$, and in particular
$\Gamma(s)\zeta(s)$ for $a=1$, based on the Mellin transform of the
evolution generated by a quantum Hamiltonian $\widehat H$. The sum over
the time rescalings $n+a$ produces the Dirichlet series of the Hurwitz
zeta function. The normalized transform equals $\Gamma(s)\zeta(s,a)$
times the identity for every Hamiltonian satisfying the hypotheses, so
it carries no information about $\widehat H$; the unnormalized transform
is proportional to $\zeta(s,a)\,\widehat H^{-s}$ and, when the spectrum
is discrete, its trace is proportional to the product
$\zeta(s,a)\,\zeta_{\widehat H}(s)$.

Each term of the series, indexed by $k$, admits a representation as a
chain of Euclidean kernels and, upon inserting resolutions of the
identity in position and momentum space, a path-integral-type
representation in phase space. The index $k$ labels the term of the
series, whereas $N$ is the number of steps of the discretization. The
limit $N\to\infty$ at fixed $k$ formally leads to the path integral of
the Euclidean kernel, which is the same for all terms up to the factor
$(k+a)^{-s}$.

Three examples are studied. For the free particle, the $k=2$ term is
computed in closed form, and the relation with $\zeta(s,a)$ exists only
through analytic continuation. For the harmonic oscillator, the Mehler
kernel is obtained as the exact limit of the discretized integral, the
spectral gap makes all series and integrals converge, and the spectral
zeta function is $\zeta_{\widehat H}(s)=(\hbar\omega)^{-s}(2^s-1)\zeta(s)$.
For the Berry--Keating dilation Hamiltonian
$\widehat H=(\widehat x\widehat p+\widehat p\widehat x)/2$, the real-time
path integral is exact and concentrates on the classical trajectory, and
the generalized eigenfunctions are the kernels $x^{s-1}$ of the Mellin
transform on the line $\Re(s)=\tfrac12$; its spectrum is continuous and
unbounded from below, so it has no spectral zeta function.

Finally, we analyze the relation with the de Bruijn--Newman heat flow
and with the Hilbert--Pólya program. In all cases, the zeta function
appears through its Dirichlet series or through arithmetic spectra, and
not through its zeros: this work does not prove the existence of an
operator whose spectrum coincides with the nontrivial zeros of the zeta
function. Nevertheless, it establishes a common framework for studying
the relation between Dirichlet series, operator evolution, path
integrals, and spectral structures associated with the Riemann zeta
function.
\end{abstract}

\section{Introduction}

The Hurwitz zeta function is a natural generalization of the Riemann zeta function and plays a fundamental role in complex analysis, analytic number theory, and several areas of mathematical physics. In particular, zeta functions and their generalizations arise naturally in quantum field theory, in the spectral theory of operators, and in the regularization of functional determinants \cite{Elizalde1994,Hawking1977,Kirsten2001}. Its integral representation in terms of the Gamma function and its relation with spectral structures are the starting point of this work.

The Riemann zeta function has occupied a central position in analytic number theory since Riemann's work \cite{Riemann1859}. Initially defined by the Dirichlet series

\begin{equation}\label{z}
\zeta(s)=\sum_{n=1}^{\infty}\frac{1}{n^s},
\qquad
\Re(s)>1,
\end{equation}

this function admits an analytic continuation to the whole complex plane, except for a simple pole at $s=1$ \cite{Titchmarsh,Edwards}. Its zeros are divided into trivial zeros, located at $s=-2,-4,-6,\dots$, and nontrivial zeros, located in the so-called critical strip $0<\Re(s)<1$. The celebrated Riemann hypothesis states that all nontrivial zeros satisfy

\begin{equation}
\Re(s)=\frac12 .
\end{equation}

The study of the distribution of these zeros has generated deep connections with many areas of mathematics and physics. In particular, Montgomery's results on the pair correlation of the zeros, later confirmed numerically by Odlyzko, suggest a close relation between the statistics of the zeros and random matrix theory \cite{Montgomery1973,Odlyzko1987,Dyson1962,Mehta}. These observations have motivated physical interpretations in terms of quantum chaotic systems \cite{Berry1986}.

From the spectral point of view, one of the most influential ideas for approaching this problem is the Hilbert--Pólya conjecture, according to which the nontrivial zeros of the zeta function should correspond to the spectrum of a suitable self-adjoint operator. If such an operator $\widehat T$ existed, its eigenvalues $\gamma_n$ would give the zeros in the form

\begin{equation}
\rho_n=\frac12+i\gamma_n ,
\end{equation}

and self-adjointness would guarantee that the $\gamma_n$ are real, which is precisely what the Riemann hypothesis asserts (Section~\ref{sec:riemann_connections}).

Several research programs have explored this idea from geometric, spectral, and dynamical perspectives \cite{Connes1999}. In particular, Berry and Keating proposed a semiclassical model based on the Hamiltonian

\begin{equation}\label{eq4}
H=\frac12(xp+px),
\end{equation}

which corresponds to the generator of dilations in quantum mechanics \cite{BerryKeating1999,BerryKeating1999b}. This system has remarkable properties: its classical dynamics is associated with scale transformations in phase space and, under certain regularizations of the phase-space domain, it reproduces the leading terms of the counting formula for the Riemann zeros.

On the other hand, several analytic formulations of the zeta function involve integral representations that combine the Gamma function and Mellin transforms. A fundamental identity \cite{Apostol1976} is

\begin{equation}\label{gamazi}
\Gamma(s)\zeta(s)=\int_{0}^{\infty}
\frac{x^{s-1}}{e^x-1}\,dx,
\qquad
\Re(s)>1,
\end{equation}

which appears naturally in many contexts of mathematical physics, including statistical theory, quantum field theory, and spectral analysis \cite{Elizalde1994,Vassilevich2003}. More generally, Mellin transforms of heat kernels lead naturally to spectral zeta functions associated with differential operators \cite{Kirsten2001}.

Given these connections, this work explores an operatorial reinterpretation of expressions involving products of the Gamma function and the zeta function. In particular, we start from Mellin transforms of the evolution generated by a Hamiltonian operator, defined through the spectral functional calculus, and we consider transition amplitudes between quantum states. This leads to expressions in which the sum over integers present in the definition of the zeta function can be interpreted as a superposition of evolutions generated by the Hamiltonian operator.

By discretizing the time evolution and introducing resolutions of the identity in position and momentum space, one obtains a formal representation reminiscent of the construction of Feynman path integrals \cite{FeynmanHibbs,Schulman}. Within this framework we analyze, together with the free particle and the harmonic oscillator, the case in which the Hamiltonian is given by equation (\ref{eq4}), which plays a central role in the Berry--Keating model.

The aim of this work is to examine the formal structures that emerge when these operatorial representations are combined with integral formulations of the zeta function. In particular, we investigate how expressions involving $\Gamma(s)\zeta(s)$ can be reinterpreted in terms of quantum amplitudes and evolutions generated by Hamiltonian operators. Although the present analysis is exploratory, it suggests possible connections between functional representations of the zeta function, the spectral theory of operators, and path-integral formulations of quantum mechanics.

In recent years, new perspectives on the zeros of the zeta function have emerged from evolution equations of diffusive type. A family of entire functions $H_t$, which evolves according to a heat equation, has only real zeros for $t\ge\Lambda$, and the Riemann hypothesis is equivalent to $\Lambda\le0$ \cite{deBruijn1950,Newman1976}. Rodgers and Tao proved that $\Lambda\ge0$ \cite{RodgersTao2020}: if $\Lambda<0$, the dynamics of the zeros under the flow would drive them to a local equilibrium in which they would behave like an arithmetic progression, which is incompatible with the fluctuations of their spacings. In the language of statistical physics, the flow relaxes the zeros toward an ordered, crystal-like configuration. These observations reinforce the idea that the zeta function has a structure that can be described with the tools of mathematical physics, particularly those associated with heat kernels, differential operators, and Mellin transforms. In this context, the operatorial and path-integral-type representations considered in this work can be interpreted as a formal framework for exploring such connections (Section~\ref{sec:heat_flow}).

The paper is organized as follows. Section~\ref{sec:mellin_evolution} studies the Mellin transform of the evolution group and of its Euclidean version. Section~\ref{sec:spectral_zeta} sums over the rescalings $n+a$, obtains the Hurwitz zeta function, and introduces the spectral zeta function. Section~\ref{sec:riemann_connections} analyzes the relation with the Hilbert--Pólya conjecture and the convergence conditions. Sections~\ref{sec:geometric_reduction}, \ref{sec:k_decomposition}, and~\ref{sec:momentum_path_integral} develop the geometric reduction, the decomposition of each term into chains of kernels, and its representation as a phase-space path integral. Sections~\ref{sec:free_k2}, \ref{sec:harmonic_oscillator}, and~\ref{sec:berry_keating} treat the examples of the free particle, the harmonic oscillator, and the Berry--Keating Hamiltonian. Section~\ref{sec:heat_flow} discusses the de Bruijn--Newman heat flow, Section~\ref{sec:future} presents future directions, and Section~\ref{sec:conclusion} summarizes the results.

\section{Mellin transform of the evolution operator}
\label{sec:mellin_evolution}

In this section we study the Mellin transform of the evolution group
generated by a Hamiltonian $\widehat H$. The construction does not
consist in replacing the integration variable of the Gamma function by
an operator. Instead, the spectral functional calculus of $\widehat H$
is applied to a family of evolution operators, and the result is
transformed in the time variable. One thus obtains an identity of the
form
\begin{equation*}
\int_{0}^{\infty}
t^{s-1}\exp\Big[-\frac{i}{\hbar}(n+a)\,t\,\widehat H\Big]\,dt
= e^{-i\pi s/2}\,\Gamma(s)\Big(\frac{\hbar}{n+a}\Big)^{s}\widehat H^{-s},
\end{equation*}
in which $\Gamma(s)$ retains its character as a scalar function and all
the operator structure is contained in the complex power
$\widehat H^{-s}$. This identity connects time evolution, the Mellin
transform, and the complex powers of the Hamiltonian. Moreover, it
allows sums over integer indices to be interpreted as superpositions of
quantum evolutions, which is useful in path-integral formulations and in
spectral interpretations of zeta functions.

The identity above requires specifying in what sense the integrals
converge. The real-time integral is oscillatory: it does not converge
absolutely for any value of $s$, and as an improper integral it
converges only in the strip $0<\Re(s)<1$. For this reason we take as our
starting point the Euclidean version, obtained through a Wick rotation,
which converges for all $\Re(s)>0$, and we obtain the real-time result
as the boundary value of a continuous family of rotations.

\subsection{The Gamma function and the scalar Mellin transform}
\label{subsec:scalar_mellin}

For $s\in\mathbb{C}$ with $\Re(s)>0$, the Gamma function is defined by
Euler's integral
\begin{equation}
\Gamma(s) = \int_{0}^{\infty}z^{\,s-1}e^{-z}\,dz ,
\qquad
\Re(s)>0 .
\label{gamma_def}
\end{equation}
Write $\sigma=\Re(s)$. Since $|z^{s-1}e^{-z}|=z^{\sigma-1}e^{-z}$, on
the interval $(0,1]$ the integrand is bounded by $z^{\sigma-1}$, which
is integrable if and only if $\sigma>0$. On $[1,\infty)$ the function
$z^{\sigma-1}e^{-z/2}$ is bounded by a constant $C_\sigma$, so that
\[
|z^{s-1}e^{-z}|\le C_\sigma\,e^{-z/2},
\qquad z\ge1 .
\]
The integral \eqref{gamma_def} therefore converges absolutely in the
whole half-plane $\Re(s)>0$, where it defines a holomorphic function. We
shall also use the classical fact that $\Gamma$ has no zeros, a
consequence of the reflection formula
$\Gamma(s)\Gamma(1-s)=\pi/\sin(\pi s)$.

For $\mu\in\mathbb{C}\setminus(-\infty,0]$ we use the principal branch
$\mu^{-s}=\exp(-s\operatorname{Log}\mu)$, with $|\arg\mu|<\pi$. With
this convention,
\begin{equation}
|\mu^{-s}|=|\mu|^{-\Re(s)}\,e^{\Im(s)\arg\mu}.
\label{power_modulus}
\end{equation}

These conditions naturally lead us to use the Mellin transform of the exponential.
\begin{lemma}
\label{lem:mellin_scalar}
Let $s\in\mathbb{C}$ with $\sigma=\Re(s)>0$.
\begin{enumerate}
\item[\textup{(a)}] If $\Re(\mu)>0$, then
\begin{equation}
\int_{0}^{\infty}t^{s-1}e^{-\mu t}\,dt=\Gamma(s)\,\mu^{-s},
\label{mellin_complex}
\end{equation}
the integral converges absolutely, and
$|\Gamma(s)\mu^{-s}|\le|\Gamma(s)|\,e^{\pi|\Im(s)|/2}\,|\mu|^{-\sigma}$.

\item[\textup{(b)}] If $\omega>0$ and $0<\sigma<1$, the limit
$\lim_{X\to\infty}\int_{0}^{X}t^{s-1}e^{-i\omega t}\,dt$ exists and
\begin{equation}
\int_{0}^{\infty}
t^{s-1}e^{-i\omega t}\,dt
=
e^{-i\pi s/2}
\Gamma(s)\omega^{-s},
\qquad
\omega>0,\quad 0<\Re(s)<1 .
\label{oscillatory_gamma}
\end{equation}
Moreover, there is a constant $C_s$, independent of $\omega$ and $X$,
such that
\begin{equation}
\Big|\int_{0}^{X}t^{s-1}e^{-i\omega t}\,dt\Big|
\le C_s\,\omega^{-\sigma}
\qquad\text{for all } X>0 .
\label{oscillatory_bound}
\end{equation}
\end{enumerate}
\end{lemma}

\begin{proof}
(a) For $\mu>0$ the change of variable $z=\mu t$ in \eqref{gamma_def}
suffices. For arbitrary $\Re(\mu)>0$, both sides of
\eqref{mellin_complex} are holomorphic functions of $\mu$ in the
half-plane $\Re(\mu)>0$: the right-hand side because of the choice of
the principal branch, and the left-hand side because the integrand is
holomorphic in $\mu$ and dominated by the integrable function
$t^{\sigma-1}e^{-\eta t}$, uniformly in $\Re(\mu)\ge\eta>0$. Since both
sides coincide on the positive real half-axis, the identity principle
implies that they coincide in the whole half-plane. The bound follows
from \eqref{power_modulus}, since $|\arg\mu|<\pi/2$.

(b) Integrating by parts on $[1,X]$,
\[\int_{1}^{X}t^{s-1}e^{-i\omega t}\,dt
= \Big[\frac{i}{\omega}\,t^{s-1}e^{-i\omega t}\Big]_{1}^{X}
-\frac{i(s-1)}{\omega}\int_{1}^{X}t^{s-2}e^{-i\omega t}\,dt .\]
Since $\sigma<1$, the boundary term at $X$ tends to zero, and since
$\sigma-2<-1$, the last integral converges absolutely as $X\to\infty$;
hence the limit exists. To evaluate it, we apply Cauchy's theorem to
$z^{s-1}e^{-i\omega z}$ on the boundary of the sector
$\{re^{i\phi}:\ \delta\le r\le X,\ -\pi/2\le\phi\le0\}$, where
$|e^{-i\omega z}|=e^{\omega r\sin\phi}\le1$. On the arc $r=X$, Jordan's
inequality, $\sin\phi'\ge2\phi'/\pi$ for $\phi'\in[0,\pi/2]$, gives
\[ \Big|\int_{\text{arc}}z^{s-1}e^{-i\omega z}\,dz\Big|
\le X^{\sigma}e^{\pi|\Im(s)|/2}\int_{0}^{\pi/2}e^{-\omega X\sin\phi'}\,d\phi'
\le \frac{\pi\,e^{\pi|\Im(s)|/2}}{2\omega}\,X^{\sigma-1}
\xrightarrow[X\to\infty]{}0 ,
\]
and on the arc $r=\delta$ the contribution is at most
$\tfrac{\pi}{2}e^{\pi|\Im(s)|/2}\delta^{\sigma}\to0$. Consequently, the
integral over the positive real half-axis coincides with the integral
over the half-line $z=e^{-i\pi/2}y$, $y>0$:
\[\int_{0}^{\infty}t^{s-1}e^{-i\omega t}\,dt
= \int_{0}^{\infty}\big(e^{-i\pi/2}y\big)^{s-1}e^{-\omega y}\,e^{-i\pi/2}\,dy
= e^{-i\pi s/2}\,\Gamma(s)\,\omega^{-s}.\]
Finally, the function $F(Y)=\int_{0}^{Y}u^{s-1}e^{-iu}\,du$ is
continuous on $[0,\infty)$ and has a finite limit as $Y\to\infty$, so
that $C_s=\sup_{Y>0}|F(Y)|<\infty$. The change $u=\omega t$ gives
$\int_{0}^{X}t^{s-1}e^{-i\omega t}\,dt=\omega^{-s}F(\omega X)$, from
which \eqref{oscillatory_bound} follows.
\end{proof}

\subsection{Spectral hypotheses and complex powers of the Hamiltonian}
\label{subsec:operator_gamma}

Let $\mathcal{H}$ be a complex Hilbert space and let $\widehat H$ be a
densely defined self-adjoint operator on $\mathcal{H}$, with spectral
measure $E$:
\begin{equation}
\widehat H
=
\int_{\sigma(\widehat H)}
\lambda\,dE(\lambda).
\label{spectral_H}
\end{equation}
For $\varphi,\psi\in\mathcal{H}$ we write
$\mu_{\varphi,\psi}(\cdot)=\langle\varphi,E(\cdot)\psi\rangle$, a
complex measure of total variation at most $\|\varphi\|\,\|\psi\|$, and
$\mu_\psi=\mu_{\psi,\psi}$, which is a positive measure with
$\mu_\psi(\mathbb{R})=\|\psi\|^{2}$. In the rest of the section we
assume:
\begin{enumerate}
\item[\textup{(H1)}] $\widehat H\ge0$, that is,
$\sigma(\widehat H)\subset[0,\infty)$;
\item[\textup{(H2)}] $\ker\widehat H=\{0\}$, or equivalently,
$E(\{0\})=0$.
\end{enumerate}
Both hypotheses are necessary for what follows. If $\widehat H$ had
negative spectrum, the time integral corresponding to $\lambda<0$ would
produce the phase $e^{+i\pi s/2}$ instead of $e^{-i\pi s/2}$, and the
result would not be proportional to a power of $\widehat H$. For
$\lambda=0$, the time integral diverges. The hypotheses hold, for
example, for the free particle (Example~\ref{ex:free_particle}) and for
every Hamiltonian with $\inf\sigma(\widehat H)>0$, such as the harmonic
oscillator. If $\widehat H$ is only bounded from below, it suffices to
add a constant to it, which amounts to redefining the origin of
energies; if it has a ground state of zero energy, it suffices to
restrict to the orthogonal complement of $\ker\widehat H$. A useful definition is now introduced for the case of complex powers.

\begin{definition}

\label{def:complex_powers}
Under (H1)--(H2), for $s\in\mathbb{C}$ we define
\begin{equation}
\widehat H^{-s}=\int_{(0,\infty)}\lambda^{-s}\,dE(\lambda),
\qquad
D(\widehat H^{-s})
=\Big\{\psi\in\mathcal{H}:\
\int_{(0,\infty)}\lambda^{-2\Re(s)}\,d\mu_\psi(\lambda)<\infty\Big\},
\label{complex_power}
\end{equation}
where $\lambda^{-s}=e^{-s\ln\lambda}$ for $\lambda>0$.
\end{definition}

By the functional calculus, $\widehat H^{-s}$ is a normal, closed, and
densely defined operator: its domain contains the union of the subspaces
$E([1/k,k])\mathcal{H}$, $k\in\mathbb{N}$, which is dense by (H2).
Spectral cutoffs are needed both near zero and at high energies: the
union of the subspaces $E([1/k,\infty))\mathcal H$ is not contained, in
general, in $D(\widehat H^{-s})$ when $\Re(s)<0$ and $\widehat H$ is
unbounded from above.
Since $|\lambda^{-s}|=\lambda^{-\Re(s)}$, the domain depends only on
$\Re(s)$ and
$\|\widehat H^{-s}\psi\|^{2}=\int\lambda^{-2\Re(s)}\,d\mu_\psi(\lambda)$.
If $\Re(s)>0$, the operator $\widehat H^{-s}$ is bounded if and only if
$E_0=\inf\sigma(\widehat H)>0$, in which case
$\|\widehat H^{-s}\|=E_0^{-\Re(s)}$. When the spectrum extends down to
zero, $\widehat H^{-s}$ is unbounded, and all the identities that follow
must be read on its domain.

\subsection{Mellin transform of the evolution group}
\label{subsec:mellin_evolution}

Fix $a>0$. For $n\in\mathbb{N}_0=\{0,1,2,\dots\}$ and $t>0$ we define
the operator
\begin{equation}
\widehat Z_n(t) \equiv\frac{i}{\hbar}(n+a)\,t\,\widehat H ,
\qquad
D\big(\widehat Z_n(t)\big)=D(\widehat H).
\label{operator_substitution}
\end{equation}
This definition constructs a new operator from $\widehat H$; it is not a
scalar change of variable inside the integral \eqref{gamma_def}. Since
$\widehat H$ is self-adjoint, $\widehat Z_n(t)$ is skew-adjoint and, by
Stone's theorem,
\begin{equation}
\widehat U_n(t)
\equiv
e^{-\widehat Z_n(t)}
= \exp\Big[-\frac{i}{\hbar}(n+a)\,t\,\widehat H\Big]
= \widehat U\big((n+a)t\big),
\qquad
\widehat U(t)=e^{-it\widehat H/\hbar},
\label{operator_evolution}
\end{equation}
is unitary. Here $t\mapsto\widehat U(t)$, $t\in\mathbb{R}$, is the
strongly continuous unitary group generated by $\widehat H$, so that
$\widehat U_n(t)$ is the evolution over a time interval of length
$(n+a)t$. By the functional calculus,
\begin{equation}
\widehat U_n(t)
= \int_{\sigma(\widehat H)}\exp\Big[-\frac{i}{\hbar}(n+a)\lambda t\Big]\,dE(\lambda).
\label{spectral_exponential}
\end{equation}

To control convergence we also introduce the rotated family
\begin{equation}
\widehat U^{(\theta)}_n(t)
=\exp\Big[-\frac{i}{\hbar}\,e^{-i\theta}(n+a)\,t\,\widehat H\Big],
\qquad
0\le\theta\le\frac{\pi}{2},
\label{rotated_evolution}
\end{equation}
which corresponds to replacing $t$ by $te^{-i\theta}$. For $\theta=0$
one recovers $\widehat U_n(t)$, and for $\theta=\pi/2$ one obtains the
Euclidean semigroup $e^{-(n+a)t\widehat H/\hbar}$; that is,
$\theta=\pi/2$ implements the Wick rotation $t\mapsto-it$. Since
$\Re(ie^{-i\theta})=\sin\theta\ge0$ and $\widehat H\ge0$, each
$\widehat U^{(\theta)}_n(t)$ is a contraction, and the function
$t\mapsto t^{s-1}\widehat U^{(\theta)}_n(t)\psi$ is continuous on
$(0,\infty)$ for every $\psi\in\mathcal{H}$. The integrals over compact
intervals $[\delta,R]\subset(0,\infty)$ are therefore well defined as
$\mathcal{H}$-valued Riemann integrals, and they define bounded
operators.

\begin{definition}
\label{def:mellin_transforms}
Let $\Re(s)>0$ and $0\le\theta\le\pi/2$. We define
\begin{equation}
\widehat{\mathcal G}^{(\theta)}_n(s)\psi
=
\lim_{\substack{\delta\to0^+\\ R\to\infty}}
\int_{\delta}^{R}t^{s-1}\,\widehat U^{(\theta)}_n(t)\psi\,dt ,
\label{rotated_mellin}
\end{equation}
with the limit taken in the norm of $\mathcal{H}$, on the domain formed
by the vectors $\psi$ for which the limit exists. The Euclidean
transform is
$\widehat{\mathcal G}^{\mathrm{E}}_n(s)=\widehat{\mathcal G}^{(\pi/2)}_n(s)$,
and the real-time transform is defined as the boundary value
\begin{equation}
\widehat{\mathcal G}_{n}(s)\psi
= \int_{0}^{\infty}
t^{s-1}
\exp\Big[-\frac{i}{\hbar}(n+a)\,t\,\widehat H\Big]\psi\,dt
\;:=\;
\lim_{\theta\to0^+}\widehat{\mathcal G}^{(\theta)}_n(s)\psi .
\label{operator_mellin}
\end{equation}
\end{definition}

Definition \eqref{operator_mellin} gives a precise meaning to the
real-time transform. Proposition~\ref{prop:real_time} shows that, in the
strip $0<\Re(s)<1$, where the improper integral ($\theta=0$ in
\eqref{rotated_mellin}) converges, both definitions agree. Euclidean and rotated transforms can now be performed.
\begin{proposition}
\label{prop:euclidean}
Assume \textup{(H1)}--\textup{(H2)} and let $\Re(s)>0$ and
$0<\theta\le\pi/2$. The limit \eqref{rotated_mellin} exists if and only
if $\psi\in D(\widehat H^{-s})$, and in that case
\begin{equation}
\widehat{\mathcal G}^{(\theta)}_n(s)\psi
=
e^{-i(\frac{\pi}{2}-\theta)s}\,
\Gamma(s)\Big(\frac{\hbar}{n+a}\Big)^{s}\widehat H^{-s}\psi .
\label{rotated_result}
\end{equation}
In particular, for $\theta=\pi/2$,
\begin{equation}
\widehat{\mathcal G}^{\mathrm{E}}_n(s)
=
\int_{0}^{\infty}\tau^{s-1}e^{-(n+a)\tau\widehat H/\hbar}\,d\tau
=
\Gamma(s)\Big(\frac{\hbar}{n+a}\Big)^{s}\widehat H^{-s}.
\label{euclidean_result}
\end{equation}
\end{proposition}

\begin{proof}
Let $\mu_\theta(\lambda)=ie^{-i\theta}(n+a)\lambda/\hbar$, so that
$\widehat U^{(\theta)}_n(t)=\int e^{-\mu_\theta(\lambda)t}\,dE(\lambda)$.
For $\varphi,\psi\in\mathcal{H}$, the function
$(t,\lambda)\mapsto t^{s-1}e^{-\mu_\theta(\lambda)t}$ is bounded in
modulus by $t^{\sigma-1}$, which is integrable on $[\delta,R]$, and the
measure $\mu_{\varphi,\psi}$ has finite total variation. Fubini's
theorem then allows the integrals to be interchanged:
\[
\Big\langle\varphi,\int_{\delta}^{R}t^{s-1}\widehat U^{(\theta)}_n(t)\psi\,dt\Big\rangle
= \int_{(0,\infty)}f_{\delta,R}(\lambda)\,d\mu_{\varphi,\psi}(\lambda),
\qquad
f_{\delta,R}(\lambda)=\int_{\delta}^{R}t^{s-1}e^{-\mu_\theta(\lambda)t}\,dt .
\]
That is, the truncated integral is the bounded operator
$f_{\delta,R}(\widehat H)$, and \eqref{rotated_mellin} takes the
spectral form
\begin{equation}
\widehat{\mathcal G}^{(\theta)}_n(s)
=
\lim_{\substack{\delta\to0^+\\ R\to\infty}}
\int_{(0,\infty)}
\Big[\int_{\delta}^{R}t^{s-1}e^{-\mu_\theta(\lambda)t}\,dt\Big]
dE(\lambda),
\label{spectral_mellin}
\end{equation}
which is the rigorous version of the interchange between the time
integration and the spectral integral.

For $\lambda>0$ one has
$\Re\mu_\theta(\lambda)=\sin\theta\,(n+a)\lambda/\hbar>0$ and
$\arg\mu_\theta(\lambda)=\pi/2-\theta$. By
Lemma~\ref{lem:mellin_scalar}(a),
\[
f_{\delta,R}(\lambda)
\longrightarrow
\Gamma(s)\,\mu_\theta(\lambda)^{-s}
=e^{-i(\frac{\pi}{2}-\theta)s}\,\Gamma(s)\Big(\frac{\hbar}{(n+a)\lambda}\Big)^{s},
\]
and moreover
\[
|f_{\delta,R}(\lambda)|
\le
\int_{0}^{\infty}t^{\sigma-1}e^{-\Re\mu_\theta(\lambda)t}\,dt
=\Gamma(\sigma)\Big(\frac{\hbar}{\sin\theta\,(n+a)\lambda}\Big)^{\sigma}.
\]
If $\psi\in D(\widehat H^{-s})$, the function $\lambda^{-2\sigma}$ is
$\mu_\psi$-integrable and, by dominated convergence,
\[
\big\|f_{\delta,R}(\widehat H)\psi-\Gamma(s)\,\mu_\theta(\widehat H)^{-s}\psi\big\|^{2}
=\int_{(0,\infty)}
\big|f_{\delta,R}(\lambda)-\Gamma(s)\,\mu_\theta(\lambda)^{-s}\big|^{2}
\,d\mu_\psi(\lambda)
\longrightarrow0 ,
\]
which proves \eqref{rotated_result}. Conversely, if the limit exists for
some $\psi$, the norms
$\|f_{\delta,R}(\widehat H)\psi\|^{2}=\int|f_{\delta,R}|^{2}\,d\mu_\psi$
remain bounded along a sequence $\delta_k\to0^+$, $R_k\to\infty$, and
Fatou's lemma gives
\[
\int_{(0,\infty)}|\Gamma(s)|^{2}\,\big|\mu_\theta(\lambda)^{-s}\big|^{2}\,
d\mu_\psi(\lambda)<\infty .
\]
Since $\Gamma(s)\neq0$ and
$|\mu_\theta(\lambda)^{-s}|
=e^{(\frac{\pi}{2}-\theta)\Im(s)}\big((n+a)\lambda/\hbar\big)^{-\sigma}$,
this implies $\psi\in D(\widehat H^{-s})$.
\end{proof}

For the real-time transform, the following proposition can be used.
\begin{proposition}
\label{prop:real_time}
Assume \textup{(H1)}--\textup{(H2)} and let $\Re(s)>0$.
\begin{enumerate}
\item[\textup{(a)}] The limit \eqref{operator_mellin} exists exactly
for $\psi\in D(\widehat H^{-s})$, and
\begin{equation}
\widehat{\mathcal G}_{n}(s)
=e^{-i\pi s/2}
\Gamma(s)
\left(
\frac{\hbar}{n+a}
\right)^s
\widehat H^{-s}.
\label{operator_gamma_result}
\end{equation}

\item[\textup{(b)}] If moreover $0<\Re(s)<1$, the improper real-time
integral, that is, \eqref{rotated_mellin} with $\theta=0$, exists if
and only if $\psi\in D(\widehat H^{-s})$, and it coincides with
\eqref{operator_gamma_result}.
\end{enumerate}
\end{proposition}

\begin{proof}
(a) By Proposition~\ref{prop:euclidean}, for every
$\theta\in(0,\pi/2]$ the operator $\widehat{\mathcal G}^{(\theta)}_n(s)$
has domain $D(\widehat H^{-s})$ and equals
$e^{-i(\frac{\pi}{2}-\theta)s}$ times an operator independent of
$\theta$. The scalar factor tends to $e^{-i\pi s/2}$ as
$\theta\to0^+$.

(b) With $\theta=0$ one has $\mu_0(\lambda)=i\omega$, where
\begin{equation}
\omega=
\frac{(n+a)\lambda}{\hbar}.
\label{omega_definition}
\end{equation}
The Fubini argument of the previous proof applies without changes,
because $|t^{s-1}e^{-i\omega t}|=t^{\sigma-1}$. By
Lemma~\ref{lem:mellin_scalar}(b), for each $\lambda>0$,
\begin{equation}
\int_{0}^{\infty}
t^{s-1}
\exp\Big(-\frac{i}{\hbar}(n+a)\lambda t\Big)\,dt
=
e^{-i\pi s/2}
\Gamma(s)
\Big(\frac{\hbar}{(n+a)\lambda}\Big)^{s},
\label{scalar_mellin_result}
\end{equation}
and, by \eqref{oscillatory_bound}, for $\delta\le1$,
\[
|f_{\delta,R}(\lambda)|
\le
\Big|\int_{0}^{R}t^{s-1}e^{-i\omega t}\,dt\Big|
+\int_{0}^{\delta}t^{\sigma-1}\,dt
\le
C_s\Big(\frac{\hbar}{(n+a)\lambda}\Big)^{\sigma}+\frac{1}{\sigma}.
\]
Since the measure $\mu_\psi$ is finite, the right-hand side is square
$\mu_\psi$-integrable for $\psi\in D(\widehat H^{-s})$, and the rest of
the proof, including the converse, is identical to that of
Proposition~\ref{prop:euclidean}.
\end{proof}

\begin{remark}[Feynman's $i\varepsilon$ prescription]
\label{rem:feynman_ieps}
The same boundary value is obtained with the usual prescription
$\widehat H\to\widehat H-i\varepsilon$, $\varepsilon>0$. In that case
the integrand decays as $e^{-(n+a)\varepsilon t/\hbar}$, the integral
converges absolutely in norm for all $\Re(s)>0$, and
Lemma~\ref{lem:mellin_scalar}(a) gives
\[
\int_{0}^{\infty}t^{s-1}
\exp\Big[-\frac{i}{\hbar}(n+a)\,t\,\big(\widehat H-i\varepsilon\big)\Big]\,dt
=
\Gamma(s)\Big(\frac{\hbar}{n+a}\Big)^{s}\big(\varepsilon+i\widehat H\big)^{-s},
\]
which is a bounded operator for each $\varepsilon>0$. Since
$|(\varepsilon+i\lambda)^{-s}|\le e^{\pi|\Im(s)|/2}\lambda^{-\Re(s)}$ and
$(\varepsilon+i\lambda)^{-s}\to e^{-i\pi s/2}\lambda^{-s}$ for each
$\lambda>0$, dominated convergence reproduces
\eqref{operator_gamma_result} on $D(\widehat H^{-s})$ in the limit
$\varepsilon\to0^+$.
\end{remark}

\begin{remark}[Structure of the result]
\label{rem:structure}
The Gamma function has not been redefined as an operator: $\Gamma(s)$
remains the usual scalar function, and the operator structure appears
only through $\widehat H^{-s}$. Schematically,
\[
\widehat{\mathcal G}_{n}(s)\;\propto\;\Gamma(s)\,\widehat H^{-s},
\]
where the phase $e^{-i\pi s/2}$ encodes the real-time evolution (and is
absent in the Euclidean version) and the factor $(\hbar/(n+a))^{s}$
sets the scale. The dependence on $n$ is a simple rescaling: the change
$t\mapsto t/(n+a)$ shows that
\[
\widehat{\mathcal G}_{n}(s)=(n+a)^{-s}\,\widehat{\mathcal G}(s),
\qquad
\widehat{\mathcal G}(s)
=\int_{0}^{\infty}t^{s-1}\,\widehat U(t)\,dt
=e^{-i\pi s/2}\,\Gamma(s)\,\hbar^{s}\,\widehat H^{-s},
\]
with the integral understood in the sense of \eqref{operator_mellin}.
Thus, a sum over $n$ is a superposition of evolutions over the intervals
$(n+a)t$. Finally, the dimensions are consistent: $\hbar/\lambda$ has
dimensions of time, so that $(\hbar/((n+a)\lambda))^{s}$ has dimensions
of $[\text{time}]^{s}$, like $t^{s-1}\,dt$.
\end{remark}

\subsection{Matrix elements in the position representation}
\label{subsec:matrix_elements}

Suppose now that $\mathcal{H}=L^{2}(\mathbb{R}^{d})$ and denote by
$|q\rangle$ the generalized eigenstates of the position operator. These
states do not belong to $\mathcal{H}$, so the symbol
$\langle q_f|\widehat A|q_0\rangle$ must be understood as the integral
kernel of the operator $\widehat A$, in general a distribution, defined
by
\begin{equation}
\langle\varphi,\widehat A\psi\rangle
=
\int\!\!\int
\overline{\varphi(q_f)}\,\langle q_f|\widehat A|q_0\rangle\,\psi(q_0)
\,dq_0\,dq_f
\label{kernel_definition}
\end{equation}
for $\varphi,\psi$ in a suitable dense subspace. By the Schwartz kernel
theorem, every bounded operator on $L^{2}(\mathbb{R}^{d})$ has a kernel
in $\mathcal{S}'(\mathbb{R}^{2d})$; in particular, if
$\inf\sigma(\widehat H)>0$, the kernel of $\widehat H^{-s}$ exists for
all $\Re(s)>0$. If the spectrum extends down to zero, the existence of
the kernel must be checked case by case and may impose additional
restrictions on $s$.

The identity operator has kernel
$\langle q_f|q_0\rangle=\delta(q_f-q_0)$. Since $\Gamma(s)$ is a scalar,
\begin{equation}
\langle q_f|\,\Gamma(s)\mathbf{1}\,|q_0\rangle
=
\Gamma(s)\langle q_f|q_0\rangle
=
\Gamma(s)\delta(q_f-q_0),
\label{gamma_matrix_element}
\end{equation}
so the Gamma function by itself produces no transition amplitude
between distinct positions. The dynamical structure comes entirely from
$\widehat H^{-s}$. By \eqref{operator_gamma_result} and
\eqref{euclidean_result}, whenever the kernel of $\widehat H^{-s}$
exists,
\begin{align}
\langle q_f|
\widehat{\mathcal G}_{n}(s)
|q_0\rangle
&=
e^{-i\pi s/2}
\Gamma(s)
\Big(\frac{\hbar}{n+a}\Big)^{s}
\langle q_f|\widehat H^{-s}|q_0\rangle ,
\label{gamma_transition_amplitude}
\\
\langle q_f|
\widehat{\mathcal G}^{\mathrm{E}}_{n}(s)
|q_0\rangle
&=
\Gamma(s)
\Big(\frac{\hbar}{n+a}\Big)^{s}
\langle q_f|\widehat H^{-s}|q_0\rangle .
\label{gamma_transition_amplitude_E}
\end{align}
Formally, the left-hand side of \eqref{gamma_transition_amplitude} is
the Mellin transform, in the variable $t$, of the propagator
$K(q_f,q_0;T)=\langle q_f|e^{-iT\widehat H/\hbar}|q_0\rangle$ evaluated
at $T=(n+a)t$. This expression thus establishes the link between the
Mellin transform of the propagator, the Gamma function, and the complex
powers of the Hamiltonian. The following example verifies the identity
explicitly and shows the role of the domain conditions.

\begin{example}[Free particle in one dimension]
\label{ex:free_particle}
Let $\widehat H=\hat p^{2}/2m$ on $L^{2}(\mathbb{R})$. Its spectrum is
$[0,\infty)$ and $\ker\widehat H=\{0\}$, so (H1)--(H2) hold, but
$\widehat H^{-s}$ is unbounded for $\Re(s)>0$. In the momentum
representation, $\widehat H^{-s}$ acts by multiplication by
$(p^{2}/2m)^{-s}=(2m)^{s}|p|^{-2s}$, so that, with $x=q_f-q_0$,
\[
\langle q_f|\widehat H^{-s}|q_0\rangle
=
(2m)^{s}\int_{-\infty}^{\infty}|p|^{-2s}\,e^{ipx/\hbar}\,
\frac{dp}{2\pi\hbar}.
\]
The integrand is locally integrable at $p=0$ if and only if
$\Re(s)<1/2$, and for $0<\Re(s)<1/2$ and $x\neq0$ the integral converges
as an improper oscillatory integral. Using the formula
$\int_{0}^{\infty}p^{\nu-1}\cos(kp)\,dp=\Gamma(\nu)\cos(\pi\nu/2)\,k^{-\nu}$,
valid for $0<\Re(\nu)<1$ and $k>0$, with $\nu=1-2s$, and then the
duplication and reflection formulas for $\Gamma$, one obtains
\begin{equation}
\langle q_f|\widehat H^{-s}|q_0\rangle
=
\Big(\frac{m}{2\hbar^{2}}\Big)^{s}
\frac{\Gamma(\frac12-s)}{\sqrt{\pi}\,\Gamma(s)}\,
|q_f-q_0|^{2s-1},
\qquad
0<\Re(s)<\tfrac12 .
\label{free_kernel}
\end{equation}
This kernel represents $\widehat H^{-s}$ in the sense of
\eqref{kernel_definition}, for example on the dense subspace of the
$\psi$ whose Fourier transform is smooth and compactly supported in
$\mathbb{R}\setminus\{0\}$, which is contained in $D(\widehat H^{-s})$.
Substituting \eqref{free_kernel} into \eqref{gamma_transition_amplitude},
the factor $\Gamma(s)$ cancels:
\begin{equation}
\langle q_f|\widehat{\mathcal G}_{n}(s)|q_0\rangle
=
e^{-i\pi s/2}
\Big(\frac{m}{2(n+a)\hbar}\Big)^{s}
\frac{\Gamma(\frac12-s)}{\sqrt{\pi}}\,
|q_f-q_0|^{2s-1}.
\label{free_mellin_kernel}
\end{equation}
The same result is obtained directly from the free propagator
\[
K(q_f,q_0;T)
=
\Big(\frac{m}{2\pi i\hbar T}\Big)^{1/2}
\exp\Big[\frac{im(q_f-q_0)^{2}}{2\hbar T}\Big].
\]
With $T=(n+a)t$ and the change $u=1/t$, the Mellin transform reduces to
$\int_{0}^{\infty}u^{\nu-1}e^{icu}\,du$, with $\nu=\frac12-s$ and
$c=m(q_f-q_0)^{2}/2\hbar(n+a)$. This integral equals
$e^{i\pi\nu/2}\Gamma(\nu)c^{-\nu}$ for $0<\Re(\nu)<1$, which is proved
like Lemma~\ref{lem:mellin_scalar}(b), rotating toward the upper
half-plane. The result reproduces \eqref{free_mellin_kernel}, including
the phase, since $i^{-1/2}e^{i\pi(\frac12-s)/2}=e^{-i\pi s/2}$.

The example illustrates two general facts. First, the domain conditions
effectively restrict the admissible values of $s$: here
$0<\Re(s)<1/2$, a narrower strip than the strip $0<\Re(s)<1$ of
Lemma~\ref{lem:mellin_scalar}. Second, the pole of $\Gamma(\frac12-s)$
at $s=1/2$ reflects the infrared divergence associated with the edge
$\lambda=0$ of the spectrum; outside that strip, the kernel can only be
defined by analytic continuation in $s$.
\end{example}

\begin{remark}[Sum over $n$ and the Hurwitz zeta function]
\label{rem:hurwitz}
Let $\zeta(s,a)=\sum_{n=0}^{\infty}(n+a)^{-s}$ be the Hurwitz zeta
function, which converges absolutely for $\Re(s)>1$. By
\eqref{euclidean_result}, for $\psi\in D(\widehat H^{-s})$ and
$\Re(s)>1$, the series $\sum_{n\ge0}\widehat{\mathcal G}^{\mathrm{E}}_n(s)\psi$
converges absolutely and
\begin{equation}
\sum_{n=0}^{\infty}\widehat{\mathcal G}^{\mathrm{E}}_n(s)
=
\Gamma(s)\,\zeta(s,a)\,\hbar^{s}\,\widehat H^{-s},
\qquad
\Re(s)>1 .
\label{hurwitz_sum}
\end{equation}
On the time side, the sum of the semigroups is a geometric series,
\[
\sum_{n=0}^{\infty}e^{-(n+a)\tau\widehat H/\hbar}
=
e^{-a\tau\widehat H/\hbar}\big(\mathbf{1}-e^{-\tau\widehat H/\hbar}\big)^{-1},
\]
so that \eqref{hurwitz_sum} is the spectral version of the integral
representation
\[
\Gamma(s)\,\zeta(s,a)=\int_{0}^{\infty}\frac{x^{s-1}e^{-ax}}{1-e^{-x}}\,dx ,
\qquad \Re(s)>1,
\]
applied with $x=\tau\lambda/\hbar$ to each $\lambda>0$. The same
identity holds for the rotated family with $0<\theta\le\pi/2$, with the
additional factor $e^{-i(\frac{\pi}{2}-\theta)s}$, and in the limit
$\theta\to0^+$ for the real-time transform, with the factor
$e^{-i\pi s/2}$.

By contrast, the unregularized improper real-time integral
(Proposition~\ref{prop:real_time}(b)) exists only for $0<\Re(s)<1$, a
strip disjoint from the region $\Re(s)>1$ where the sum over $n$
converges. For this reason, the sum over $n$ must be carried out in the
Euclidean or rotated version, and the real-time result must be
understood as a boundary value or as an analytic continuation in $s$.
This is the starting point of the next section.
\end{remark}

\section{Spectral evaluation of the operatorial representation and emergence of the zeta function}
\label{sec:spectral_zeta}

In this section we sum over $n$ the Mellin transform of the evolution
group studied in Section~\ref{sec:mellin_evolution} and identify the
zeta functions that arise. We keep hypotheses
\textup{(H1)}--\textup{(H2)} and the notation of that section. In
particular, $\Gamma(s)$ remains a scalar function of the complex
variable $s$, and the whole operator structure comes from the
functional calculus of $\widehat H$.

Two objects must be distinguished: the transform
$\widehat{\mathcal G}_n(s)$ of the previous section and the normalized
transform, obtained by multiplying it by the complex power
$(\frac{i}{\hbar}\widehat H)^{s}$. The normalized transform equals
$\Gamma(s)(n+a)^{-s}\mathbf 1$ for every Hamiltonian satisfying the
hypotheses, so its sum over $n$ yields $\Gamma(s)\zeta(s,a)\mathbf 1$,
with no information about $\widehat H$. The unnormalized transform, by
contrast, retains the spectral dependence: its sum over $n$ is
proportional to $\zeta(s,a)\,\widehat H^{-s}$ and, when the spectrum is
discrete, its trace is proportional to the product
$\zeta(s,a)\,\zeta_{\widehat H}(s)$ of the Hurwitz zeta function and the
spectral zeta function of $\widehat H$.

\subsection{Normalized transform}
\label{subsec:spectral_representation}
\label{subsec:complex_powers}

By Definition~\ref{def:complex_powers}, for every $s\in\mathbb{C}$ the
power $\widehat H^{s}=\widehat H^{-(-s)}$ is defined, with domain
\[
D(\widehat H^{s})
=\Big\{\psi\in\mathcal H:\
\int_{(0,\infty)}\lambda^{2\Re(s)}\,d\mu_\psi(\lambda)<\infty\Big\}.
\]
Likewise, with the principal branch of the logarithm one defines
\begin{equation}
\left(\frac{i}{\hbar}\widehat H\right)^s
=
\int_{(0,\infty)}
\left(\frac{i\lambda}{\hbar}\right)^s
dE(\lambda)
=
e^{i\pi s/2}\,\hbar^{-s}\,\widehat H^{s},
\label{iH_complex_power}
\end{equation}
since $\operatorname{Log}(i\lambda/\hbar)=\ln(\lambda/\hbar)+i\pi/2$ for
$\lambda>0$. The phase $e^{i\pi s/2}$ depends on this choice: with
$\arg i=\pi/2+2\pi k$ an additional factor $e^{2\pi iks}$ would appear,
and the cancellation of phases in Proposition~\ref{prop:normalized}
would no longer be exact.

\begin{definition}[Normalized transform]
\label{def:normalized}
For $\Re(s)>0$ and $n\in\mathbb N_0$ we define
\begin{equation}
\widehat{\mathcal G}^{\mathrm N}_n(s)
=
\left(\frac{i}{\hbar}\widehat H\right)^{s}
\widehat{\mathcal G}_n(s),
\label{normalized_definition}
\end{equation}
where $\widehat{\mathcal G}_n(s)$ is the real-time transform
\eqref{operator_mellin}, with domain
$\{\psi\in D(\widehat{\mathcal G}_n(s)):\
\widehat{\mathcal G}_n(s)\psi\in D(\widehat H^{s})\}$. In the position
representation, its kernel is
\begin{equation}
\mathcal{G}^{\mathrm N}_{n}(s;q_f,q_0)
=
\left\langle q_f \middle|
\left(\frac{i}{\hbar}\widehat{H}\right)^s
\int_{0}^{\infty}
t^{s-1}
\exp\!\left[
-\frac{i}{\hbar}(n+a)\,t\,\widehat{H}
\right]
dt
\middle|q_0\right\rangle ,
\label{initial_expression}
\end{equation}
understood in the sense of \eqref{kernel_definition}, and the sum over
$n$ defines
\begin{equation}
\mathcal{G}^{\mathrm N}(s;q_f,q_0)
=
\sum_{n=0}^{\infty}
\mathcal{G}^{\mathrm N}_{n}(s;q_f,q_0),
\label{zeta_operator_initial}
\end{equation}
whenever the series converges.
\end{definition}

The prefactor $(\frac{i}{\hbar}\widehat H)^{s}$ has dimensions of
$[\text{time}]^{-s}$ and compensates those of $\widehat{\mathcal G}_n(s)$,
so that $\widehat{\mathcal G}^{\mathrm N}_n(s)$ is dimensionless. Note
that \eqref{initial_expression} is not the kernel
\eqref{gamma_transition_amplitude} of $\widehat{\mathcal G}_n(s)$, but
that of its product with the prefactor.

\begin{proposition}
\label{prop:normalized}
Assume \textup{(H1)}--\textup{(H2)} and let $\Re(s)>0$ and
$n\in\mathbb N_0$. Then
$D\big(\widehat{\mathcal G}^{\mathrm N}_n(s)\big)=D(\widehat H^{-s})$ and
\begin{equation}
\widehat{\mathcal G}^{\mathrm N}_n(s)\psi
=
\frac{\Gamma(s)}{(n+a)^{s}}\,\psi
\qquad\text{for all }\psi\in D(\widehat H^{-s}).
\label{normalized_result}
\end{equation}
Consequently, $\widehat{\mathcal G}^{\mathrm N}_n(s)$ is bounded, its
closure is $\Gamma(s)(n+a)^{-s}\mathbf 1$, and
\begin{equation}
\mathcal{G}^{\mathrm N}_{n}(s;q_f,q_0)
=\frac{\Gamma(s)}{(n+a)^s}\,
\delta(q_f-q_0).
\label{Gn_final}
\end{equation}
\end{proposition}

\begin{proof}
By Proposition~\ref{prop:real_time}(a), $\widehat{\mathcal G}_n(s)$ has
domain $D(\widehat H^{-s})$ and is given by
\eqref{operator_gamma_result}. Therefore,
\begin{equation}
\widehat{\mathcal G}^{\mathrm N}_n(s)
=
e^{-i\pi s/2}
\Gamma(s)
\left(
\frac{\hbar}{n+a}
\right)^s
\left(\frac{i}{\hbar}\widehat H\right)^s
\widehat H^{-s}.
\label{operator_substitution_result}
\end{equation}
For $\psi\in D(\widehat H^{-s})$, the spectral measure of the vector
$\widehat H^{-s}\psi$ is $\lambda^{-2\Re(s)}\,d\mu_\psi(\lambda)$, so
that
\[
\int_{(0,\infty)}\lambda^{2\Re(s)}\,\lambda^{-2\Re(s)}\,d\mu_\psi(\lambda)
=\|\psi\|^{2}<\infty .
\]
Thus $\widehat H^{-s}\psi\in D(\widehat H^{s})$ and, by the functional
calculus,
\begin{equation}
\widehat H^{s}\,\widehat H^{-s}\psi=\psi ,
\qquad
\psi\in D(\widehat H^{-s}).
\label{H_cancellation}
\end{equation}
This proves that the domain of \eqref{operator_substitution_result} is
$D(\widehat H^{-s})$. By \eqref{iH_complex_power} and
\eqref{H_cancellation},
\begin{equation}
\left(\frac{i}{\hbar}\widehat H\right)^s
\left(
\frac{\hbar}{n+a}
\right)^s
\widehat H^{-s}\psi
=
e^{i\pi s/2}\,\hbar^{-s}\,\frac{\hbar^{s}}{(n+a)^{s}}\,
\widehat H^{s}\widehat H^{-s}\psi
=
\frac{e^{i\pi s/2}}{(n+a)^{s}}\,\psi ,
\label{spectral_cancellation}
\end{equation}
and the phase $e^{i\pi s/2}$ exactly cancels the factor
$e^{-i\pi s/2}$ in \eqref{operator_substitution_result}, which gives
\eqref{normalized_result}. Since $D(\widehat H^{-s})$ is dense, the
operator extends by continuity to $\Gamma(s)(n+a)^{-s}\mathbf 1$, whose
kernel is obtained from \eqref{gamma_matrix_element}.
\end{proof}

\begin{remark}[Independence from $\widehat H$]
\label{rem:independence}
The result \eqref{Gn_final} does not depend on $\widehat H$: it is the
same for the free particle of Example~\ref{ex:free_particle}, for the
harmonic oscillator, or for any other Hamiltonian satisfying
\textup{(H1)}--\textup{(H2)}. Indeed, by \eqref{operator_gamma_result},
the whole dependence of $\widehat{\mathcal G}_n(s)$ on $\widehat H$,
together with the phase of the real-time evolution, lies in the factor
$e^{-i\pi s/2}\hbar^{s}\widehat H^{-s}$, and the prefactor
$(\frac{i}{\hbar}\widehat H)^{s}=e^{i\pi s/2}\hbar^{-s}\widehat H^{s}$
is exactly its inverse. The same happens in the rotated version: by
\eqref{rotated_result}, for $0<\theta\le\pi/2$ and
$\psi\in D(\widehat H^{-s})$,
\[
\left(\frac{ie^{-i\theta}}{\hbar}\widehat H\right)^{s}
\widehat{\mathcal G}^{(\theta)}_n(s)\psi
=
\frac{\Gamma(s)}{(n+a)^{s}}\,\psi ,
\]
and, in particular,
$(\widehat H/\hbar)^{s}\,\widehat{\mathcal G}^{\mathrm E}_n(s)\psi
=\Gamma(s)(n+a)^{-s}\psi$. The normalized object therefore does not
distinguish between real time and Euclidean time.

The underlying reason is that the normalized construction reproduces
Euler's integral. For each $\lambda>0$, the change of variable
$z=\frac{i}{\hbar}(n+a)\lambda t$ maps the half-axis $t>0$ onto the
half-line $\arg z=\pi/2$, on which the integral \eqref{gamma_def} still
equals $\Gamma(s)$ by the contour rotation in the proof of
Lemma~\ref{lem:mellin_scalar}(b). Thus
\[
\left(\frac{i}{\hbar}(n+a)\lambda\right)^{s}
\int_{0}^{\infty}t^{s-1}e^{-i(n+a)\lambda t/\hbar}\,dt
=\Gamma(s),
\qquad 0<\Re(s)<1,
\]
which is the scalar version of \eqref{normalized_result}. In other
words, $\widehat{\mathcal G}^{\mathrm N}_n(s)$ is the spectral
transcription of replacing the integration variable $z$ of the Gamma
function by the operator $\widehat Z_n(t)$ of
\eqref{operator_substitution}, and that replacement returns the Gamma
function itself. The dynamical information of the propagator and of the
spectrum of $\widehat H$ is lost upon normalization. It is retained in
the unnormalized transform $\widehat{\mathcal G}_n(s)$, through
$\widehat H^{-s}$, and, when the spectrum is discrete, in its trace
(Subsection~\ref{subsec:spectral_zeta}).
\end{remark}

\subsection{Sum over $n$ and the Hurwitz zeta function}
\label{subsec:operator_reconstruction}

For $a>0$, the Hurwitz zeta function is defined by the series
\begin{equation}
\zeta(s,a)
=
\sum_{n=0}^{\infty}
\frac{1}{(n+a)^s},
\qquad
\Re(s)>1,
\label{hurwitz_series}
\end{equation}
which converges absolutely in that half-plane, since
$|(n+a)^{-s}|=(n+a)^{-\Re(s)}$. It extends to a meromorphic function on
$\mathbb C$ whose only pole is a simple pole with residue $1$ at $s=1$.
For $a=1$ one obtains the Riemann zeta function, $\zeta(s,1)=\zeta(s)$,
and for $a=\frac12$ one has $\zeta(s,\frac12)=(2^{s}-1)\,\zeta(s)$.

\begin{proposition}
\label{prop:hurwitz}
now both hypotheses on the Hamiltonian Ĥ \textup{(H1)}--\textup{(H2)} can be assumed, which are fixed in Subsection 2.2 and let $\Re(s)>1$.
\begin{enumerate}
\item[\textup{(a)}] Identifying each
$\widehat{\mathcal G}^{\mathrm N}_n(s)$ with its closure, the series
$\sum_{n}\widehat{\mathcal G}^{\mathrm N}_n(s)$ converges in norm and
\begin{equation}
\sum_{n=0}^{\infty}\widehat{\mathcal G}^{\mathrm N}_n(s)
=
\Gamma(s)\,\zeta(s,a)\,\mathbf 1,
\qquad
\mathcal{G}^{\mathrm N}(s;q_f,q_0)
=
\Gamma(s)\,\zeta(s,a)\,
\delta(q_f-q_0),
\label{sum_Gn}
\end{equation}
where the series of kernels \eqref{zeta_operator_initial} converges in
$\mathcal S'(\mathbb R^{2d})$. In particular, for $a=1$,
\begin{equation}
\mathcal{G}^{\mathrm N}(s;q_f,q_0)
=
\Gamma(s)\,\zeta(s)\,
\delta(q_f-q_0).
\label{gamma_riemann_result}
\end{equation}

\item[\textup{(b)}] For $\psi\in D(\widehat H^{-s})$, the series
$\sum_{n}\widehat{\mathcal G}_n(s)\psi$ converges absolutely and
\begin{equation}
\sum_{n=0}^{\infty}\widehat{\mathcal G}_n(s)
=
e^{-i\pi s/2}\,\Gamma(s)\,\zeta(s,a)\,\hbar^{s}\,\widehat H^{-s}.
\label{hurwitz_operator_sum}
\end{equation}
The same holds for $\widehat{\mathcal G}^{(\theta)}_n(s)$ with
$0<\theta\le\pi/2$, replacing the phase $e^{-i\pi s/2}$ by
$e^{-i(\frac{\pi}{2}-\theta)s}$. In particular,
\begin{equation}
\sum_{n=0}^{\infty}\widehat{\mathcal G}^{\mathrm E}_n(s)
=
\Gamma(s)\,\zeta(s,a)\,\hbar^{s}\,\widehat H^{-s}.
\label{hurwitz_euclidean_sum}
\end{equation}

\item[\textup{(c)}] In the Euclidean version, the sum can be carried out
under the integral sign: for $\psi\in D(\widehat H^{-s})$,
\begin{equation}
\sum_{n=0}^{\infty}\widehat{\mathcal G}^{\mathrm E}_n(s)\psi
=
\int_{0}^{\infty}\tau^{s-1}\,
e^{-a\tau\widehat H/\hbar}
\big(\mathbf 1-e^{-\tau\widehat H/\hbar}\big)^{-1}\psi\,d\tau ,
\label{euclidean_time_sum}
\end{equation}
with the integral understood in the sense of \eqref{rotated_mellin}.
\end{enumerate}
\end{proposition}

\begin{proof}
(a) By Proposition~\ref{prop:normalized}, the $n$-th term is
$\Gamma(s)(n+a)^{-s}\mathbf 1$, with norm $|\Gamma(s)|\,(n+a)^{-\Re(s)}$,
and the series of norms converges for $\Re(s)>1$. The identities
\eqref{sum_Gn} and \eqref{gamma_riemann_result} follow from
\eqref{hurwitz_series} and \eqref{Gn_final}.

(b) By \eqref{operator_gamma_result},
$\|\widehat{\mathcal G}_n(s)\psi\|
=|e^{-i\pi s/2}\Gamma(s)\hbar^{s}|\,(n+a)^{-\Re(s)}\,
\|\widehat H^{-s}\psi\|$, which is summable in $n$. Summing
\eqref{operator_gamma_result} over $n$ gives
\eqref{hurwitz_operator_sum}. The rotated case is identical, using
\eqref{rotated_result}.

(c) Let $\lambda>0$ and $\sigma=\Re(s)>1$. Expanding the geometric
series and integrating term by term yields the integral representation
of the Hurwitz zeta function,
\begin{equation}
\int_{0}^{\infty}\tau^{s-1}\,
\frac{e^{-a\tau\lambda/\hbar}}{1-e^{-\tau\lambda/\hbar}}\,d\tau
=
\sum_{n=0}^{\infty}\int_{0}^{\infty}\tau^{s-1}e^{-(n+a)\tau\lambda/\hbar}\,d\tau
=
\Gamma(s)\,\zeta(s,a)\left(\frac{\hbar}{\lambda}\right)^{s};
\label{hurwitz_integral}
\end{equation}
the interchange is justified by Fubini's theorem, since the sum of the
integrals of the moduli equals
$\Gamma(\sigma)\zeta(\sigma,a)(\hbar/\lambda)^{\sigma}<\infty$. The
integrand of \eqref{euclidean_time_sum} is well defined: since
$e^{-ax}/(1-e^{-x})\le C_a/x$ for $x>0$, it suffices that
$\psi\in D(\widehat H^{-1})$, and
$D(\widehat H^{-s})\subset D(\widehat H^{-1})$ because
$\lambda^{-2}\le1+\lambda^{-2\sigma}$ and $\mu_\psi$ is finite. From
here on, the proof is that of Proposition~\ref{prop:euclidean}, with the
bound
$|f_{\delta,R}(\lambda)|\le\Gamma(\sigma)\zeta(\sigma,a)(\hbar/\lambda)^{\sigma}$
instead of the one used there.
\end{proof}

\begin{remark}[Real time and analytic continuation]
\label{rem:real_time_sum}
In \eqref{hurwitz_operator_sum} it is essential that each
$\widehat{\mathcal G}_n(s)$ be understood as the boundary value
\eqref{operator_mellin}, or through the $i\varepsilon$ prescription of
Remark~\ref{rem:feynman_ieps}, which define it for all $\Re(s)>0$. The
unregularized improper integral converges only for $0<\Re(s)<1$
(Proposition~\ref{prop:real_time}(b)), a strip disjoint from the region
$\Re(s)>1$ in which the sum over $n$ converges; this is why formula
\eqref{oscillatory_gamma} cannot be used term by term in the sum.
Nor can the sum be taken under the real-time integral sign: with
$x=t\lambda/\hbar$, the series $\sum_{n}e^{-i(n+a)x}$ does not converge
for any real $x$, and its sum $e^{-iax}/(1-e^{-ix})$ exists only as a
distribution, singular at $x\in2\pi\mathbb Z$, that is, at the times
$t=2\pi\hbar k/\lambda$, $k\in\mathbb N_0$. The Euclidean version
\eqref{euclidean_time_sum} avoids both problems.

On the other hand, $\Gamma(s)\zeta(s,a)$ extends meromorphically to
$\mathbb C$, with a simple pole at $s=1$ and at most simple poles at
$s=0,-1,-2,\dots$, inherited from $\Gamma$. Therefore, \eqref{sum_Gn}
defines $\mathcal G^{\mathrm N}(s;q_f,q_0)$ by analytic continuation for
all $s$ outside those points; the continuation is immediate because the
result is scalar. The right-hand side of \eqref{hurwitz_operator_sum}
also makes sense for all $s$ outside those points, on
$D(\widehat H^{-s})$, but outside the half-plane $\Re(s)>1$ it is a
definition by analytic continuation and not a convergent sum.
\end{remark}

\subsection{Spectral zeta function and heat kernel}
\label{subsec:spectral_zeta}

Taking the trace of \eqref{hurwitz_euclidean_sum} requires
$\widehat H^{-s}$ to be trace class, which demands a discrete spectrum.
Assume, in addition to \textup{(H1)}--\textup{(H2)}:
\begin{enumerate}
\item[\textup{(H3)}] $\widehat H$ has compact resolvent, and its
eigenvalues $\lambda_1\le\lambda_2\le\cdots$, repeated according to
multiplicity, satisfy $\sum_{k}\lambda_k^{-\sigma}<\infty$ for some
$\sigma>0$.
\end{enumerate}
Under \textup{(H3)} the spectrum is purely discrete, and \textup{(H2)}
implies $\lambda_1=\inf\sigma(\widehat H)>0$, so that $\widehat H^{-s}$
is bounded for $\Re(s)\ge0$. Let $s_0$ be the infimum of the $\sigma$
for which the series converges. Since $\widehat H^{-s}$ is normal and
compact, with eigenvalues $\lambda_k^{-s}$ of modulus
$\lambda_k^{-\Re(s)}$, it is trace class for $\Re(s)>s_0$, and one
defines the spectral zeta function
\begin{equation}
\zeta_{\widehat H}(s)
=
\operatorname{Tr}\left(\widehat H^{-s}\right)
=
\sum_{k=1}^{\infty}\lambda_k^{-s},
\qquad
\Re(s)>s_0 ,
\label{spectral_zeta}
\end{equation}
which is holomorphic in that half-plane. Hypothesis \textup{(H3)}
excludes continuous spectra: it does not hold, for example, for the free
particle of Example~\ref{ex:free_particle}, for which
$\widehat H^{-s}$ is not even bounded.

\begin{proposition}[Heat kernel and trace of the sum over $n$]
\label{prop:spectral_zeta}
Assume \textup{(H1)}--\textup{(H3)}.
\begin{enumerate}
\item[\textup{(a)}] For every $\tau>0$, the operator
$e^{-\tau\widehat H/\hbar}$ is trace class, and for $\Re(s)>s_0$
\begin{equation}
\zeta_{\widehat H}(s)
=
\frac{1}{\Gamma(s)\,\hbar^{s}}
\int_{0}^{\infty}
\tau^{s-1}
\operatorname{Tr}
\left(
e^{-\tau\widehat H/\hbar}
\right)
d\tau.
\label{heat_kernel_zeta}
\end{equation}

\item[\textup{(b)}] For $\Re(s)>\max(1,s_0)$, the operator
\eqref{hurwitz_euclidean_sum} is trace class and
\begin{equation}
\operatorname{Tr}\Big[\sum_{n=0}^{\infty}\widehat{\mathcal G}^{\mathrm E}_n(s)\Big]
=
\Gamma(s)\,\hbar^{s}\,\zeta(s,a)\,\zeta_{\widehat H}(s)
=
\int_{0}^{\infty}\tau^{s-1}\,
\operatorname{Tr}\Big[e^{-a\tau\widehat H/\hbar}
\big(\mathbf 1-e^{-\tau\widehat H/\hbar}\big)^{-1}\Big]\,d\tau .
\label{trace_factorization}
\end{equation}
In real time, the trace of \eqref{hurwitz_operator_sum} equals
$e^{-i\pi s/2}\,\Gamma(s)\,\hbar^{s}\,\zeta(s,a)\,\zeta_{\widehat H}(s)$.
\end{enumerate}
\end{proposition}

\begin{proof}
(a) For fixed $\sigma>s_0$, the function $x\mapsto x^{\sigma}e^{-x}$ is
bounded on $(0,\infty)$ by a constant $C_\sigma$, so that
\[
\operatorname{Tr}\big(e^{-\tau\widehat H/\hbar}\big)
=\sum_{k}e^{-\tau\lambda_k/\hbar}
\le C_\sigma\left(\frac{\hbar}{\tau}\right)^{\sigma}\sum_{k}\lambda_k^{-\sigma}
<\infty .
\]
By Lemma~\ref{lem:mellin_scalar}(a),
$\int_0^\infty\tau^{s-1}e^{-\tau\lambda_k/\hbar}\,d\tau
=\Gamma(s)(\hbar/\lambda_k)^{s}$ for each $k$, and with
$\sigma=\Re(s)$ the sum over $k$ of the integrals of the moduli equals
$\Gamma(\sigma)\hbar^{\sigma}\sum_k\lambda_k^{-\sigma}<\infty$. Fubini's
theorem then allows the sum and the integral to be interchanged, which
gives \eqref{heat_kernel_zeta}.

(b) The operator \eqref{hurwitz_euclidean_sum} is the product of the
scalar $\Gamma(s)\hbar^{s}\zeta(s,a)$ and $\widehat H^{-s}$, which is
trace class for $\Re(s)>s_0$; this gives the first equality. For
$\tau>0$, the operator in brackets on the right-hand side is trace
class, because its eigenvalues
$e^{-a\tau\lambda_k/\hbar}/(1-e^{-\tau\lambda_k/\hbar})$ are bounded by
$e^{-a\tau\lambda_k/\hbar}/(1-e^{-\tau\lambda_1/\hbar})$, which is
summable by (a). The second equality is obtained by summing
\eqref{hurwitz_integral} over the eigenvalues $\lambda_k$; the
interchange of sum and integral is justified as in (a), because the sum
of the integrals of the moduli equals
$\Gamma(\sigma)\zeta(\sigma,a)\hbar^{\sigma}\sum_k\lambda_k^{-\sigma}<\infty$.
The real-time case follows from \eqref{hurwitz_operator_sum}.
\end{proof}

\begin{example}[Harmonic oscillator]
\label{ex:oscillator}
Let $\widehat H=\hbar\omega\big(\widehat N+\frac12\big)$ be the
Hamiltonian of the harmonic oscillator on $L^{2}(\mathbb R)$, with
simple eigenvalues $\lambda_k=\hbar\omega\,(k+\frac12)$,
$k\in\mathbb N_0$. Hypotheses \textup{(H1)}--\textup{(H3)} hold with
$s_0=1$, and
\[
\zeta_{\widehat H}(s)
=(\hbar\omega)^{-s}\,\zeta\big(s,\tfrac12\big)
=(\hbar\omega)^{-s}\,(2^{s}-1)\,\zeta(s),
\qquad
\operatorname{Tr}\big(e^{-\tau\widehat H/\hbar}\big)
=\sum_{k=0}^{\infty}e^{-\omega\tau(k+\frac12)}
=\frac{1}{2\sinh(\omega\tau/2)} .
\]
The trace of the heat kernel is the partition function of the
oscillator at inverse temperature $\beta=\tau/\hbar$, and
\eqref{heat_kernel_zeta} reduces to the classical integral
\[
\int_{0}^{\infty}\frac{\tau^{s-1}}{2\sinh(\omega\tau/2)}\,d\tau
=\Gamma(s)\,\omega^{-s}\,(2^{s}-1)\,\zeta(s),
\qquad
\Re(s)>1 .
\]
By \eqref{trace_factorization},
\[
\operatorname{Tr}\Big[\sum_{n=0}^{\infty}\widehat{\mathcal G}^{\mathrm E}_n(s)\Big]
=
\Gamma(s)\,\omega^{-s}\,(2^{s}-1)\,\zeta(s,a)\,\zeta(s),
\qquad
\Re(s)>1,
\]
an expression in which $\hbar$ cancels. For $a=\frac12$ or $a=1$, the
Riemann zeta function appears twice, for different reasons: once
through the sum over $n$ and once through the spectrum of the
oscillator, whose eigenvalues form an arithmetic progression. In
neither case do the zeros of $\zeta$ play any role.
\end{example}

\subsection{Spectral and physical interpretation}
\label{subsec:spectral_physical_interpretation}

The construction can be summarized by the chain
\begin{equation}
\begin{aligned}
\widehat U_n(t)
&\;\xrightarrow[\hphantom{(\frac{i}{\hbar}\widehat H)^{s}}]{\ \text{Mellin}\ }\;
e^{-i\pi s/2}\,\Gamma(s)\left(\frac{\hbar}{n+a}\right)^{s}\widehat H^{-s}
\\
&\;\xrightarrow[\hphantom{(\frac{i}{\hbar}\widehat H)^{s}}]{\ \sum_n\ }\;
e^{-i\pi s/2}\,\Gamma(s)\,\zeta(s,a)\,\hbar^{s}\,\widehat H^{-s}
\\
&\;\xrightarrow[\hphantom{(\frac{i}{\hbar}\widehat H)^{s}}]{(\frac{i}{\hbar}\widehat H)^{s}}\;
\Gamma(s)\,\zeta(s,a)\,\mathbf 1 .
\end{aligned}
\label{conceptual_chain}
\end{equation}
The first arrow is Proposition~\ref{prop:real_time}, the second is
Proposition~\ref{prop:hurwitz}(b), and the third is
Proposition~\ref{prop:normalized}. The spectral information is
preserved up to the second arrow and lost at the third. When the
spectrum is discrete, taking the trace after the second arrow gives, in
the Euclidean version, the product
$\Gamma(s)\,\hbar^{s}\,\zeta(s,a)\,\zeta_{\widehat H}(s)$ of
Proposition~\ref{prop:spectral_zeta}.

From the point of view of mathematical physics, this structure relates
three fundamental objects: the evolution generated by a Hamiltonian,
integral transforms of Mellin type, and zeta functions. The spectral
representation allows one to pass from the operator evolution to an
expression in terms of the eigenvalues of $\widehat H$, while the sum
over $n$ generates the arithmetic structure characteristic of the
Hurwitz zeta function. The representation \eqref{heat_kernel_zeta} is,
moreover, one of the fundamental links between spectral theory, heat
kernels, zeta regularization, and quantum field theory.

\begin{remark}[The sum over $n$ as a partial trace]
\label{rem:partial_trace}
The sum over $n$ admits an interpretation as a quantum evolution. Let
$\ell^{2}(\mathbb N_0)$ have orthonormal basis $\{|n\rangle\}_{n\ge0}$
and let $\widehat N|n\rangle=n|n\rangle$. Under
\textup{(H1)}--\textup{(H3)}, the positive self-adjoint operator
\[
\widehat K=\big(\widehat N+a\big)\otimes\widehat H
\qquad\text{on}\qquad
\ell^{2}(\mathbb N_0)\otimes\mathcal H
\]
has eigenvalues $(n+a)\lambda_k$ and satisfies
$e^{-\tau\widehat K/\hbar}
=\sum_{n}|n\rangle\langle n|\otimes e^{-(n+a)\tau\widehat H/\hbar}$.
Therefore, the integrand of \eqref{euclidean_time_sum} is a partial
trace over the first factor,
\[
e^{-a\tau\widehat H/\hbar}\big(\mathbf 1-e^{-\tau\widehat H/\hbar}\big)^{-1}
=\sum_{n=0}^{\infty}e^{-(n+a)\tau\widehat H/\hbar}
=\operatorname{Tr}_{\ell^{2}}\big(e^{-\tau\widehat K/\hbar}\big),
\]
and, for $\Re(s)>\max(1,s_0)$,
\[
\zeta_{\widehat K}(s)
=\sum_{n,k}\big((n+a)\lambda_k\big)^{-s}
=\zeta(s,a)\,\zeta_{\widehat H}(s).
\]
That is, summing over $n$ is equivalent to coupling the system to an
auxiliary oscillator with spectrum $\{n+a\}_{n\ge0}$; for $a=\frac12$,
the operator $\widehat N+\frac12$ is the Hamiltonian of the harmonic
oscillator in units of $\hbar\omega$. The function $\zeta(s,a)$ is the
spectral zeta function of that auxiliary oscillator, and not that of
the system described by $\widehat H$.
\end{remark}

\begin{remark}[Relation with the Hilbert--Pólya program]
\label{rem:hilbert_polya}
The preceding results must be interpreted with care. The appearance of
$\Gamma(s)\zeta(s,a)$ comes from the Mellin transform of the evolution
and from the sum over the arithmetic shifts $n+a$, not from the spectrum
of $\widehat H$. In the normalized version, $\widehat H$ disappears
completely (Remark~\ref{rem:independence}), and in the unnormalized
version its contribution factorizes into $\zeta_{\widehat H}(s)$,
separate from $\zeta(s,a)$ (Proposition~\ref{prop:spectral_zeta}). In
particular, the zeros of $\zeta(s,a)$ are the same for every
$\widehat H$, and the construction establishes no relation between the
spectrum of $\widehat H$ and the nontrivial zeros of the zeta function.
The Hilbert--Pólya formulation seeks a self-adjoint operator whose
eigenvalues are the numbers $\gamma$ such that
$\zeta(\frac12+i\gamma)=0$; here, by contrast, the numbers $n+a$ that
appear as eigenvalues (Remark~\ref{rem:partial_trace}) are those that
index the Dirichlet series of $\zeta(s,a)$, not its zeros.

It is also worth recalling that for $0<a<1$, $a\neq\frac12$, the
function $\zeta(s,a)$ has zeros in the strip $1<\Re(s)<1+\varepsilon$
for every $\varepsilon>0$ (Davenport and
Heilbronn~\cite{DavenportHeilbronn1936}, for $a$ rational or
transcendental; Cassels~\cite{Cassels1961}, for $a$ algebraic
irrational), so the analogue of the Riemann hypothesis is false for the
general Hurwitz zeta function. The cases $a=\frac12$ and $a=1$, in which
$\zeta(s,a)$ is a multiple of $\zeta(s)$, are the exceptions. A
spectral identification of the zeros would therefore require additional
conditions, and it is precisely one of the central questions of the
Hilbert--Pólya program.
\end{remark}

In the present work, the connection between Mellin transforms, zeta
functions, and quantum Hamiltonians is used as a framework to
investigate, in an exploratory way, possible relations between
operatorial representations of zeta functions and Hamiltonian models
associated with spectral structures of interest for the Hilbert--Pólya
program.

\section{Spectral connections with the Riemann hypothesis and convergence conditions}
\label{sec:riemann_connections}

\subsection{Spectral connections and the Hilbert--Pólya conjecture}
\label{subsec:hilbert_polya}

The representation obtained in the previous sections connects the
Mellin transform of the quantum propagator with expressions containing
the Gamma function, the Hurwitz zeta function, and the spectral zeta
function of $\widehat H$. It is important to distinguish this
structural connection from the identification of an operator whose
spectrum reproduces the nontrivial zeros of the Riemann zeta function.

Every nontrivial zero of $\zeta(s)$ can be written as
\begin{equation}
\rho_n=\frac{1}{2}+i\gamma_n,
\qquad
\gamma_n\in\mathbb C,
\label{riemann_zeros}
\end{equation}
where, a priori, the numbers $\gamma_n$ are complex. Since the
nontrivial zeros lie in the critical strip $0<\Re(s)<1$, one has
$|\Im\gamma_n|<\frac12$. The Riemann hypothesis states that
$\gamma_n\in\mathbb R$ for all $n$, and only in that case are the
$\gamma_n$ the imaginary parts of the zeros. By the functional
equation, which relates $\zeta(s)$ to $\zeta(1-s)$, and by the symmetry
$\zeta(\bar s)=\overline{\zeta(s)}$, the set $\{\gamma_n\}$ is invariant
under $\gamma\mapsto-\gamma$ and under $\gamma\mapsto\bar\gamma$.

In this context the following question arises naturally:

\medskip

\begin{center}
\textit{
Is there a self-adjoint operator $\widehat{T}$ whose eigenvalues are the
numbers $\gamma_n$ of \eqref{riemann_zeros}?
}
\end{center}

\medskip

\noindent
That is, one seeks a self-adjoint operator $\widehat T$ such that
\begin{equation}
\widehat T\psi_n
=
\gamma_n\psi_n
\qquad\text{for all } n.
\label{hilbert_polya_spectrum}
\end{equation}
Since the eigenvalues of a self-adjoint operator are real, the existence
of such an operator would imply that $\gamma_n\in\mathbb R$ for all $n$,
that is, the Riemann hypothesis. This is the idea of the Hilbert--Pólya
program. Formulating the question in terms of the imaginary parts of
the zeros would empty it of content, because $\Im\rho_n$ is real for
every zero, whether or not the Riemann hypothesis holds.

\begin{remark}[Content of the Hilbert--Pólya program]
\label{rem:hp_content}
The existence of some self-adjoint operator with eigenvalues $\gamma_n$
is in fact equivalent to the Riemann hypothesis. If all the $\gamma_n$
are real, the diagonal operator
$\widehat T=\operatorname{diag}(\gamma_1,\gamma_2,\dots)$ on
$\ell^{2}(\mathbb N)$ is self-adjoint and has exactly those eigenvalues,
counted with multiplicity, since the zeros of $\zeta$ do not accumulate
at any finite point. The open problem is therefore not the abstract
existence of $\widehat T$, which is the Riemann hypothesis itself, but
the construction of an operator with an independent structure, for
example the quantization of a classical system, whose self-adjointness
can be proved without presupposing the hypothesis and whose spectrum can
be identified with the $\gamma_n$.
\end{remark}

From a more general perspective, every operator $\widehat H$ satisfying
\textup{(H1)}--\textup{(H3)} has an associated spectral zeta function
$\zeta_{\widehat H}(s)=\operatorname{Tr}(\widehat H^{-s})$ as in
\eqref{spectral_zeta}, defined by the series for $\Re(s)>s_0$ and, when
it exists, by analytic continuation outside that half-plane. If
$\zeta_{\widehat H}$ extends meromorphically to a neighborhood of $s=0$
and is regular at $s=0$, one defines the regularized spectral
determinant
\begin{equation}
\det\nolimits_{\zeta}(\widehat H)
=
\exp\left[-\zeta_{\widehat H}'(0)\right].
\label{zeta_determinant}
\end{equation}
Formally, $-\zeta_{\widehat H}'(0)=\sum_k\ln\lambda_k$, so that
\eqref{zeta_determinant} is a regularized version of the divergent
product $\prod_k\lambda_k$. The hypotheses hold, for example, for
positive Laplace-type operators on compact manifolds, whose heat-kernel
trace admits an asymptotic expansion in powers of $\tau$ as
$\tau\to0^+$. Since $\zeta_{c\widehat H}(s)=c^{-s}\zeta_{\widehat H}(s)$
for $c>0$, one has
\[
\det\nolimits_{\zeta}(c\widehat H)
=c^{\zeta_{\widehat H}(0)}\det\nolimits_{\zeta}(\widehat H),
\]
so the determinant depends on the energy scale unless
$\zeta_{\widehat H}(0)=0$.

\begin{example}[Determinant of the auxiliary oscillator]
\label{ex:lerch}
The operator $\widehat N+a$ of Remark~\ref{rem:partial_trace} satisfies
\textup{(H1)}--\textup{(H3)} with $s_0=1$, and its spectral zeta
function is $\zeta(s,a)$, which is regular at $s=0$ with
$\zeta(0,a)=\frac12-a$. Lerch's formula,
\[
\frac{\partial\zeta}{\partial s}(0,a)=\ln\Gamma(a)-\frac12\ln(2\pi),
\]
gives
\begin{equation}
\det\nolimits_{\zeta}\big(\widehat N+a\big)
=\frac{\sqrt{2\pi}}{\Gamma(a)} .
\label{lerch_determinant}
\end{equation}
The Gamma function thus reappears as the inverse of a regularized
determinant. In particular, $\det_\zeta(\widehat N+1)=\sqrt{2\pi}$ is the
regularized version of the product $\prod_{n\ge1}n$, and for the
harmonic oscillator of Example~\ref{ex:oscillator},
$\widehat H=\hbar\omega(\widehat N+\frac12)$, one obtains
$\det_\zeta(\widehat H)=\sqrt2$, independent of $\hbar\omega$ because
$\zeta(0,\frac12)=0$.
\end{example}

These constructions provide a well-established mathematical framework
for relating spectra of operators, zeta functions, and regularized
determinants. It is necessary, however, to specify which identification
would be relevant for the Riemann hypothesis. The identity
$\zeta_{\widehat H}(s)=\zeta(s)$ is not: it is trivially satisfied by
the operator $\widehat N+1$, whose eigenvalues are $1,2,3,\dots$, and it
says nothing about the zeros. Likewise, the harmonic oscillator gives
$\zeta_{\widehat H}(s)=(\hbar\omega)^{-s}(2^{s}-1)\zeta(s)$
(Example~\ref{ex:oscillator}). What the Hilbert--Pólya program requires
is that the spectrum be the set of the $\gamma_n$. Formally,
$\det(E-\widehat T)=\prod_n(E-\gamma_n)$ vanishes exactly at the
$\gamma_n$, and the entire function with those zeros is
\begin{equation}
\Xi(E)=\xi\big(\tfrac12+iE\big),
\qquad
\xi(s)=\tfrac12\,s(s-1)\,\pi^{-s/2}\,\Gamma\big(\tfrac{s}{2}\big)\,\zeta(s).
\label{xi_function}
\end{equation}
The function $\xi$ is entire, its zeros are exactly the nontrivial
zeros of $\zeta$, and it satisfies $\xi(s)=\xi(1-s)$. Consequently,
$\Xi$ is even, real on the real axis, and admits the Hadamard product
\begin{equation}
\Xi(E)=\Xi(0)\prod_{\Re\gamma_n>0}\left(1-\frac{E^{2}}{\gamma_n^{2}}\right),
\label{xi_hadamard}
\end{equation}
where the product runs over one representative of each pair
$\pm\gamma_n$ (no $\gamma_n$ is purely imaginary, because $\zeta$ does
not vanish on the interval $(0,1)$) and converges absolutely because
$\sum_n|\gamma_n|^{-2}<\infty$. The natural spectral requirement is
therefore that a regularized spectral determinant of $\widehat T$
coincide with $\Xi(E)$ up to a nonvanishing factor, and not that the
spectral zeta function of some operator coincide with $\zeta(s)$. As
seen in Remark~\ref{rem:hilbert_polya}, in the construction of this
work $\zeta(s)$ appears through the sum over $n$ or through arithmetic
spectra, and not through its zeros.

\begin{remark}[$\Gamma(s)$ and $\Gamma(s/2)$]
\label{rem:gamma_half}
The Gamma function that completes $\zeta$ in \eqref{xi_function} is
$\Gamma(s/2)$, not the $\Gamma(s)$ of the previous sections. The
combination $\Gamma(s)\zeta(s)$, which the sum over $n$ produces for
$a=1$, satisfies
\[
\Gamma(s)\,\zeta(s)=\frac{(2\pi)^{s}}{2\cos(\pi s/2)}\,\zeta(1-s),
\]
which is not a symmetry under $s\mapsto1-s$. The symmetric combination
also has a spectral origin. Let
$\theta(x)=\sum_{n\in\mathbb Z}e^{-\pi n^{2}x}$, which is the trace of
the heat kernel $e^{-\pi x\widehat L}$ of the operator
$\widehat L=-d^{2}/d\varphi^{2}$ on the circle of length $2\pi$, whose
eigenvalues are $n^{2}$, $n\in\mathbb Z$. Then
\[
\pi^{-s/2}\,\Gamma\big(\tfrac{s}{2}\big)\,\zeta(s)
=\frac12\int_{0}^{\infty}x^{s/2-1}\big(\theta(x)-1\big)\,dx,
\qquad \Re(s)>1,
\]
and the functional equation $\xi(s)=\xi(1-s)$ follows from Jacobi's
identity $\theta(1/x)=\sqrt{x}\,\theta(x)$, a consequence of the Poisson
summation formula. The symmetry about the critical line thus comes from
a quadratic spectrum, $n^{2}$, and from the duality $x\mapsto1/x$ of its
heat kernel, and not from the linear spectra $n+a$ that appear in the
construction of this work.
\end{remark}

\subsection{Wick rotation and convergence conditions}
\label{subsec:wick_rotation}

In the present formalism, the fundamental relation arises from the
Mellin transform of the evolution group
$\widehat U(t)=e^{-it\widehat H/\hbar}$ of \eqref{operator_evolution}.
The spectral representation allows the integral
\begin{equation}
\int_0^\infty
t^{s-1}
e^{-i\widehat Ht/\hbar}\psi\,dt
\label{strong_real_integral}
\end{equation}
to be interpreted as a representation of the complex powers
$\widehat H^{-s}$, but the unitarity of the evolution group makes it
necessary to specify in what sense it converges. For every self-adjoint
operator $\widehat H$, positive or not, one has
$\|e^{-i\widehat Ht/\hbar}\psi\|=\|\psi\|$ for $t\in\mathbb R$. The
integrand therefore does not decay as $t\to\infty$, and the condition
$\Re(s)>0$, which controls the behavior near $t=0$ as for the Gamma
function, does not suffice to control the behavior as $t\to\infty$.

The Wick rotation
\begin{equation}
t=-i\tau,
\qquad
\tau>0,
\qquad
dt=-i\,d\tau,
\label{wick_rotation}
\end{equation}
formally turns the evolution group into the Euclidean semigroup,
\begin{equation}
e^{-i\widehat Ht/\hbar}
\longrightarrow
e^{-\tau\widehat H/\hbar},
\label{wick_propagator}
\end{equation}
which, by \textup{(H1)}, is a strongly continuous contraction
semigroup: $\|e^{-\tau\widehat H/\hbar}\psi\|\le\|\psi\|$ for
$\tau\ge0$. The rotation is carried out rigorously through the family
$\widehat U^{(\theta)}_n(t)$ of \eqref{rotated_evolution}, which
interpolates between real time ($\theta=0$) and Euclidean time
($\theta=\pi/2$). The following proposition summarizes in what sense
\eqref{strong_real_integral} converges.

\begin{proposition}[Notions of convergence]
\label{prop:convergence}
Assume \textup{(H1)}--\textup{(H2)} and let $\psi\in\mathcal H$,
$\psi\neq0$.
\begin{enumerate}
\item[\textup{(a)}] \emph{Absolute convergence.} For no
$s\in\mathbb C$ is the integral \eqref{strong_real_integral}
absolutely convergent, that is, convergent as a Bochner integral.

\item[\textup{(b)}] \emph{Improper integral.} If $0<\Re(s)<1$, the norm
limit of $\int_{\delta}^{R}$ as $\delta\to0^+$ and $R\to\infty$ exists if
and only if $\psi\in D(\widehat H^{-s})$. If $\Re(s)\ge1$, the scalar
integral $\int_0^\infty t^{s-1}e^{-i\omega t}\,dt$ diverges for all
$\omega>0$.

\item[\textup{(c)}] \emph{Boundary value.} Defined as the limit
$\theta\to0^+$ of the rotated integrals, as in
\eqref{operator_mellin}, or through the $i\varepsilon$ prescription,
the integral exists for all $\Re(s)>0$ and all
$\psi\in D(\widehat H^{-s})$, and it equals
$e^{-i\pi s/2}\,\Gamma(s)\,\hbar^{s}\,\widehat H^{-s}\psi$.

\item[\textup{(d)}] \emph{Euclidean version.} For $\Re(s)>0$, the
integral $\int_0^\infty\tau^{s-1}e^{-\tau\widehat H/\hbar}\psi\,d\tau$
converges in norm as an improper integral if and only if
$\psi\in D(\widehat H^{-s})$. If moreover $\inf\sigma(\widehat H)>0$, it
is absolutely convergent for all $\psi\in\mathcal H$.
\end{enumerate}
\end{proposition}

\begin{proof}
(a) The integrand has norm $t^{\Re(s)-1}\|\psi\|$, which is not
integrable on $(0,\infty)$ for any value of $\Re(s)$.

(b) The first statement is Proposition~\ref{prop:real_time}(b) with
$n=0$ and $a=1$. For the second, suppose $1\le\Re(s)<2$. Integrating by
parts on $[1,R]$,
\[
\int_{1}^{R}t^{s-1}e^{-i\omega t}\,dt
=\Big[\frac{i}{\omega}\,t^{s-1}e^{-i\omega t}\Big]_{1}^{R}
-\frac{i(s-1)}{\omega}\int_{1}^{R}t^{s-2}e^{-i\omega t}\,dt .
\]
The last integral converges as $R\to\infty$, because a second
integration by parts reduces it to an absolutely convergent integral.
By contrast, the boundary term at $R$ has modulus
$R^{\Re(s)-1}/\omega\ge1/\omega$ and phase $\Im(s)\ln R-\omega R$, which
does not converge; hence the integral diverges. For $\Re(s)\ge2$, the
same argument, with more integrations by parts, shows that the dominant
boundary term grows like $R^{\Re(s)-1}$.

(c) This is Proposition~\ref{prop:real_time}(a), together with
Remark~\ref{rem:feynman_ieps}, with $n=0$ and $a=1$.

(d) The first statement is Proposition~\ref{prop:euclidean} with
$\theta=\pi/2$, $n=0$, and $a=1$. If $E_0=\inf\sigma(\widehat H)>0$, the
integrand is bounded in norm by
$\tau^{\Re(s)-1}e^{-E_0\tau/\hbar}\|\psi\|$, which is integrable.
\end{proof}

In all cases one needs $\Re(s)>0$ and $\psi\in D(\widehat H^{-s})$. The
Wick rotation, or the boundary value, removes the restriction
$\Re(s)<1$ of the improper real-time integral, which arises because in
that case convergence depends only on the oscillation of the integrand.
This restriction is what prevents summing the improper real-time
integrals over $n$, since the Hurwitz series requires $\Re(s)>1$
(Remark~\ref{rem:real_time_sum}).

In particular, Proposition~\ref{prop:euclidean} with $\theta=\pi/2$,
$n=0$, and $a=1$ gives
\begin{equation}
\widehat H^{-s}\psi
=
\frac{\hbar^{-s}}{\Gamma(s)}
\int_0^\infty
\tau^{s-1}
e^{-\tau\widehat H/\hbar}\psi
\,d\tau ,
\qquad
\Re(s)>0,\quad \psi\in D(\widehat H^{-s}),
\label{H_inverse_power}
\end{equation}
which makes explicit the relation between the complex powers of the
Hamiltonian and the heat semigroup; if $\inf\sigma(\widehat H)>0$, the
identity holds for all $\psi\in\mathcal H$. Under \textup{(H3)}, taking
the trace yields the representation \eqref{heat_kernel_zeta} of the
spectral zeta function (Proposition~\ref{prop:spectral_zeta}(a)), which
is the standard form of the relation between a spectral zeta function
and the Mellin transform of the heat-kernel trace. This structure
appears in zeta regularization, in functional determinants, and in
various problems of mathematical physics.

\subsection{Relation with the Hilbert--Pólya program}
\label{subsec:hilbert_polya_connection}

The formalism developed here allows one to identify the conceptual
chain
\begin{equation}
\boxed{
\text{Hamiltonian}
\;\longrightarrow\;
\text{evolution}
\;\longrightarrow\;
\text{Mellin transform}
\;\longrightarrow\;
\text{spectral zeta function}
}
\label{spectral_chain}
\end{equation}
whose concrete outcome is the factorization
$\Gamma(s)\,\hbar^{s}\,\zeta(s,a)\,\zeta_{\widehat H}(s)$ of
Proposition~\ref{prop:spectral_zeta}. This chain motivates the question
of whether a suitably constructed Hamiltonian could contain information
about the distribution of the zeros of the Riemann zeta function. By
what was seen in Subsection~\ref{subsec:hilbert_polya}, for this it is
not enough for $\zeta(s)$ to appear in the chain: one would need a
self-adjoint operator $\widehat T$ satisfying
\eqref{hilbert_polya_spectrum}, that is, whose spectrum is the set of
the $\gamma_n$.

In this context, the Berry--Keating Hamiltonian,
\begin{equation}
\widehat H_{\mathrm{BK}}
=
\frac12(\widehat x\widehat p+\widehat p\widehat x),
\label{berry_keating_hamiltonian}
\end{equation}
is a particularly suggestive candidate, because of its interpretation as
the generator of dilations and its semiclassical relation with the
counting of the zeros. If $N(T)$ denotes the number of zeros with
$0<\Im\rho\le T$, the Riemann--von Mangoldt formula \cite{Titchmarsh}
gives
\begin{equation}
N(T)=\frac{T}{2\pi}\left(\ln\frac{T}{2\pi}-1\right)+\frac78+S(T)
+O\big(T^{-1}\big),
\qquad
S(T)=O(\ln T),
\label{riemann_von_mangoldt}
\end{equation}
where $S(T)=\pi^{-1}\arg\zeta(\frac12+iT)$. Berry and Keating
\cite{BerryKeating1999,BerryKeating1999b} observed that the number of
semiclassical states of the classical Hamiltonian $H=xp$ with energy
less than $E$, in the region $x\ge\ell_x$, $p\ge\ell_p$ of phase space
with $\ell_x\ell_p=2\pi\hbar$, is
\[
N_{\mathrm{sc}}(E)
=\frac{E}{2\pi\hbar}\left(\ln\frac{E}{2\pi\hbar}-1\right)+1,
\]
which reproduces the leading terms of \eqref{riemann_von_mangoldt} with
$T=E/\hbar$; according to their analysis, a Maslov phase replaces the
constant $1$ by $\frac78$. However, as a quantum operator,
$\widehat H_{\mathrm{BK}}$ has no eigenvalues.

\begin{remark}[Spectrum of $\widehat H_{\mathrm{BK}}$ and the Mellin transform]
\label{rem:bk_spectrum}
On $L^{2}(\mathbb R_+)$ one has
$\widehat H_{\mathrm{BK}}=-i\hbar\big(x\frac{d}{dx}+\frac12\big)$. The
unitary map $V:L^{2}(\mathbb R_+)\to L^{2}(\mathbb R)$,
$(V\psi)(u)=e^{u/2}\psi(e^{u})$, transforms this operator into
$-i\hbar\,\frac{d}{du}$, which is essentially self-adjoint on
$C_c^\infty(\mathbb R)$. Therefore, $\widehat H_{\mathrm{BK}}$ is
essentially self-adjoint on $C_c^\infty(0,\infty)$, and its closure has
spectrum $\mathbb R$, purely absolutely continuous: it has no
eigenvalues. Its generalized eigenfunctions are $x^{-1/2+iE/\hbar}$,
$E\in\mathbb R$, and the unitary transformation that diagonalizes it,
$\mathcal F V$, with $\mathcal F$ the Fourier transform, is the Mellin
transform on the line $\Re(s)=\frac12$:
\[
(\mathcal F V\psi)(E)
=\frac{1}{\sqrt{2\pi\hbar}}\int_{0}^{\infty}
x^{-\frac12-\frac{iE}{\hbar}}\,\psi(x)\,dx .
\]
The line $\Re(s)=\frac12$ thus appears as the line on which the Mellin
transform is unitary on $L^{2}(\mathbb R_+)$. On $L^{2}(\mathbb R)$, the
same analysis applies to each half-axis separately. To obtain a
discrete spectrum one must add ingredients that are not present in
\eqref{berry_keating_hamiltonian}, such as phase-space cutoffs or
boundary conditions. Several regularizations of this kind have been
proposed whose eigenvalue counting approximates the leading terms of
\eqref{riemann_von_mangoldt}, but the identification of a self-adjoint
operator whose spectrum is exactly the set of the $\gamma_n$ remains
open.
\end{remark}

Therefore, the result obtained in this work must be interpreted as a
structural connection between Mellin representations, propagators, zeta
functions, and spectral theory. The construction does not identify an
operator whose spectrum is the set of the $\gamma_n$, and any connection
with the Riemann hypothesis must be understood as a research direction
and not as a proof.

The main open question that emerges from this framework is to
determine what additional properties a Hamiltonian should satisfy for
its spectrum to be the set of the $\gamma_n$, which in terms of
determinants is expressed by requiring that a regularized spectral
determinant coincide with $\Xi(E)$ up to a nonvanishing factor. This
question connects the present formalism with the spectral approaches of
Berry--Keating and Hilbert--Pólya, and with other spectral formulations
of the zeta function.

\section{Geometric reduction}
\label{sec:geometric_reduction}

\subsection{Euclidean representation and emergence of the Hurwitz zeta function}
\label{subsec:euclidean_hurwitz}

We start from the normalized transform of
Section~\ref{sec:spectral_zeta}, summed over $n$:
\begin{equation}
\label{eq:starting_point}
\mathcal G^{\mathrm N}(s;q_f,q_0)
=
\sum_{n=0}^{\infty}
\left\langle q_f \middle|
\left(\frac{i}{\hbar}\widehat{H}\right)^s
\int_{0}^{\infty}
t^{s-1}
\exp\!\left(
-\frac{i}{\hbar}(n+a)\,t\,\widehat{H}
\right)
dt
\middle| q_0 \right\rangle .
\end{equation}
By Proposition~\ref{prop:hurwitz}(a), this expression equals
$\Gamma(s)\zeta(s,a)\,\delta(q_f-q_0)$ for $\Re(s)>1$. In this section
the same result is obtained by another route: in Euclidean time, the sum
over $n$ can be carried out under the integral sign, where it becomes a
geometric series of operators. When the spectrum of $\widehat H$ has a
gap, all series and integrals converge in operator norm.

In real time this is not possible. The time integral in
\eqref{eq:starting_point} is oscillatory: it does not converge
absolutely for any $s$, and without regularization it converges only
in the strip $0<\Re(s)<1$, which is disjoint from the region
$\Re(s)>1$ in which the sum over $n$ converges
(Proposition~\ref{prop:convergence} and
Remark~\ref{rem:real_time_sum}). We shall assume that $\widehat H$ is
self-adjoint and nonnegative,
\begin{equation}
\widehat H=\widehat H^{\dagger},
\qquad
\sigma(\widehat H)\subset[0,\infty),
\label{eq:H_positive}
\end{equation}
which is hypothesis \textup{(H1)}, and we shall pass to Euclidean time
through the Wick rotation $t=-i\tau$ of \eqref{wick_rotation}. This
rotation is not a change of variable inside a convergent integral, but
the contour rotation of the proof of Lemma~\ref{lem:mellin_scalar}(b),
which is carried out rigorously through the family
\eqref{rotated_evolution}. The evolution factor transforms as
\begin{equation}
\exp\!\left(
-\frac{i}{\hbar}(n+a)\,t\,\widehat H
\right)
\longrightarrow
\exp\!\left(
-\frac{n+a}{\hbar}\,\tau\,\widehat H
\right),
\label{eq:euclidean_propagator}
\end{equation}
and the evolution operator ceases to be unitary and becomes a
contraction semigroup:
\begin{equation}
\left\|
e^{-(n+a)\tau\widehat H/\hbar}
\right\|
\leq 1,
\qquad
\tau\geq0.
\label{eq:contractive_semigroup}
\end{equation}

The rotation also acts on the integration measure, and the phase it
introduces does not disappear. Formally,
\begin{equation}
t^{s-1}\,dt
\longrightarrow
(-i)^{s}\,\tau^{s-1}\,d\tau
=
e^{-i\pi s/2}\,\tau^{s-1}\,d\tau ,
\label{eq:wick_phase}
\end{equation}
and, in precise terms, \eqref{operator_gamma_result} and
\eqref{euclidean_result} give
$\widehat{\mathcal G}_n(s)=e^{-i\pi s/2}\,\widehat{\mathcal G}^{\mathrm E}_n(s)$
on $D(\widehat H^{-s})$. By \eqref{iH_complex_power}, the prefactor in
\eqref{eq:starting_point} is
$(\frac{i}{\hbar}\widehat H)^{s}=e^{i\pi s/2}(\widehat H/\hbar)^{s}$, and
its phase $i^{s}=e^{i\pi s/2}$ exactly compensates that of
\eqref{eq:wick_phase}:
\[
\left(\frac{i}{\hbar}\widehat H\right)^{s}\widehat{\mathcal G}_n(s)\psi
=
\left(\frac{\widehat H}{\hbar}\right)^{s}\widehat{\mathcal G}^{\mathrm E}_n(s)\psi ,
\qquad
\psi\in D(\widehat H^{-s}).
\]
Therefore, in Euclidean time the appropriate prefactor is
$(\widehat H/\hbar)^{s}$, without the imaginary unit; if this prefactor
were used in real time, a factor $e^{-i\pi s/2}$ would remain. The
object relevant for the spectral analysis is then
\begin{equation}
\label{eq:wick_version}
\mathcal G^{\mathrm{N,E}}(s;q_f,q_0)
=
\sum_{n=0}^{\infty}
\left\langle q_f \middle|
\left(\frac{\widehat H}{\hbar}\right)^s
\int_{0}^{\infty}
\tau^{s-1}
e^{-(n+a)\tau\widehat H/\hbar}
\,d\tau
\middle|q_0\right\rangle ,
\end{equation}
which, by the identity above, coincides term by term with
\eqref{eq:starting_point}.

To carry out the sum over $n$ under the integral sign we shall assume,
in the rest of this subsection, that the spectrum of $\widehat H$ has a
gap:
\begin{equation}
\lambda_0
=
\inf\sigma(\widehat H)>0 .
\label{eq:lambda0_positive}
\end{equation}
This condition is stronger than \textup{(H2)}: the free particle, for
example, satisfies \textup{(H2)} but not \eqref{eq:lambda0_positive}.
Remark~\ref{rem:zero_modes} discusses what happens without it. We
introduce the dimensionless operator
\begin{equation}
X_\tau
=
\frac{\tau\widehat H}{\hbar},
\qquad
\tau>0 .
\label{eq:X_definition}
\end{equation}

\begin{proposition}[Geometric reduction with a spectral gap]
\label{prop:geometric_reduction}
Assume \eqref{eq:H_positive} and \eqref{eq:lambda0_positive}.
\begin{enumerate}
\item[\textup{(a)}] For every $\tau>0$, the series
$\sum_{n}e^{-(n+a)X_\tau}$ converges in operator norm, and
\begin{align}
\sum_{n=0}^{\infty}
e^{-(n+a)X_\tau}
&=
e^{-aX_\tau}
\sum_{n=0}^{\infty}
\big(e^{-X_\tau}\big)^n
\label{eq:factor_geometric_sum}
\\
&=
e^{-a\tau\widehat H/\hbar}
\left(
\mathbf 1-e^{-\tau\widehat H/\hbar}
\right)^{-1}.
\label{eq:operator_geometric_final}
\end{align}

\item[\textup{(b)}] For $\Re(s)>1$, the function
$\tau\mapsto\tau^{s-1}e^{-a\tau\widehat H/\hbar}
(\mathbf 1-e^{-\tau\widehat H/\hbar})^{-1}$ is integrable in operator
norm on $(0,\infty)$, the sum over $n$ can be interchanged with the
integral,
\begin{equation}
\sum_{n=0}^{\infty}
\int_{0}^{\infty}
\tau^{s-1}e^{-(n+a)\tau\widehat H/\hbar}\,d\tau
=
\int_{0}^{\infty}
\tau^{s-1}
\sum_{n=0}^{\infty}
e^{-(n+a)\tau\widehat H/\hbar}\,d\tau ,
\label{eq:fubini_exchange}
\end{equation}
and, as an identity between bounded operators,
\begin{equation}
\int_{0}^{\infty}
\tau^{s-1}
e^{-a\tau\widehat H/\hbar}
\left(
\mathbf 1-e^{-\tau\widehat H/\hbar}
\right)^{-1}
d\tau
=
\Gamma(s)\,\zeta(s,a)\,
\hbar^{s}\,\widehat H^{-s}.
\label{eq:operator_hurwitz_final}
\end{equation}

\item[\textup{(c)}] For $\Re(s)>1$, on all of $\mathcal H$,
\begin{equation}
\left(\frac{\widehat H}{\hbar}\right)^s
\Gamma(s)\,\zeta(s,a)\,
\hbar^{s}\,\widehat H^{-s}
=
\Gamma(s)\,\zeta(s,a)\,\mathbf 1 .
\label{eq:operator_cancellation_hurwitz}
\end{equation}
\end{enumerate}
\end{proposition}

\begin{proof}
(a) By the functional calculus,
\begin{equation}
\left\|
e^{-X_\tau}
\right\|
=
\sup_{\lambda\in\sigma(\widehat H)}
e^{-\lambda\tau/\hbar}
=
e^{-\lambda_0\tau/\hbar}
<1,
\label{eq:exponential_norm}
\end{equation}
so the Neumann series $\sum_n(e^{-X_\tau})^n$ converges in norm to
$(\mathbf 1-e^{-X_\tau})^{-1}$, and it suffices to multiply by the
bounded operator $e^{-aX_\tau}$.

(b) Again by the functional calculus,
\begin{equation}
\left\|
e^{-(n+a)\tau\widehat H/\hbar}
\right\|
=
e^{-(n+a)\lambda_0\tau/\hbar},
\label{eq:semigroup_bound}
\end{equation}
and, summing the geometric series,
\begin{equation}
\sum_{n=0}^{\infty}
\left\|
e^{-(n+a)\tau\widehat H/\hbar}
\right\|
=
\frac{
e^{-a\lambda_0\tau/\hbar}
}{
1-e^{-\lambda_0\tau/\hbar}
}
\;\underset{\tau\to0^+}{\sim}\;
\frac{\hbar}{\lambda_0\tau}.
\label{eq:geometric_bound}
\end{equation}
The functions $\tau\mapsto e^{-(n+a)\tau\widehat H/\hbar}$ are
norm-continuous for $\tau>0$, and by \eqref{eq:geometric_bound} the
integrand in (b) is bounded in norm by a function that behaves like
$(\hbar/\lambda_0)\,\tau^{\Re(s)-2}$ near $\tau=0$, which is integrable
if and only if $\Re(s)>1$, and that decays exponentially as
$\tau\to\infty$. More precisely, with $\sigma=\Re(s)$,
\[
\sum_{n=0}^{\infty}
\int_{0}^{\infty}
\tau^{\sigma-1}
\left\|
e^{-(n+a)\tau\widehat H/\hbar}
\right\|
d\tau
=
\Gamma(\sigma)\,\zeta(\sigma,a)
\left(\frac{\hbar}{\lambda_0}\right)^{\sigma}
<\infty ,
\]
and Fubini's theorem for Bochner integrals justifies
\eqref{eq:fubini_exchange}. Each term on the left-hand side is
$\widehat{\mathcal G}^{\mathrm E}_n(s)$, now as an integral absolutely
convergent in norm, which coincides with the improper integral of
Definition~\ref{def:mellin_transforms}; by
\eqref{hurwitz_euclidean_sum}, the sum equals
$\Gamma(s)\zeta(s,a)\hbar^{s}\widehat H^{-s}$. By (a), the right-hand
side is that of \eqref{eq:operator_hurwitz_final}.

(c) Under \eqref{eq:lambda0_positive}, $\widehat H^{-s}$ is bounded,
with $\|\widehat H^{-s}\|=\lambda_0^{-\Re(s)}$, and
$D(\widehat H^{-s})=\mathcal H$; the identity follows from
\eqref{H_cancellation}.
\end{proof}

Consequently, for $\Re(s)>1$, the Euclidean representation
\eqref{eq:wick_version} can be written as
\begin{align}
\mathcal G^{\mathrm{N,E}}(s;q_f,q_0)
&=
\left\langle q_f \middle|
\left(\frac{\widehat H}{\hbar}\right)^s
\int_{0}^{\infty}
\tau^{s-1}
\sum_{n=0}^{\infty}
e^{-(n+a)\tau\widehat H/\hbar}
\,d\tau
\middle|q_0\right\rangle
\label{eq:sum_inside_integral}
\\
&=
\left\langle q_f \middle|
\left(\frac{\widehat H}{\hbar}\right)^s
\int_{0}^{\infty}
\tau^{s-1}
e^{-a\tau\widehat H/\hbar}
\left(
\mathbf 1-e^{-\tau\widehat H/\hbar}
\right)^{-1}
d\tau
\middle|q_0\right\rangle
\label{eq:operator_hurwitz_integral}
\\
&=
\Gamma(s)\,\zeta(s,a)\,\delta(q_f-q_0),
\label{eq:GE_final}
\end{align}
where the last equality uses \eqref{eq:operator_hurwitz_final},
\eqref{eq:operator_cancellation_hurwitz}, and
\eqref{gamma_matrix_element}. In particular, for $a=1$,
\eqref{eq:operator_hurwitz_final} gives
\begin{equation}
\int_{0}^{\infty}
\tau^{s-1}
e^{-\tau\widehat H/\hbar}
\left(
\mathbf 1-e^{-\tau\widehat H/\hbar}
\right)^{-1}
d\tau
=
\Gamma(s)\,\zeta(s)\,\hbar^{s}\,\widehat H^{-s},
\qquad
\Re(s)>1,
\label{eq:riemann_kernel}
\end{equation}
and the structure $\Gamma(s)\zeta(s)\,\delta(q_f-q_0)$ of
\eqref{gamma_riemann_result} is recovered.

The interchange \eqref{eq:fubini_exchange} is the step that separates
the two structures of the construction: the arithmetic structure of the
sum over $n$ remains in the geometric series, and the spectral structure
of $\widehat H$ in the semigroup. The identity
\eqref{eq:operator_geometric_final} is the operator version of the
scalar geometric series
\[
\sum_{n=0}^{\infty}
e^{-(n+a)x}
=
\frac{e^{-ax}}{1-e^{-x}},
\qquad
x>0 ,
\]
in which the denominator is replaced by the inverse of the operator
$\mathbf 1-e^{-\tau\widehat H/\hbar}$, whose existence as a bounded
operator is guaranteed by \eqref{eq:exponential_norm}.

\begin{remark}[Two orders of computation]
\label{rem:two_orders}
The two sides of \eqref{eq:fubini_exchange} correspond to two orders of
computation. On the left-hand side one integrates first, term by term.
The change of variable $u=(k+a)\tau$, which, unlike the Wick rotation,
is an ordinary change of real variable in a convergent integral, gives
\begin{equation}
\int_{0}^{\infty}
\tau^{s-1}
e^{-(k+a)\tau\widehat H/\hbar}
\,d\tau
=
\frac{1}{(k+a)^{s}}
\int_{0}^{\infty}
u^{s-1}
e^{-u\widehat H/\hbar}
\,du
=
\frac{\Gamma(s)\,\hbar^{s}\,\widehat H^{-s}}{(k+a)^{s}},
\label{eq:k_scaled_integral}
\end{equation}
where the last equality is \eqref{H_inverse_power}. The entire
dependence on $k$ remains in the factor $(k+a)^{-s}$, which comes from
the scaling property of the Mellin transform and not from any property
of the spectrum of $\widehat H$; the entire dependence on $\widehat H$
remains in a factor common to all terms. By \eqref{H_cancellation} and
\eqref{gamma_matrix_element}, the $k$-th term of
\eqref{eq:wick_version} equals
\begin{equation}
\left\langle q_f \middle|
\left(\frac{\widehat H}{\hbar}\right)^s
\int_{0}^{\infty}
\tau^{s-1}
e^{-(k+a)\tau\widehat H/\hbar}
\,d\tau
\middle|q_0\right\rangle
=
\frac{\Gamma(s)}{(k+a)^{s}}\,\delta(q_f-q_0),
\qquad
\Re(s)>0,
\label{eq:k_final}
\end{equation}
which is the Euclidean version of \eqref{Gn_final}. Each term thus
contributes the factor $(k+a)^{-s}$, and the sum over $k$ reconstructs
the Dirichlet series of $\zeta(s,a)$, which requires $\Re(s)>1$, as in
\eqref{sum_Gn}. On the right-hand side one sums first: the geometric
series produces the factor $(\mathbf 1-e^{-\tau\widehat H/\hbar})^{-1}$,
whose singularity at $\tau=0$ imposes the same condition $\Re(s)>1$
already in the integrand. That both orders give the same result is the
content of \eqref{eq:fubini_exchange}.
\end{remark}

\subsection{Spectral reduction and interpretation}
\label{subsec:spectral_reduction_hurwitz}

From the spectral point of view,
Proposition~\ref{prop:geometric_reduction} reduces to a scalar identity
for each spectral value. By the functional calculus, the operator
integrated in \eqref{eq:operator_hurwitz_final} is $I_s(\widehat H,a)$,
where, for $\lambda>0$,
\begin{equation}
\label{eq:scalar_kernel}
I_s(\lambda,a)
=
\int_{0}^{\infty}
\tau^{s-1}
\frac{
e^{-a\lambda\tau/\hbar}
}{
1-e^{-\lambda\tau/\hbar}
}
\,d\tau .
\end{equation}
The integrand behaves like $(\hbar/\lambda)\,\tau^{s-2}$ as
$\tau\to0^+$, so the condition $\Re(s)>1$ is necessary for each
spectral value, and not only for the bound \eqref{eq:geometric_bound};
it coincides with the half-plane of convergence of the Dirichlet series
\eqref{hurwitz_series}. The change of variable $x=\lambda\tau/\hbar$
reduces $I_s(\lambda,a)$ to the Mellin representation of the Hurwitz
zeta function, and by \eqref{hurwitz_integral},
\begin{equation}
\label{eq:scalar_kernel_final}
I_s(\lambda,a)
=
\Gamma(s)\,\zeta(s,a)
\left(
\frac{\hbar}{\lambda}
\right)^s,
\qquad
\Re(s)>1 .
\end{equation}
The dependence of the scalar kernel on $\lambda$ is exactly
$\lambda^{-s}$, and the factor $\Gamma(s)\zeta(s,a)$ does not depend on
the spectrum; this is why \eqref{eq:operator_hurwitz_final} is
proportional to $\widehat H^{-s}$.

The Hurwitz zeta function thus appears as the result of two
structurally distinct operations: the geometric sum over the time
rescalings $n+a$, which is where the construction introduces the
arithmetic structure, and the Mellin transform of the Euclidean
evolution. Upon multiplication by the prefactor,
\eqref{eq:operator_cancellation_hurwitz} cancels the spectral
dependence, as in Remark~\ref{rem:independence}. Therefore, the
appearance of $\zeta(s,a)$ should not be interpreted as an
identification between the Hurwitz zeta function and a spectral zeta
function of the Hamiltonian: the former arises from the sum over $n$,
whereas a spectral zeta function proper requires taking the trace over
the spectrum, as in Proposition~\ref{prop:spectral_zeta}.

\begin{remark}[Locality of the result]
\label{rem:locality}
The kernel $\Gamma(s)\zeta(s,a)\,\delta(q_f-q_0)$ of \eqref{eq:GE_final}
is a distribution: its restriction to the open set $q_f\neq q_0$
vanishes, and it has no pointwise value at $q_f=q_0$. In particular,
$\mathcal G^{\mathrm{N,E}}(s;q_f,q_0)$ does not describe any transition
amplitude between distinct positions, whatever the Hamiltonian: the
normalized transform is a multiple of the identity, and the dynamics of
$\widehat H$ leaves no trace in it. The unnormalized transform does,
because its kernel is proportional to that of $\widehat H^{-s}$, which
in general is not local. For the free particle of
Example~\ref{ex:free_particle}, this kernel is proportional to
$|q_f-q_0|^{2s-1}$, as \eqref{free_kernel} shows. To avoid handling
distributions in the intermediate steps, the whole derivation can be
formulated with matrix elements $\langle\varphi,\,\cdot\,\psi\rangle$
between vectors $\varphi,\psi\in\mathcal H$, passing to the position
representation only at the end, via \eqref{kernel_definition}.
\end{remark}

\begin{remark}[Zero modes and absence of a spectral gap]
\label{rem:zero_modes}
Condition \eqref{eq:lambda0_positive} is sufficient, but not necessary.
Three situations should be distinguished.
\begin{enumerate}
\item[\textup{(i)}] If $\inf\sigma(\widehat H)>0$,
Proposition~\ref{prop:geometric_reduction} applies: all operators are
bounded and the series and integrals converge in norm.

\item[\textup{(ii)}] If $\ker\widehat H=\{0\}$ but
$0\in\sigma(\widehat H)$, as for the free particle of
Example~\ref{ex:free_particle}, the operator
$(\mathbf 1-e^{-\tau\widehat H/\hbar})^{-1}$ is unbounded for every
$\tau>0$, because $1/(1-e^{-\lambda\tau/\hbar})$ is unbounded as
$\lambda\to0^+$ in $\sigma(\widehat H)$, and the norm argument no longer
applies. The identities \eqref{eq:operator_hurwitz_final} and
\eqref{eq:operator_cancellation_hurwitz} remain valid on
$D(\widehat H^{-s})$: the former in the sense of
Proposition~\ref{prop:hurwitz}(c), whose proof uses dominated
convergence with respect to the spectral measure instead of norm
bounds, and the latter by \eqref{H_cancellation}.

\item[\textup{(iii)}] If $\ker\widehat H\neq\{0\}$, the operator
$\mathbf 1-e^{-\tau\widehat H/\hbar}$ is not injective and its inverse
does not exist; moreover, $\widehat H^{-s}$ is not defined on the kernel
and, at $\lambda=0$, the time integral diverges. Since
$\ker\widehat H=(\operatorname{Ran}\widehat H)^{\perp}$, the
decomposition
\begin{equation}
\mathcal H
=
\ker(\widehat H)
\oplus
\overline{\operatorname{Ran}(\widehat H)}
\label{eq:zero_mode_decomposition}
\end{equation}
is a decomposition into invariant subspaces of $\widehat H$, and
\textup{(H2)} holds on the second summand. Removing the kernel does
not, however, create a spectral gap: the second summand may still be in
situation (ii).
\end{enumerate}
In situations (ii) and (iii) one can also introduce an infrared
regularization $\widehat H\to\widehat H+\varepsilon$, with
$\varepsilon>0$, which produces the gap
$\inf\sigma(\widehat H+\varepsilon)\ge\varepsilon$ and allows
Proposition~\ref{prop:geometric_reduction} to be applied. The
normalized version \eqref{eq:operator_cancellation_hurwitz} does not
depend on $\varepsilon$, and, under \textup{(H2)}, for
$\psi\in D(\widehat H^{-s})$ one has
$(\widehat H+\varepsilon)^{-s}\psi\to\widehat H^{-s}\psi$ as
$\varepsilon\to0^+$, by dominated convergence. The condition on the
spectrum is therefore not merely technical: it determines the natural
domain of the inverse complex powers that appear in the Mellin
representation.
\end{remark}

Finally, it should be emphasized that the Euclidean construction does
not by itself constitute a proof of a relation between the spectrum of
$\widehat H$ and the nontrivial zeros of the Riemann zeta function. What
is obtained rigorously under the above hypotheses is a connection
between the semigroup generated by the Hamiltonian, its functional
calculus, and the integral representation of the Hurwitz zeta function.
Its possible interpretation within a Hilbert--Pólya-type program
requires additional conditions on the spectrum of the operator
(Section~\ref{sec:riemann_connections}) and constitutes a separate
question.

\section{Decomposition of the $k$-th term via operator products and identity insertions}
\label{sec:k_decomposition}

Consider the $k$-th term of the Euclidean representation
\eqref{eq:wick_version}. For $k\in\mathbb N_0$ and $a>0$, let
\begin{equation}
\label{eq:kterm}
\mathcal G^{\mathrm{N,E}}_{k}(s;q_f,q_0)
=
\left\langle q_f\middle|
\left(\frac{\widehat{H}}{\hbar}\right)^s
\int_{0}^{\infty}
\tau^{s-1}
\exp\!\left[
-\frac{k+a}{\hbar}\widehat{H}\tau
\right]
d\tau
\middle|q_0\right\rangle ,
\end{equation}
so that
$\mathcal G^{\mathrm{N,E}}(s;q_f,q_0)
=\sum_{k}\mathcal G^{\mathrm{N,E}}_{k}(s;q_f,q_0)$. By
\eqref{eq:k_final}, each term equals
$\Gamma(s)(k+a)^{-s}\delta(q_f-q_0)$ for $\Re(s)>0$, and the sum
reconstructs $\Gamma(s)\zeta(s,a)\,\delta(q_f-q_0)$ for $\Re(s)>1$. In
this section the evolution factor is written as a product of $k+1$
semigroup factors, and resolutions of the identity in the position
representation are inserted. Each term is thereby expressed as a chain
of Euclidean kernels, whose relation to the path integral is made
precise afterwards. The entire dependence on $\widehat H$ lies in the
unnormalized part,
\[
\int_0^\infty\tau^{s-1}e^{-(k+a)\tau\widehat H/\hbar}\,d\tau
=\widehat{\mathcal G}^{\mathrm E}_k(s),
\]
which is the Euclidean transform of
Definition~\ref{def:mellin_transforms} with $n=k$; this is why the
decomposition is carried out on it.

\subsection{Factorization of the exponential operator}
\label{subsec:k_factorization}

By the semigroup property, which in the functional calculus is the
identity $e^{-(\alpha+\beta)\lambda}=e^{-\alpha\lambda}e^{-\beta\lambda}$,
for $\tau>0$ we have
\begin{equation}
\label{eq:exponential_factorization}
\exp\!\left[
-\frac{k+a}{\hbar}\widehat H\tau
\right]
=
\exp\!\left[
-\frac{a}{\hbar}\widehat H\tau
\right]
\exp\!\left[
-\frac{k}{\hbar}\widehat H\tau
\right],
\end{equation}
and the second factor is the $k$-th power of the elementary semigroup
operator,
\begin{equation}
\label{eq:k_product}
\exp\!\left[
-\frac{k}{\hbar}\widehat H\tau
\right]
=
\prod_{j=1}^{k}
\exp\!\left[
-\frac{1}{\hbar}\widehat H\tau
\right],
\end{equation}
with the convention that for $k=0$ the empty product is the identity.
Consequently,
\begin{equation}
\label{eq:complete_factorization}
\exp\!\left[
-\frac{k+a}{\hbar}\widehat H\tau
\right]
=
\exp\!\left[
-\frac{a}{\hbar}\widehat H\tau
\right]
\prod_{j=1}^{k}
\exp\!\left[
-\frac{1}{\hbar}\widehat H\tau
\right].
\end{equation}
This factorization separates the contribution associated with the shift
$a$ from the $k$ elementary evolutions of duration $\tau$; the total
Euclidean time is $(k+a)\tau$.

To represent these products by means of kernels, we introduce the
resolution of the identity in the position representation of
$L^{2}(\mathbb R^{d})$,
\begin{equation}
\label{eq:identity_position}
\mathbf 1
=
\int_{\mathbb{R}^{d}} dq\, |q\rangle\langle q|,
\end{equation}
understood, as in Subsection~\ref{subsec:matrix_elements}, in the sense
of integral kernels. Inserting it between the factors requires that
they have kernels that can be composed, so we shall assume:
\begin{enumerate}
\item[\textup{(K)}] For each $\tau>0$, the operator
$e^{-\tau\widehat H/\hbar}$ has an integral kernel, that is, a
measurable function
\begin{equation}
\label{eq:euclidean_kernel}
K(q',q;\tau)
=
\left\langle q'\middle|
e^{-\tau\widehat H/\hbar}
\middle|q\right\rangle
\end{equation}
such that $(e^{-\tau\widehat H/\hbar}\psi)(q')=\int K(q',q;\tau)\psi(q)\,dq$;
moreover, $\int|K(q'',q';\tau')|\,|K(q',q;\tau)|\,dq'<\infty$ for all
$\tau,\tau'>0$ and almost all $q,q''$.
\end{enumerate}
Under \textup{(K)}, the semigroup property translates into the
Chapman--Kolmogorov equation,
\begin{equation}
\label{eq:chapman_kolmogorov}
K(q'',q;\tau+\tau')
=
\int_{\mathbb R^{d}}
K(q'',q';\tau')\,K(q',q;\tau)\,dq' .
\end{equation}
The hypothesis holds, for example, for the Schrödinger operators
$\widehat H=-\frac{\hbar^{2}}{2m}\Delta+V$ with $V$ locally integrable
and bounded below, $V\ge V_{\min}$. By the Feynman--Kac formula
\eqref{eq:feynman_kac}, their kernel is positive and dominated by the
free kernel:
\begin{equation}
\label{eq:kernel_domination}
0\le K(q',q;\tau)\le e^{-\tau V_{\min}/\hbar}\,K_0(q',q;\tau),
\qquad
K_0(q',q;\tau)
=\left(\frac{m}{2\pi\hbar\tau}\right)^{d/2}
\exp\!\left(-\frac{m|q'-q|^{2}}{2\hbar\tau}\right).
\end{equation}
The kernel associated with the shift $a$ is simply $K(q',q;a\tau)$.

Applying \eqref{eq:chapman_kolmogorov} $k$ times to
\eqref{eq:complete_factorization} gives, for $k\ge1$,
\begin{equation}
\label{eq:full_kernel_decomposition}
K\big(q_f,q_0;(k+a)\tau\big)
=
\int_{\mathbb R^{dk}}
dq_1\cdots dq_k\;
K(q_f,q_k;a\tau)
\prod_{j=0}^{k-1}
K(q_{j+1},q_j;\tau),
\end{equation}
and, for $k=0$, simply $K(q_f,q_0;a\tau)$. The chain contains $k+1$
kernels, namely $k$ elementary ones of duration $\tau$ and the one for
the shift, of duration $a\tau$, and $k$ intermediate points
$q_1,\dots,q_k$. The endpoint $q_f$ belongs to the last kernel and does
not coincide with any of the intermediate points. Each insertion of the
identity introduces an intermediate variable, and integration over it
implements the composition of the kernels. For a translation-invariant
Hamiltonian, such as that of the free particle, $K(q',q;\tau)$ depends
only on $q'-q$, and the composition is a convolution.

\subsection{Mellin transform of the chain}
\label{subsec:k_mellin_chain}

Substituting \eqref{eq:full_kernel_decomposition} into the kernel of
$\widehat{\mathcal G}^{\mathrm E}_k(s)$ gives
\begin{equation}
\label{eq:k_kernel_representation}
\left\langle q_f\middle|\widehat{\mathcal G}^{\mathrm E}_k(s)\middle|q_0\right\rangle
=
\int_0^\infty
\tau^{s-1}\,d\tau
\int_{\mathbb R^{dk}}
dq_1\cdots dq_k\;
K(q_f,q_k;a\tau)
\prod_{j=0}^{k-1}
K(q_{j+1},q_j;\tau),
\end{equation}
in the sense of \eqref{kernel_definition}, provided the iterated
integral converges absolutely; for positive kernels, such as those of
\eqref{eq:kernel_domination}, it suffices to check this for real $s$.
The decomposition is exact for every $k$: by
\eqref{eq:chapman_kolmogorov}, the integral over the intermediate points
reconstructs $K(q_f,q_0;(k+a)\tau)$ without any approximation, and the
change of variable $T=(k+a)\tau$ gives, as in
\eqref{eq:k_scaled_integral},
\begin{equation}
\label{eq:k_zeta_factor}
\left\langle q_f\middle|\widehat{\mathcal G}^{\mathrm E}_k(s)\middle|q_0\right\rangle
=
\frac{1}{(k+a)^{s}}
\int_0^\infty T^{s-1}K(q_f,q_0;T)\,dT
=
\frac{\Gamma(s)\,\hbar^{s}}{(k+a)^{s}}
\left\langle q_f\middle|\widehat H^{-s}\middle|q_0\right\rangle ,
\end{equation}
where the last equality is the kernel of \eqref{H_inverse_power}. The
chain of kernels therefore provides no additional information on the
dependence on $k$, which reduces to the factor $(k+a)^{-s}$.

In the normalized version, the prefactor $(\widehat H/\hbar)^{s}$ can
formally be absorbed into the last kernel of the chain, replacing
$K(q_f,q_k;a\tau)$ by the kernel of
$(\widehat H/\hbar)^{s}e^{-a\tau\widehat H/\hbar}$. This form is valid in
the strong sense on $D(\widehat H^{s})$, but in general not in operator
norm. If $\sigma(\widehat H)$ contains a half-line $[c,\infty)$, as for
the free particle, then, for sufficiently small $\tau$,
\[
\big\|\widehat H^{s}e^{-a\tau\widehat H/\hbar}\big\|
=\sup_{\lambda\in\sigma(\widehat H)}\lambda^{\Re(s)}e^{-a\tau\lambda/\hbar}
=\left(\frac{\Re(s)\,\hbar}{e\,a\tau}\right)^{\Re(s)},
\]
which grows like $\tau^{-\Re(s)}$ as $\tau\to0^+$, so that the
integrand ceases to be norm-integrable near $\tau=0$. This is why it is
preferable to decompose the unnormalized part and apply the prefactor
at the end. Doing so, \eqref{eq:k_zeta_factor} and
\eqref{H_cancellation} reproduce \eqref{eq:k_final}: the entire chain
collapses to $\Gamma(s)(k+a)^{-s}\delta(q_f-q_0)$, whatever
$\widehat H$ is.

\subsection{Relation to a path-integral representation}
\label{subsec:k_path_integral}

Expression \eqref{eq:full_kernel_decomposition} has the form of a time
discretization of a Euclidean evolution: each factor
$K(q_{j+1},q_j;\tau)$ is the Euclidean transition amplitude between two
consecutive positions. However, for every $k$ the expression is an exact
composition of kernels of a semigroup, and not an approximation of a
path integral.

A path integral arises in a different way. One fixes a total Euclidean
time $T$, divides it into $N$ intervals of duration $\varepsilon=T/N$,
and replaces the exact kernel of each interval by a short-time
approximation, for example
$e^{-\varepsilon V(q')/2\hbar}K_0(q',q;\varepsilon)e^{-\varepsilon V(q)/2\hbar}$.
In the limit $N\to\infty$ with $T$ fixed, the Trotter product formula
leads, for the Schrödinger operators above, to the Feynman--Kac formula
\cite{Simon2005},
\begin{equation}
\label{eq:feynman_kac}
K(q_f,q_0;T)
=
\int
\exp\!\left[
-\frac{1}{\hbar}\int_0^T V\big(\omega(t)\big)\,dt
\right]
d\mu^{T}_{q_0,q_f}(\omega),
\end{equation}
where $\mu^{T}_{q_0,q_f}$ is the Wiener measure conditioned on paths
with $\omega(0)=q_0$ and $\omega(T)=q_f$ (a Brownian bridge with
diffusion coefficient $\hbar/m$), whose total mass is
$K_0(q_f,q_0;T)$. Formally, \eqref{eq:feynman_kac} is the Euclidean path
integral $\int\mathcal D[q]\,e^{-S_E[q]/\hbar}$, with action
$S_E[q]=\int_0^T\big(\frac m2|\dot q|^{2}+V(q)\big)\,dt$. This is a
further advantage of the Euclidean representation: in real time, the
Feynman integral cannot be defined as an integral with respect to a
complex measure of bounded variation on path space \cite{Cameron1960},
whereas in Euclidean time the Wiener measure makes it rigorous.

The sum over $k$ is not that limit: as $k$ increases, the total time
$(k+a)\tau$ grows, while the duration $\tau$ of each interval stays
fixed. This is why, as \eqref{eq:k_zeta_factor} shows, the chain
structure disappears after the Mellin transform. Summing over $k$ gives,
for $\Re(s)>1$,
\begin{equation}
\label{eq:zeta_path_integral}
\sum_{k=0}^{\infty}
\left\langle q_f\middle|\widehat{\mathcal G}^{\mathrm E}_k(s)\middle|q_0\right\rangle
=
\zeta(s,a)
\int_0^\infty T^{s-1}K(q_f,q_0;T)\,dT,
\end{equation}
provided the integral on the right-hand side converges. The
path-integral content of the construction therefore lies in the Mellin
transform of the heat kernel, which can be written by means of
\eqref{eq:feynman_kac}, and the factor $\zeta(s,a)$ comes solely from
the sum over $k$.

\begin{remark}[Domain of validity of \eqref{eq:zeta_path_integral}]
\label{rem:zeta_path_domain}
The series requires $\Re(s)>1$, whereas the convergence of the integral
depends on the behavior of $K(q_f,q_0;T)$. For $q_f\neq q_0$, by
\eqref{eq:kernel_domination}, the kernel decays like
$e^{-m|q_f-q_0|^{2}/(2\hbar T)}$ as $T\to0^+$, so it is the behavior as
$T\to\infty$ that decides. For the free particle in dimension $d$,
$K_0(q_f,q_0;T)\sim(m/2\pi\hbar T)^{d/2}$, and the integral converges
if and only if $\Re(s)<d/2$; in that case,
\[
\int_0^\infty T^{s-1}K_0(q_f,q_0;T)\,dT
=\left(\frac{m}{2\pi\hbar}\right)^{d/2}
\Gamma\Big(\frac d2-s\Big)
\left(\frac{m|q_f-q_0|^{2}}{2\hbar}\right)^{s-d/2},
\]
which for $d=1$ coincides with $\Gamma(s)\hbar^{s}$ times the kernel
\eqref{free_kernel}. The common region with $\Re(s)>1$ is therefore
empty for $d=1,2$, and in that case \eqref{eq:zeta_path_integral} makes
sense only by analytic continuation; for $d\ge3$ it is the strip
$1<\Re(s)<d/2$. With a spectral gap, as for the harmonic oscillator of
Example~\ref{ex:oscillator}, the kernel decays exponentially as
$T\to\infty$, and the integral converges for every $s$ if
$q_f\neq q_0$.
\end{remark}

\subsection{Connection with the Hurwitz and Riemann zeta functions}
\label{subsec:k_zeta_connection}

The discrete label $k$ enters the evolution operator through the factor
$\exp[-(k+a)\tau\widehat H/\hbar]$, that is, through the family of time
rescalings $n+a$ with which the construction begins; the decomposition
into chains of kernels does not change this origin. By
\eqref{eq:k_scaled_integral}, or by \eqref{eq:k_zeta_factor}, each term
produces the factor $(k+a)^{-s}$, and the sum over $k$ gives the series
\eqref{hurwitz_series} of $\zeta(s,a)$ for $\Re(s)>1$. The Riemann zeta
function appears in the case $a=1$, in which $\zeta(s,1)=\zeta(s)$.
Thus, the structure of operator products and identity insertions does
not replace the zeta function by a different object, but provides a
representation of each of the terms whose sum reconstructs the Hurwitz
series.

Finally, this construction should be interpreted as an operatorial
representation of the Mellin structure that generates the zeta series.
By itself it does not establish a spectral relation between the zeros
of $\zeta(s)$ and the spectrum of $\widehat H$: in the normalized
version the dependence on $\widehat H$ disappears
(Remark~\ref{rem:independence}), and in \eqref{eq:zeta_path_integral}
it factors out, separated from $\zeta(s,a)$. Any connection with a
Hilbert--Pólya-type realization requires additional conditions on the
operator and its spectrum (Section~\ref{sec:riemann_connections}).

\section{Insertion of the identity in momentum space and path-integral-type construction}
\label{sec:momentum_path_integral}

In Section~\ref{sec:k_decomposition}, each term of the Euclidean
representation was written as a chain of kernels in the position
representation. In this section we additionally insert resolutions of
the identity in the momentum representation, which gives a phase-space
representation, and we make precise in what sense it leads to a path
integral. We use the notation of that section: the $k$-th term is
$\mathcal G^{\mathrm{N,E}}_k(s;q_f,q_0)$, defined in \eqref{eq:kterm},
and its unnormalized part is $\widehat{\mathcal G}^{\mathrm E}_k(s)$. To
simplify the notation we work in dimension $d=1$; in dimension $d$ it
suffices to replace $2\pi\hbar$ by $(2\pi\hbar)^d$ in the momentum
measures.

The index $k$ belongs to the arithmetic structure of the zeta function:
it is the index of the Dirichlet series \eqref{hurwitz_series}, and not
a continuous parameter. By \eqref{eq:complete_factorization}, it also
counts the number of compositions of the elementary semigroup operator
$e^{-\tau\widehat H/\hbar}$ that appear in the $k$-th term, and this
second reading does not modify the first. The corresponding chain in the
position representation is \eqref{eq:full_kernel_decomposition}, with
$k$ elementary kernels, the kernel of the shift $a$, and $k$
intermediate points.

\subsection{Insertion of the identity in momentum space}
\label{subsec:momentum_insertion}

With momentum eigenstates normalized according to
$\langle p|p'\rangle=\delta(p-p')$, we have
\begin{equation}
\label{eq:identity_momentum}
\mathbf{1}
=
\int_{\mathbb R}dp\,
|p\rangle\langle p|,
\qquad
\langle q|p\rangle
=
\frac{1}{\sqrt{2\pi\hbar}}\,
e^{ipq/\hbar}.
\end{equation}
The alternative convention $\langle q|p\rangle=e^{ipq/\hbar}$ goes
together with the measure $dp/(2\pi\hbar)$. Combining the measure of
one convention with the states of the other introduces a spurious
factor $1/(2\pi\hbar)$.

Inserting \eqref{eq:identity_momentum} into the kernel
\eqref{eq:euclidean_kernel} gives an exact representation. Under
hypothesis \textup{(K)}, and if $K(\,\cdot\,,q;\tau)$ is integrable, as
is the case for the Schrödinger operators of
Section~\ref{sec:k_decomposition}, we define the mixed symbol
\begin{equation}
\label{eq:mixed_symbol}
\sigma_\tau(p,q)
=
\frac{\langle p|e^{-\tau\widehat H/\hbar}|q\rangle}{\langle p|q\rangle}
=
\int_{\mathbb R}e^{-ip(q'-q)/\hbar}\,K(q',q;\tau)\,dq',
\end{equation}
which is the Fourier transform of the kernel with respect to the
displacement $q'-q$. By the Fourier inversion formula,
\begin{equation}
\label{eq:momentum_insertion_exact}
\left\langle q'\middle|
e^{-\tau\widehat H/\hbar}
\middle|q\right\rangle
=
\int_{\mathbb R}\frac{dp}{2\pi\hbar}\,
e^{ip(q'-q)/\hbar}\,
\sigma_\tau(p,q),
\end{equation}
in the sense of distributions, and pointwise when
$\sigma_\tau(\,\cdot\,,q)$ is integrable. The factor
$e^{ip(q'-q)/\hbar}$ already contains the phase of $\langle p|q\rangle$,
so it must not be multiplied in addition by
$\langle p|e^{-\tau\widehat H/\hbar}|q\rangle$, which contains it again.

For the Schrödinger operators
$\widehat H=\frac{\hat p^{2}}{2m}+V(\hat q)$, the mixed symbol is
approximated, for small $\tau$, by $e^{-\tau H(p,q)/\hbar}$, where
$H(p,q)=\frac{p^{2}}{2m}+V(q)$ is the classical Hamiltonian with the
potential evaluated at the initial point. This approximation
corresponds to
$e^{-\tau\widehat H/\hbar}\simeq e^{-\tau\hat p^{2}/2m\hbar}\,e^{-\tau V(\hat q)/\hbar}$,
and for $V=0$ it is an equality. Thus,
\begin{equation}
\label{eq:elementary_kernel}
\left\langle q'\middle|
e^{-\tau\widehat H/\hbar}
\middle|q\right\rangle
\simeq
\int\frac{dp}{2\pi\hbar}
\exp\left[
\frac{i}{\hbar}p(q'-q)
-\frac{\tau}{\hbar}H(p,q)
\right],
\qquad
\tau\to0^+ .
\end{equation}
The symbol $\simeq$ denotes a short-time approximation, not an
identity: its error grows with $\tau$ and ceases to be small when $\tau$
is of the order of the intrinsic scales of $\widehat H$. For
Hamiltonians with products of $\hat q$ and $\hat p$, such as the
Berry--Keating Hamiltonian, the symbol also depends on an ordering
prescription, which must be fixed explicitly.

\subsection{Phase-space representation of the $k$-th term}
\label{subsec:phase_space_k}

Inserting \eqref{eq:momentum_insertion_exact} into each of the $k+1$
kernels of \eqref{eq:full_kernel_decomposition}, with $q_{k+1}=q_f$,
gives the exact representation
\begin{equation}
\label{eq:phase_space_chain}
K\big(q_f,q_0;(k+a)\tau\big)
=
\int
\prod_{j=1}^{k}dq_j
\prod_{j=0}^{k}\frac{dp_j}{2\pi\hbar}\,
\exp\left[
\frac{i}{\hbar}\sum_{j=0}^{k}p_j(q_{j+1}-q_j)
\right]
\sigma_{a\tau}(p_k,q_k)
\prod_{j=0}^{k-1}\sigma_\tau(p_j,q_j),
\end{equation}
understood as an iterated integral. It contains $k$ intermediate
position variables and $k+1$ momentum variables, one per kernel; for
$k=0$ it reduces to \eqref{eq:momentum_insertion_exact} with $a\tau$ in
place of $\tau$. For each finite $k$ it is a finite-dimensional
integral, without any approximation.

Replacing each mixed symbol in \eqref{eq:phase_space_chain} by its
approximation \eqref{eq:elementary_kernel} is not justified inside the
Mellin transform, because there $\tau$ ranges over the whole interval
$(0,\infty)$ and the duration of each interval of the chain is $\tau$
itself, which in general is not small. For the same reason, the limit
$k\to\infty$ is not a continuum limit: as $k$ increases, the number of
intervals grows, but their duration $\tau$ stays fixed and the total
time $(k+a)\tau$ grows (Subsection~\ref{subsec:k_path_integral}).

\subsection{Continuum limit and phase-space path integral}
\label{subsec:phase_space_limit}

The path integral arises when the total Euclidean time $T$ is fixed and
divided into $N$ intervals of duration $\varepsilon=T/N$, on each of
which \eqref{eq:elementary_kernel} is valid as $N\to\infty$:
\begin{equation}
\label{eq:phase_space_limit}
K(q_f,q_0;T)
=
\lim_{N\to\infty}
\int
\prod_{j=1}^{N-1}dq_j
\prod_{j=0}^{N-1}\frac{dp_j}{2\pi\hbar}\,
\exp\left\{
\sum_{j=0}^{N-1}
\left[
\frac{i}{\hbar}p_j(q_{j+1}-q_j)
-\frac{\varepsilon}{\hbar}H(p_j,q_j)
\right]
\right\},
\end{equation}
with $q_N=q_f$. For $H(p,q)=\frac{p^{2}}{2m}+V(q)$, the Gaussian
integrals over the momenta are exact,
\[
\int\frac{dp}{2\pi\hbar}
\exp\left[
\frac{i}{\hbar}p(q'-q)-\frac{\varepsilon p^{2}}{2m\hbar}
\right]
=K_0(q',q;\varepsilon),
\]
and each term of the sequence in \eqref{eq:phase_space_limit} is a
Trotter product of factors
$K_0(q_{j+1},q_j;\varepsilon)\,e^{-\varepsilon V(q_j)/\hbar}$, whose
limit is the Feynman--Kac formula \eqref{eq:feynman_kac}. The functional
notation
\[
\prod_{j=1}^{N-1}dq_j
\prod_{j=0}^{N-1}\frac{dp_j}{2\pi\hbar}
\;\longrightarrow\;
\mathcal{D}q\,\mathcal{D}p
\]
abbreviates this limit, and \eqref{eq:phase_space_limit} is written
formally as
\[
K(q_f,q_0;T)
=
\int_{q(0)=q_0}^{q(T)=q_f}
\mathcal{D}q\,\mathcal{D}p\,
\exp\left[
\frac{i}{\hbar}\int_0^T p\,\dot q\,dt
-\frac{1}{\hbar}\int_0^T H(p,q)\,dt
\right].
\]
The phase-space measure is only formal; the configuration-space
version, obtained after integrating out the momenta, is the one that the
Wiener measure makes rigorous (Remark~\ref{rem:continuum_formal}).

In the $k$-th term, the evolution has duration $T_k=(k+a)\tau$, and the
discretization uses steps $\varepsilon_k=T_k/N$. The number of steps
$N$ is independent of the index $k$: $k$ identifies the term
$(k+a)^{-s}$ of the Dirichlet series, and $N$ only controls the
discretization. The limit $N\to\infty$ is taken with $k$ and $\tau$
fixed, inside the Mellin transform, and does not modify the sum over
$k$. Since, by \eqref{eq:k_kernel_representation} and
\eqref{eq:full_kernel_decomposition}, the kernel of
$\widehat{\mathcal G}^{\mathrm E}_k(s)$ is the Mellin transform in
$\tau$ of $K(q_f,q_0;T_k)$, one obtains formally
\begin{equation}
\label{eq:zeta_k_path}
\left\langle q_f\middle|\widehat{\mathcal G}^{\mathrm E}_k(s)\middle|q_0\right\rangle
=
\int_{0}^{\infty}d\tau\,\tau^{s-1}
\int_{q(0)=q_0}^{q(T_k)=q_f}
\mathcal{D}q\,\mathcal{D}p\,
\exp\left[
\frac{i}{\hbar}\int_0^{T_k} p\,\dot q\,dt
-\frac{1}{\hbar}\int_0^{T_k} H(p,q)\,dt
\right],
\end{equation}
with $T_k=(k+a)\tau$, provided the integral in $\tau$ converges
(Remark~\ref{rem:zeta_path_domain}). The index $k$ enters only through
the duration $T_k$, and the change of variable $T=(k+a)\tau$ of
\eqref{eq:k_scaled_integral} takes it out of the path integral: the
$k$-th term is $(k+a)^{-s}$ times the Mellin transform of a path
integral that does not depend on $k$, as in \eqref{eq:k_zeta_factor}.
The different values of $k$ therefore do not give different path
integrals, but the same one multiplied by $(k+a)^{-s}$. Summing over
$k$, for $\Re(s)>1$ and provided the integral in $T$ converges, one
obtains the functional form of \eqref{eq:zeta_path_integral}:
\begin{equation}
\label{eq:zeta_path_integral_formal}
\sum_{k=0}^{\infty}
\left\langle q_f\middle|\widehat{\mathcal G}^{\mathrm E}_k(s)\middle|q_0\right\rangle
=
\zeta(s,a)
\int_{0}^{\infty}dT\,T^{s-1}
\int_{q(0)=q_0}^{q(T)=q_f}
\mathcal{D}q\,\mathcal{D}p\,
\exp\left[
\frac{i}{\hbar}\int_0^T p\,\dot q\,dt
-\frac{1}{\hbar}\int_0^T H(p,q)\,dt
\right].
\end{equation}
The factor $\zeta(s,a)$ remains outside the path integral, which depends
on $\widehat H$ and on the endpoints $q_0$ and $q_f$. In the normalized
version, the prefactor $(\widehat H/\hbar)^{s}$ cancels this dependence
and the sum equals $\Gamma(s)\zeta(s,a)\,\delta(q_f-q_0)$, as in
\eqref{eq:GE_final}.

\begin{remark}[Meaning of the continuum limit]
\label{rem:continuum_formal}
The continuum notation suggests reading the exponents of
\eqref{eq:phase_space_limit} as Riemann sums over differentiable paths,
with $q_{j+1}-q_j=\varepsilon\,\dot q(t_j)+O(\varepsilon^{2})$, so that
$\sum_j p_j(q_{j+1}-q_j)\to\int_0^T p\,\dot q\,dt$ and
$\varepsilon\sum_j H(p_j,q_j)\to\int_0^T H\,dt$. This reading is not
correct for the paths that determine the limit. Under the conditioned
Wiener measure $\mu^{T}_{q_0,q_f}$ of \eqref{eq:feynman_kac}, normalized
to unit mass, each increment $q_{j+1}-q_j$, with $q_j=\omega(t_j)$ and
$t_j=j\varepsilon$, is Gaussian with variance
$(\hbar\varepsilon/m)(1-1/N)$, that is, of order $\varepsilon^{1/2}$
and not $\varepsilon$, and almost all paths are continuous but nowhere
differentiable \cite{PaleyWienerZygmund1933}. Consequently, if
$\mathbb E$ denotes the expectation with respect to this measure,
\[
\mathbb E\left[\,\sum_{j=0}^{N-1}\frac{m(q_{j+1}-q_j)^{2}}{2\hbar\varepsilon}\right]
=\frac{N-1}{2}+\frac{m(q_f-q_0)^{2}}{2\hbar T},
\]
where the second term is the action of the classical, straight-line
path, divided by $\hbar$. The discretized kinetic action therefore grows
like $N/2$: the factor
$\exp\big[-\sum_j m(q_{j+1}-q_j)^{2}/2\hbar\varepsilon\big]$ tends to
zero, while the product of the normalization factors
$(m/2\pi\hbar\varepsilon)^{1/2}$ of the kernels $K_0$ diverges. Only
their product has a limit, which is the Wiener measure; neither
$e^{-S_E[q]/\hbar}$, with the action of
Subsection~\ref{subsec:k_path_integral}, nor $\mathcal{D}q$ exists
separately. The continuum formulas are therefore a notation for the
limits \eqref{eq:phase_space_limit} and \eqref{eq:feynman_kac}, and
calculations must be carried out in their discretized version.
\end{remark}

\subsection{Spectral zeta functions and periodic path integrals}
\label{subsec:zeta_partition}

Zeta functions appear as numbers, and not as kernels, when a trace is
taken. Under \textup{(H3)}, the operator $e^{-T\widehat H/\hbar}$ is
trace class for every $T>0$ (Proposition~\ref{prop:spectral_zeta}(a)),
and if \textup{(K)} also holds,
\begin{equation}
\label{eq:trace_kernel}
\operatorname{Tr}\big(e^{-T\widehat H/\hbar}\big)
=\int_{\mathbb R}K(q,q;T)\,dq,
\qquad
K(q,q;T)=\int_{\mathbb R}\big|K(q',q;T/2)\big|^{2}\,dq',
\end{equation}
where the diagonal of the kernel is defined by means of
\eqref{eq:chapman_kolmogorov}. Indeed, $e^{-T\widehat H/\hbar}$ is the
square of the Hilbert--Schmidt operator $e^{-T\widehat H/2\hbar}$, whose
kernel satisfies $K(q,q';T/2)=\overline{K(q',q;T/2)}$ because this
operator is self-adjoint, and its trace is the square of the
Hilbert--Schmidt norm of that operator. The trace identifies the
endpoints of the paths, so that, formally,
\begin{equation}
\label{eq:periodic_path}
\operatorname{Tr}\big(e^{-T\widehat H/\hbar}\big)
=\oint\mathcal{D}q\,\mathcal{D}p\,
e^{-S_E[q,p;T]/\hbar},
\end{equation}
where $\oint$ denotes paths with $q(T)=q(0)$, integrated also over the
initial point. This closure condition comes from the trace in the
position representation; the momenta are not subject to any boundary
condition, although a compatible periodic prescription may be adopted.
Here
\begin{equation}
\label{eq:euclidean_action}
S_E[q,p;T]=\int_0^T\big[-i\,p\,\dot q+H(p,q)\big]\,dt
\end{equation}
is the Euclidean phase-space action, which is complex because of the
term $-ip\dot q$. Integrating out the momenta gives the real action
$\int_0^T\big(\frac m2\dot q^{2}+V(q)\big)\,dt$, and
\eqref{eq:periodic_path} is rigorous in the form \eqref{eq:feynman_kac},
with $q_f=q_0=q$ integrated over $q$. By \eqref{heat_kernel_zeta}, for
$\Re(s)>s_0$,
\begin{equation}
\label{eq:zeta_path}
\zeta_{\widehat H}(s)
=\frac{1}{\Gamma(s)\,\hbar^{s}}
\int_0^\infty T^{s-1}
\left[\oint\mathcal{D}q\,\mathcal{D}p\,e^{-S_E[q,p;T]/\hbar}\right]dT .
\end{equation}
The Mellin transform runs over all Euclidean time scales, and the path
integral sums over the closed paths of duration $T$.

\begin{remark}[Interchange of the Mellin transform and the path integral]
\label{rem:mellin_path_exchange}
Bringing the integral in $T$ inside the path integral requires care,
because the path space depends on $T$: the paths are defined on
$[0,T]$. If they are reparametrized on $[0,1]$ by $u=t/T$, the term
$\oint p\,dq$ does not change and the action becomes linear in $T$,
\[
S_E=-i\oint p\,dq+T\,\langle H\rangle,
\qquad
\langle H\rangle=\int_0^1 H\big(p(u),q(u)\big)\,du,
\]
where $\langle H\rangle$ is the mean value of the Hamiltonian along the
path. Formally, the interchange then gives
\begin{equation}
\label{eq:zeta_path_formal}
\zeta_{\widehat H}(s)
=\oint\mathcal{D}q\,\mathcal{D}p\;
e^{\frac{i}{\hbar}\oint p\,dq}\,\langle H\rangle^{-s},
\end{equation}
so that each closed path contributes the mean value of $H$ along it
raised to the power $-s$. This expression is, however, purely formal. In
the discretized version with $N$ intervals, the measure
$\prod_j dq_j\,dp_j/(2\pi\hbar)$ does not depend on $T$, but this is not
enough for the interchange: the integrals must also converge
absolutely. If $\langle H\rangle$ is a positive definite quadratic form
in the $2N$ phase-space variables, as for the oscillator, integrability
of $\langle H\rangle^{-\Re(s)}$ at infinity requires $\Re(s)>N$, whereas
near the origin, where $\langle H\rangle$ vanishes, it requires
$\Re(s)<N$: there is no region of absolute convergence at all. Even if
the origin is regularized, no fixed $s$ satisfies the condition
$\Re(s)>N$ as $N\to\infty$. This is why the integral in $T$ must be
kept outside the path integral, as in \eqref{eq:zeta_path}.
\end{remark}

For an operator with spectrum $\{\hbar\omega\,n\}_{n\ge1}$, such as
$\hbar\omega(\widehat N+1)$,
\begin{equation}
\label{zp}
\zeta_{\widehat H}(s)
=(\hbar\omega)^{-s}\sum_{n=1}^{\infty}\frac{1}{n^{s}}
=(\hbar\omega)^{-s}\,\zeta(s),
\qquad
\Re(s)>1,
\end{equation}
so that \eqref{eq:zeta_path} then represents the Riemann zeta function.
As seen in Subsection~\ref{subsec:hilbert_polya}, this identification is
trivial: it realizes the Dirichlet series of $\zeta$, and not its zeros.

In the construction of this paper, $\Gamma(s)\zeta(s,a)$ appears in the
same way, with an auxiliary oscillator in place of $\widehat H$. To
obtain it as a number, without the factor $\delta(q_f-q_0)$, one must
take the trace over that oscillator: by
Remark~\ref{rem:partial_trace}, the sum over $k$ is the trace over an
oscillator with spectrum $\{k+a\}_{k\ge0}$. With energies in units of
$\hbar\omega$,
\[
\sum_{k=0}^{\infty}e^{-(k+a)\omega\tau}
=\frac{e^{-a\omega\tau}}{1-e^{-\omega\tau}}
=e^{-(a-\frac12)\omega\tau}\,Z_{\mathrm{osc}}(\tau),
\qquad
Z_{\mathrm{osc}}(\tau)
=\operatorname{Tr}e^{-\tau\widehat H_{\mathrm{osc}}/\hbar}
=\frac{1}{2\sinh(\omega\tau/2)},
\]
where $Z_{\mathrm{osc}}$ is the partition function of the harmonic
oscillator
$\widehat H_{\mathrm{osc}}=\frac{\hat p^{2}}{2m}+\frac{m\omega^{2}\hat q^{2}}{2}$
of Example~\ref{ex:oscillator}. By \eqref{eq:trace_kernel},
$Z_{\mathrm{osc}}(\tau)=\int K(q,q;\tau)\,dq$ with the Mehler kernel,
and by \eqref{eq:periodic_path} it is the path integral over periodic
paths. By \eqref{hurwitz_integral}, for $\Re(s)>1$,
\begin{equation}
\label{eq:zeta_partition_function}
\Gamma(s)\,\zeta(s,a)
=
\omega^{s}
\int_{0}^{\infty}d\tau\,\tau^{s-1}e^{-(a-\frac12)\omega\tau}
\oint\mathcal{D}q\,\mathcal{D}p\,
\exp\left[
\frac{i}{\hbar}\oint p\,\dot q\,dt
-\frac{1}{\hbar}\int_0^{\tau}H_{\mathrm{osc}}(p,q)\,dt
\right],
\end{equation}
where, as in \eqref{eq:periodic_path}, $\oint$ denotes periodic paths.
For $a=1$ one obtains $\Gamma(s)\zeta(s)$; the factor
$e^{-(a-\frac12)\omega\tau}$ shifts the ground-state energy, and for
$a=1$ it corresponds to
$\widehat H_{\mathrm{osc}}+\frac{\hbar\omega}{2}=\hbar\omega(\widehat N+1)$.

This is the precise sense in which the zeta function admits a
path-integral-type representation: $\Gamma(s)\zeta(s,a)$ is the Mellin
transform of a partition function. The path integral is, however, that
of the auxiliary oscillator, and not that of $\widehat H$, which does
not enter \eqref{eq:zeta_partition_function}. Moreover, what the
oscillator realizes spectrally is the Dirichlet series of $\zeta$, not
its zeros (Remark~\ref{rem:hilbert_polya}).

\subsection{Interpretation}
\label{subsec:momentum_interpretation}

The construction can be summarized in the scheme
\begin{equation}
\label{eq:zeta_scheme}
\boxed{
\begin{array}{c}
\text{Dirichlet series}\\[1mm]
\displaystyle\sum_{k=0}^{\infty}\frac{1}{(k+a)^{s}}
\end{array}
\;\longleftrightarrow\;
\begin{array}{c}
\text{Euclidean evolutions}\\[1mm]
\displaystyle\sum_{k=0}^{\infty}e^{-(k+a)\tau\widehat H/\hbar}
\end{array}
\;\longrightarrow\;
\begin{array}{c}
\zeta(s,a)\times\text{Mellin transform}\\
\text{of the path integral of }\widehat H
\end{array}
}
\end{equation}
The index $k$ retains its meaning as the index of the Dirichlet series
and, in addition, counts the compositions of the elementary semigroup
operator; it is not the number of steps of a continuum limit. The path
integral of $\widehat H$ appears only in the Mellin transform of the
kernel, separated from the factor $\zeta(s,a)$. The construction
therefore does not assert that the Riemann zeta function is a path
integral of $\widehat H$. It shows that each term of its Dirichlet
series admits an operatorial representation that can be expanded by
means of compositions of kernels and resolutions of the identity, and
that the sum over $k$ reconstructs $\zeta(s,a)$.

Finally, this representation does not imply the existence of a
self-adjoint operator whose eigenvalues are the numbers $\gamma_n$ of
\eqref{riemann_zeros}. The connection with the Hilbert--Pólya
conjecture remains at the level of a spectral motivation and requires
additional conditions to become a rigorous mathematical result
(Section~\ref{sec:riemann_connections}).

\section{Evaluation of the $k=2$ term for the free-particle Hamiltonian}
\label{sec:free_k2}

The representations of the previous sections make it possible to
evaluate individual terms of the expansion explicitly. In this section
the $k=2$ term is computed for the free particle. We first specify
which object is being computed. The normalized $k$-th term,
$\mathcal G^{\mathrm{N,E}}_k(s;q_f,q_0)$ of \eqref{eq:kterm}, equals
$\Gamma(s)(k+a)^{-s}\delta(q_f-q_0)$ by \eqref{eq:k_final}, whatever
$\widehat H$ is, so its evaluation provides nothing new. The object with
dynamical content is the unnormalized part, which we write with the
factor $\hbar^{-s}$:
\begin{align}
\hbar^{-s}\left\langle q_f\middle|\widehat{\mathcal G}^{\mathrm E}_k(s)\middle|q_0\right\rangle
&=
\left(\frac{1}{\hbar}\right)^s
\int_0^\infty
\tau^{s-1}
\left\langle q_f\middle|
\exp\!\left[
-\frac{(k+a)\tau}{\hbar}\widehat H
\right]
\middle|q_0\right\rangle d\tau
\nonumber\\
&=
\frac{\Gamma(s)}{(k+a)^{s}}
\left\langle q_f\middle|\widehat H^{-s}\middle|q_0\right\rangle ,
\label{eq:general_k_free}
\end{align}
where the last equality is \eqref{eq:k_zeta_factor}. We consider the
free-particle Hamiltonian in one dimension,
\begin{equation}
\widehat H=\frac{\widehat p^{2}}{2m},
\qquad
H(p,q)=\frac{p^{2}}{2m},
\label{eq:free_hamiltonian}
\end{equation}
which satisfies \textup{(H1)}--\textup{(H2)} and \textup{(K)}, but not
\textup{(H3)}: its spectrum is continuous, $[0,\infty)$, and has no
spectral gap (Example~\ref{ex:free_particle}). Its Euclidean kernel is
the free kernel $K_0(q',q;T)$ of \eqref{eq:kernel_domination} with
$d=1$.

\subsection{Decomposition of the $k=2$ term}
\label{subsec:free_k2_decomposition}

For $k=2$ we have $k+a=2+a$, and we keep the parameter $a$ of the
Hurwitz zeta function explicit. By
\eqref{eq:complete_factorization},
\begin{equation}
e^{-\frac{(2+a)\tau}{\hbar}\widehat H}
=
e^{-\frac{a\tau}{\hbar}\widehat H}\,
e^{-\frac{\tau}{\hbar}\widehat H}\,
e^{-\frac{\tau}{\hbar}\widehat H}.
\label{eq:k2_factorization}
\end{equation}
The last two factors are the two elementary evolutions associated with
$k=2$, and the first contains the shift $a$. Consequently,
\begin{equation}
\hbar^{-s}\left\langle q_f\middle|\widehat{\mathcal G}^{\mathrm E}_2(s)\middle|q_0\right\rangle
=
\left(\frac{1}{\hbar}\right)^s
\int_0^\infty
\tau^{s-1}
\left\langle q_f\middle|
e^{-\frac{a\tau}{\hbar}\widehat H}
e^{-\frac{\tau}{\hbar}\widehat H}
e^{-\frac{\tau}{\hbar}\widehat H}
\middle|q_0\right\rangle d\tau .
\label{eq:k2_operator}
\end{equation}
Inserting the resolution of the identity \eqref{eq:identity_position}
between each pair of consecutive factors, that is, twice, gives the case
$k=2$ of \eqref{eq:full_kernel_decomposition}:
\begin{equation}
\label{eq:k2_chain}
\left\langle q_f\middle|
e^{-\frac{(2+a)\tau}{\hbar}\widehat H}
\middle|q_0\right\rangle
=
\int dq_1\,dq_2\;
K_0(q_f,q_2;a\tau)\,
K_0(q_2,q_1;\tau)\,
K_0(q_1,q_0;\tau),
\end{equation}
with two intermediate points and three kernels.

Each kernel admits the momentum representation
\eqref{eq:momentum_insertion_exact}, constructed with
\eqref{eq:identity_momentum}. For the free particle, the mixed symbol
\eqref{eq:mixed_symbol} is $\sigma_\tau(p,q)=e^{-\tau p^{2}/2m\hbar}$,
and the short-time approximation \eqref{eq:elementary_kernel} is exact
for every $\tau$:
\begin{equation}
\left\langle q_{j+1}\middle|
e^{-\frac{\tau}{\hbar}\widehat H}
\middle|q_j\right\rangle
=
\int\frac{dp_j}{2\pi\hbar}
\exp\left[
\frac{i}{\hbar}p_j(q_{j+1}-q_j)
-\frac{\tau}{\hbar}\frac{p_j^{2}}{2m}
\right].
\label{eq:free_elementary_kernel}
\end{equation}
For $k=2$ there are thus three independent momenta, one per kernel:
$p_0$ and $p_1$ for the two elementary intervals and $p_2$ for the one
of duration $a\tau$. Each integral is Gaussian. With
$\Delta q_j=q_{j+1}-q_j$ and the formula
$\int_{\mathbb R}e^{-\alpha p^{2}+\beta p}\,dp=\sqrt{\pi/\alpha}\;e^{\beta^{2}/4\alpha}$,
valid for $\Re(\alpha)>0$ and $\beta\in\mathbb C$, applied with
$\alpha=\tau/2m\hbar$ and $\beta=i\Delta q_j/\hbar$, one obtains
\begin{equation}
\int_{-\infty}^{\infty}
\frac{dp_j}{2\pi\hbar}
\exp\left[
\frac{i}{\hbar}p_j\Delta q_j
-\frac{\tau}{2m\hbar}p_j^{2}
\right]
=
\sqrt{\frac{m}{2\pi\hbar\tau}}
\exp\left[
-\frac{m}{2\hbar\tau}
(\Delta q_j)^{2}
\right]
=
K_0(q_{j+1},q_j;\tau);
\label{eq:free_gaussian_kernel}
\end{equation}
similarly, with $\tau$ replaced by $a\tau$, the integral over $p_2$
gives $K_0(q_f,q_2;a\tau)$.

\subsection{Integration over the intermediate positions and Mellin transform}
\label{subsec:free_k2_mellin}

The integrals over $q_1$ and $q_2$ are Gaussian and are computed with
the Chapman--Kolmogorov equation \eqref{eq:chapman_kolmogorov}, which
for the free kernel expresses the composition of Gaussians: the
Euclidean times add up, $\tau+\tau+a\tau=(2+a)\tau$, and
\begin{equation}
\left\langle q_f\middle|
e^{-\frac{(2+a)\tau}{\hbar}\widehat H}
\middle|q_0\right\rangle
=
K_0\big(q_f,q_0;(2+a)\tau\big)
=
\sqrt{
\frac{m}{2\pi\hbar(2+a)\tau}
}
\exp\left[
-\frac{m(q_f-q_0)^{2}}
{2\hbar(2+a)\tau}
\right].
\label{eq:free_total_kernel}
\end{equation}
Substituting into \eqref{eq:k2_operator},
\begin{equation}
\hbar^{-s}\left\langle q_f\middle|\widehat{\mathcal G}^{\mathrm E}_2(s)\middle|q_0\right\rangle
=
\left(\frac{1}{\hbar}\right)^s
\int_0^\infty
\tau^{s-1}
K_0\big(q_f,q_0;(2+a)\tau\big)\,
d\tau .
\label{eq:k2_compact}
\end{equation}
This integral can be computed in closed form. For $q_f\neq q_0$, the
integrand decays like $e^{-c/\tau}$ as $\tau\to0^+$, with
$c=m(q_f-q_0)^{2}/\big(2\hbar(2+a)\big)>0$, and behaves like
$\tau^{s-3/2}$ as $\tau\to\infty$, so the integral converges if and
only if $\Re(s)<\frac12$. The change of variable $u=c/\tau$ gives
\begin{equation}
\hbar^{-s}\left\langle q_f\middle|\widehat{\mathcal G}^{\mathrm E}_2(s)\middle|q_0\right\rangle
=
\frac{\Gamma(\frac12-s)}{\sqrt\pi}
\left(\frac{m}{2\hbar^{2}}\right)^{s}
\frac{|q_f-q_0|^{2s-1}}{(2+a)^{s}},
\qquad
\Re(s)<\tfrac12,\quad q_f\neq q_0 .
\label{eq:zeta_k2_free_final}
\end{equation}
After the change $T=(2+a)\tau$, the integral is, up to the factor
$\hbar^{-s}(2+a)^{-s}$, the one of Remark~\ref{rem:zeta_path_domain}
with $d=1$. For $0<\Re(s)<\frac12$, the result coincides with
$\Gamma(s)(2+a)^{-s}$ times the kernel \eqref{free_kernel} of
$\widehat H^{-s}$, as required by \eqref{eq:general_k_free}, and,
multiplied by $\hbar^{s}e^{-i\pi s/2}$, it reproduces the real-time
result \eqref{free_mellin_kernel} with $n=2$: the two versions differ
only in the phase of the Wick rotation.

The value $k=2$ plays no special role. By the rescaling
\eqref{eq:k_scaled_integral}, for every $k\in\mathbb N_0$ and under the
same conditions on $s$ and $q_f-q_0$,
\begin{equation}
\label{eq:free_k_general}
\hbar^{-s}\left\langle q_f\middle|\widehat{\mathcal G}^{\mathrm E}_k(s)\middle|q_0\right\rangle
=
\frac{\Gamma(\frac12-s)}{\sqrt\pi}
\left(\frac{m}{2\hbar^{2}}\right)^{s}
\frac{|q_f-q_0|^{2s-1}}{(k+a)^{s}},
\end{equation}
so the chain of kernels only contributes the factor $(k+a)^{-s}$, as in
\eqref{eq:k_zeta_factor}.

\subsection{Interpretation and scope}
\label{subsec:free_k2_scope}

The result is an explicit evaluation of the matrix element of the
semigroup for the $k=2$ term. It shows how, for the free Hamiltonian,
the expansion in $k$ translates into a composition of Euclidean kernels
whose times add up. Three clarifications delimit its scope.

First, the connection with the zeta function exists only through
analytic continuation. The integral \eqref{eq:k2_compact} converges for
$\Re(s)<\frac12$, whereas the sum over $k$ requires $\Re(s)>1$; the two
regions are disjoint, as anticipated in
Remark~\ref{rem:zeta_path_domain}, and the sum of the integrals does not
converge for any value of $s$. What does make sense is to continue each
term first. The closed form \eqref{eq:free_k_general} is meromorphic in
the whole plane, with poles at $s=\frac12,\frac32,\dots$, and the factor
that depends on $s$ and on $q_f-q_0$ is common to all terms. For
$\Re(s)>1$, by \eqref{hurwitz_series}, the sum of the continuations is
\begin{equation}
\label{eq:free_zeta_continuation}
\sum_{k=0}^{\infty}
\frac{\Gamma(\frac12-s)}{\sqrt\pi}
\left(\frac{m}{2\hbar^{2}}\right)^{s}
\frac{|q_f-q_0|^{2s-1}}{(k+a)^{s}}
=
\zeta(s,a)\,
\frac{\Gamma(\frac12-s)}{\sqrt\pi}
\left(\frac{m}{2\hbar^{2}}\right)^{s}
|q_f-q_0|^{2s-1},
\end{equation}
and the right-hand side is a meromorphic function of $s$ in the whole
plane. Thus, $\zeta(s,a)$ appears in the result, but only after each
term has been analytically continued outside its region of convergence.

Second, the normalized version is trivial. With the prefactor
$(\widehat H/\hbar)^{s}$, the term equals
$\Gamma(s)(2+a)^{-s}\delta(q_f-q_0)$ by \eqref{eq:k_final}, and the
dependence on $|q_f-q_0|$ of \eqref{eq:zeta_k2_free_final} disappears
(Remark~\ref{rem:locality}).

Third, the free particle on the whole line has no spectral zeta
function. Its spectrum is continuous, so $e^{-\tau\widehat H/\hbar}$ is
not trace class: the diagonal of the kernel,
$K_0(q,q;\tau)=\sqrt{m/2\pi\hbar\tau}$, does not depend on $q$, and its
integral diverges. The divergence is due to the infinite volume, and not
to the fact that $\lambda=0$ belongs to the spectrum; the latter
affects, instead, the convergence of the Mellin transform as
$\tau\to\infty$. In finite volume the problem disappears. For the
particle on a circle of length $L$, with periodic boundary conditions,
the eigenvalues are $\lambda_n=2\pi^{2}\hbar^{2}n^{2}/(mL^{2})$, with
$n\in\mathbb Z$. Restricted to the orthogonal complement of the
constants, which removes the zero mode, $\widehat H$ satisfies
\textup{(H1)}--\textup{(H3)}, and
\begin{equation}
\label{eq:circle_zeta}
\zeta_{\widehat H}(s)
=
2\left(\frac{mL^{2}}{2\pi^{2}\hbar^{2}}\right)^{s}\zeta(2s),
\qquad
\Re(s)>\tfrac12 .
\end{equation}
The trace of the heat kernel, including the zero mode, is the theta
function of Remark~\ref{rem:gamma_half},
$\operatorname{Tr}e^{-\tau\widehat H/\hbar}=\theta\big(2\pi\hbar\tau/(mL^{2})\big)$,
which as $\tau\to0^+$ behaves like $L\,K_0(q,q;\tau)$; the divergence
in infinite volume is the limit $L\to\infty$ of this behavior. By
\eqref{heat_kernel_zeta}, applied to the trace without the zero mode,
$\theta-1$, formula \eqref{eq:circle_zeta} with $s/2$ in place of $s$
is equivalent to the integral representation of
$\pi^{-s/2}\Gamma(s/2)\zeta(s)$ in that remark. The quadratic spectrum
that produces the function $\xi$ there is therefore that of the free
particle in finite volume.

Thus, the $k=2$ term admits an explicit representation in terms of the
heat kernel of the free particle. The example shows concretely how the
Mellin representation connects with the evolution generated by a
Hamiltonian, and also what its limits are: the connection with
$\zeta(s,a)$ requires analytic continuation, and a spectral zeta
function requires finite volume.

\section{Evaluation for the harmonic oscillator Hamiltonian}
\label{sec:harmonic_oscillator}

Consider the Hamiltonian of the one-dimensional harmonic oscillator,
\begin{equation}
\label{eq:HO_hamiltonian}
\widehat H=\frac{\widehat p^{2}}{2m}+\frac12\,m\omega^{2}\widehat q^{2},
\qquad
H(p,q)=\frac{p^{2}}{2m}+\frac12\,m\omega^{2}q^{2}.
\end{equation}
Its spectrum is discrete and known exactly,
$E_n=\hbar\omega(n+\frac12)$ with $n\in\mathbb N_0$, so
$\widehat H=\hbar\omega(\widehat N+\frac12)$ satisfies
\textup{(H1)}--\textup{(H3)} with $s_0=1$
(Example~\ref{ex:oscillator}). Unlike the free particle of
Section~\ref{sec:free_k2}, it has a spectral gap,
$E_0=\hbar\omega/2>0$. In this section the unnormalized $k$-th term
\eqref{eq:general_k_free} is evaluated for this Hamiltonian. The
Euclidean kernel is obtained as the exact limit of the discretized path
integral, and the gap ensures that the relation with $\zeta(s,a)$ holds
without analytic continuation.

\subsection{The Mehler kernel as the limit of the discretized integral}
\label{subsec:HO_mehler}

In the $k$-th term, the evolution has duration $T_k=(k+a)\tau$, which
we divide into $N$ steps of duration $\varepsilon_k=T_k/N$, as in
Subsection~\ref{subsec:phase_space_limit}. To simplify the notation we
write $T$ and $\varepsilon$ instead of $T_k$ and $\varepsilon_k$. The
integrals over the momenta in \eqref{eq:phase_space_limit} are Gaussian
and give, as in \eqref{eq:free_gaussian_kernel}, the free kernel
$K_0(q_{j+1},q_j;\varepsilon)$ multiplied by
$e^{-\varepsilon V(q_j)/\hbar}$, with $V(q)=\frac12m\omega^{2}q^{2}$.
The $N$-th order approximation of \eqref{eq:phase_space_limit} is
therefore
\begin{equation}
\label{eq:HO_discrete_kernel}
K_N(q_f,q_0;T)
=
\left(\frac{m}{2\pi\hbar\varepsilon}\right)^{N/2}
\int_{\mathbb R^{N-1}}
\prod_{j=1}^{N-1}dq_j\;
\exp\left(-\frac{1}{\hbar}S_{E,N}[q]\right),
\end{equation}
with $q_N=q_f$ and the discretized action
\begin{equation}
\label{eq:HO_discrete_action}
S_{E,N}[q]
=
\sum_{j=0}^{N-1}
\left[
\frac{m}{2\varepsilon}(q_{j+1}-q_j)^{2}
+\frac{\varepsilon}{2}\,m\omega^{2}q_j^{2}
\right].
\end{equation}

Unlike the general case, the limit $N\to\infty$ can be computed
exactly, because $S_{E,N}$ is a quadratic form in $q_1,\dots,q_{N-1}$
and the integrals are Gaussian for every $N$. The matrix of this
quadratic form is $(m/\varepsilon)A_{N-1}$, where $A_n$ is the
tridiagonal matrix of order $n$ with $2+\varepsilon^{2}\omega^{2}$ on
the diagonal and $-1$ on the two adjacent diagonals. Its determinant
$D_n=\det A_n$ satisfies the recurrence
$D_n=(2+\varepsilon^{2}\omega^{2})D_{n-1}-D_{n-2}$, with $D_0=1$ and
$D_1=2+\varepsilon^{2}\omega^{2}$, whose solution is
$D_n=\sinh\big((n+1)\theta\big)/\sinh\theta$, with
$\cosh\theta=1+\varepsilon^{2}\omega^{2}/2$. The Gaussian integral then
gives, for every $N$,
\begin{equation}
\label{eq:HO_exact_N}
K_N(q_f,q_0;T)
=
\sqrt{\frac{m}{2\pi\hbar\,\varepsilon D_{N-1}}}\;
\exp\left(-\frac{1}{\hbar}\min_{q_1,\dots,q_{N-1}}S_{E,N}[q]\right),
\end{equation}
which is the discrete version of the Gelfand--Yaglom formula
\cite{GelfandYaglom1960}. As $N\to\infty$ with $T=N\varepsilon$ fixed,
one has $\theta=\varepsilon\omega+O(\varepsilon^{3})$, so that
$\varepsilon D_{N-1}=\varepsilon\sinh(N\theta)/\sinh\theta\to\sinh(\omega T)/\omega$,
and the minimum of $S_{E,N}$ tends to the Euclidean action of the
classical path
\[
q_{\mathrm{cl}}(t)=\frac{q_0\sinh\omega(T-t)+q_f\sinh\omega t}{\sinh\omega T},
\]
which is the solution of $\ddot q=\omega^{2}q$ with $q(0)=q_0$ and
$q(T)=q_f$. One thus obtains the Mehler kernel \cite{Mehler1866},
\begin{equation}
\label{eq:mehler_kernel}
K(q_f,q_0;T)
=
\sqrt{\frac{m\omega}{2\pi\hbar\sinh\omega T}}\;
\exp\left[
-\frac{m\omega\big((q_f^{2}+q_0^{2})\cosh\omega T-2q_fq_0\big)}{2\hbar\sinh\omega T}
\right],
\end{equation}
which reduces to $K_0(q_f,q_0;T)$ as $\omega\to0$. The limit is exact.
The formal expression with the continuum action
$\int_0^T\big(\frac m2\dot q^{2}+\frac12m\omega^{2}q^{2}\big)\,dt$ is
only a notation for the limit of the discretized integral
(Remark~\ref{rem:continuum_formal}): the exponent of
\eqref{eq:mehler_kernel} is that action evaluated on the classical
path, which is differentiable, and the prefactor comes from the
fluctuation determinant.

The Mehler kernel admits the spectral expansion
\begin{equation}
\label{eq:mehler_formula}
K(q_f,q_0;T)
=
\sum_{n=0}^{\infty}e^{-\omega T(n+\frac12)}\,\psi_n(q_f)\,\psi_n(q_0),
\end{equation}
where $\psi_n$ are the normalized eigenfunctions of the oscillator,
\[
\psi_n(q)
=\Big(\frac{m\omega}{\pi\hbar}\Big)^{1/4}
\frac{1}{\sqrt{2^{n}n!}}\,
H_n\Big(\sqrt{\tfrac{m\omega}{\hbar}}\,q\Big)\,
e^{-m\omega q^{2}/2\hbar},
\]
and $H_n$ are the Hermite polynomials. This identity, Mehler's formula,
relates the two descriptions of the same object: the left-hand side was
obtained from the path integral, without diagonalizing $\widehat H$, and
the exponents on the right-hand side are given by the eigenvalues
$E_n/\hbar$.

\subsection{Trace and spectral zeta function}
\label{subsec:HO_trace}

By \eqref{eq:trace_kernel}, the trace of the heat kernel is the integral
of the diagonal of \eqref{eq:mehler_kernel}, which is Gaussian. Since
$\cosh\omega T-1=2\sinh^{2}(\omega T/2)$,
\begin{equation}
\label{eq:HO_trace}
\operatorname{Tr}\big(e^{-T\widehat H/\hbar}\big)
=\int_{\mathbb R}K(q,q;T)\,dq
=\frac{1}{2\sinh(\omega T/2)}
=\sum_{n=0}^{\infty}e^{-\omega T(n+\frac12)} .
\end{equation}
This is the path integral over periodic paths \eqref{eq:periodic_path}
of the oscillator, now computed without approximations, and the series
in the last expression reproduces the spectrum
$E_n=\hbar\omega(n+\frac12)$. From here on, the spectral zeta function
and its Mellin representation are those of
Example~\ref{ex:oscillator}:
\[
\zeta_{\widehat H}(s)
=\frac{1}{\Gamma(s)\,\hbar^{s}}\int_0^\infty\frac{T^{s-1}}{2\sinh(\omega T/2)}\,dT
=(\hbar\omega)^{-s}\,\zeta\big(s,\tfrac12\big)
=(\hbar\omega)^{-s}\,(2^{s}-1)\,\zeta(s),
\qquad \Re(s)>1 .
\]
This equality relates the spectral zeta function of the oscillator
exactly to the Riemann zeta function, but the relation stems from the
fact that the spectrum is an arithmetic progression, not from the zeros
of $\zeta$. The nontrivial zeros of $\zeta$ are also zeros of
$\zeta_{\widehat H}$, because $2^{s}\neq1$ in the strip
$0<\Re(s)<1$, but this does not make them eigenvalues: the
Hilbert--Pólya program requires the $\gamma_n$ to form the spectrum of
an operator, not to be zeros of its spectral zeta function
(Subsection~\ref{subsec:hilbert_polya}).

\subsection{Evaluation of the $k$-th term}
\label{subsec:HO_k_term}

By \eqref{eq:general_k_free} and the rescaling
\eqref{eq:k_scaled_integral}, the unnormalized $k$-th term is
\begin{align}
\hbar^{-s}\left\langle q_f\middle|\widehat{\mathcal G}^{\mathrm E}_k(s)\middle|q_0\right\rangle
&=
\frac{\hbar^{-s}}{(k+a)^{s}}
\int_0^\infty T^{s-1}K(q_f,q_0;T)\,dT
\nonumber\\
&=
\frac{\Gamma(s)}{(k+a)^{s}}
\sum_{n=0}^{\infty}E_n^{-s}\,\psi_n(q_f)\,\psi_n(q_0),
\label{eq:HO_k_term}
\end{align}
with $K$ given by \eqref{eq:mehler_kernel}. The last equality is
obtained by integrating \eqref{eq:mehler_formula} term by term and
holds for $\Re(s)>\frac12$: for fixed $q$, $\psi_n(q)=O(n^{-1/4})$, so
the series converges absolutely and Fubini's theorem allows the
interchange. It is the kernel of $\Gamma(s)(k+a)^{-s}\widehat H^{-s}$,
as in \eqref{eq:k_zeta_factor}.

The difference from the free particle lies in the convergence. As
$T\to\infty$, the gap makes the kernel decay exponentially,
\[
K(q_f,q_0;T)
=e^{-\omega T/2}\,\psi_0(q_f)\,\psi_0(q_0)\,\big(1+O(e^{-\omega T})\big),
\]
whereas, as $T\to0^+$, $K$ behaves like $K_0$ and decays like
$e^{-m(q_f-q_0)^{2}/2\hbar T}$ if $q_f\neq q_0$. Therefore, for
$q_f\neq q_0$ the integral in \eqref{eq:HO_k_term} converges for every
$s\in\mathbb C$ and defines an entire function of $s$; on the diagonal,
$q_f=q_0$, it converges for $\Re(s)>\frac12$. For the free particle, by
contrast, the integral converged only for $\Re(s)<\frac12$
(Remark~\ref{rem:zeta_path_domain}).

Consequently, the half-plane $\Re(s)>1$, in which the series of
$\zeta(s,a)$ converges, is common to all terms, and the sum over $k$ is
carried out without analytic continuation, unlike
\eqref{eq:free_zeta_continuation}. For $\Re(s)>1$,
\begin{align}
\sum_{k=0}^{\infty}
\hbar^{-s}\left\langle q_f\middle|\widehat{\mathcal G}^{\mathrm E}_k(s)\middle|q_0\right\rangle
&=
\zeta(s,a)\,\hbar^{-s}\int_0^\infty T^{s-1}K(q_f,q_0;T)\,dT
\nonumber\\
&=
\Gamma(s)\,\zeta(s,a)
\sum_{n=0}^{\infty}E_n^{-s}\,\psi_n(q_f)\,\psi_n(q_0),
\label{eq:HO_zeta_sum}
\end{align}
which is \eqref{eq:zeta_path_integral} with the Mehler kernel. For
$q_f\neq q_0$, the intermediate expression is a meromorphic function of
$s$ in the whole plane, with a single pole, which is simple, at $s=1$,
coming from $\zeta(s,a)$. Integrating the diagonal gives
$\Gamma(s)\zeta(s,a)\zeta_{\widehat H}(s)
=\Gamma(s)(\hbar\omega)^{-s}(2^{s}-1)\zeta(s,a)\zeta(s)$, which, up to
the factor $\hbar^{-s}$, is the trace of
Proposition~\ref{prop:spectral_zeta}(b) computed in
Example~\ref{ex:oscillator}. With the prefactor $(\widehat H/\hbar)^{s}$,
by contrast, the $k$-th term equals $\Gamma(s)(k+a)^{-s}\delta(q_f-q_0)$,
as for any Hamiltonian (Remark~\ref{rem:locality}).

The oscillator thus allows one to go through the whole construction
explicitly: the discretized path integral gives, in the limit, the
Mehler kernel; its trace reproduces the spectrum; the Mellin transform
gives the spectral zeta function; and the sum over $k$ gives the factor
$\zeta(s,a)$. In contrast with the free particle, the spectral gap makes
every step converge without analytic continuation. The zeros of $\zeta$
play no role in any of them.

\section{The Berry--Keating Hamiltonian: dilations and path integral}
\label{sec:berry_keating}

One of the most suggestive models within the Hilbert--Pólya program is
the classical Hamiltonian $H(x,p)=xp$, studied by Berry and Keating in
the search for a spectral interpretation of the nontrivial zeros of the
zeta function \cite{BerryKeating1999,BerryKeating1999b}. As seen in
Subsection~\ref{subsec:hilbert_polya_connection}, a semiclassical
regularization of this Hamiltonian reproduces the leading terms of the
Riemann--von Mangoldt formula \eqref{riemann_von_mangoldt}, but its
quantization \eqref{berry_keating_hamiltonian} has continuous spectrum
(Remark~\ref{rem:bk_spectrum}). In this section we study this operator
within the formalism of this paper: its evolution group, its path
integral, and the relation of its spectral problem to the Mellin
transform. Since $xp$ has dimensions of action, in this section the time
parameters $t$ and $\tau$ are dimensionless, and so is $E/\hbar$.

\subsection{The dilation group}
\label{subsec:bk_dilations}

In the position representation on $L^{2}(\mathbb R_+,dx)$, with
$\widehat p=-i\hbar\,d/dx$, the operator \eqref{berry_keating_hamiltonian}
acts as
\begin{equation}
\label{eq:bk_action}
\widehat H_{\mathrm{BK}}\psi(x)
=-i\hbar\left(x\frac{d}{dx}+\frac12\right)\psi(x).
\end{equation}
The term $\frac12$ comes from the symmetrization and is what makes
$\widehat H_{\mathrm{BK}}$ symmetric in $L^{2}(\mathbb R_+,dx)$. The
unitary group it generates is the dilation group,
\begin{equation}
\label{eq:bk_dilation_group}
\big(\widehat U_{\mathrm{BK}}(t)\psi\big)(x)
=\big(e^{-it\widehat H_{\mathrm{BK}}/\hbar}\psi\big)(x)
=e^{-t/2}\,\psi\big(e^{-t}x\big),
\end{equation}
as can be checked by differentiating at $t=0$: the variable $x$ is
dilated or contracted exponentially, and the factor $e^{-t/2}$ preserves
the norm.

The spectrum of $\widehat H_{\mathrm{BK}}$ is $\mathbb R$
(Remark~\ref{rem:bk_spectrum}), so it is not bounded below and does not
satisfy hypothesis \textup{(H1)}. Consequently, the Euclidean semigroup
$e^{-\tau\widehat H_{\mathrm{BK}}/\hbar}$, which acts as multiplication
by $e^{-\tau E/\hbar}$ in the spectral representation, is not a bounded
operator. Formally it is $\widehat U_{\mathrm{BK}}(-i\tau)$,
\begin{equation}
\label{eq:bk_complex_dilation}
\big(e^{-\tau\widehat H_{\mathrm{BK}}/\hbar}\psi\big)(x)
=e^{i\tau/2}\,\psi\big(e^{i\tau}x\big),
\end{equation}
a complex dilation that only makes sense for functions that extend
analytically to the sector $|\arg x|\le\tau$. The Mellin transform of
the $k$-th term, \eqref{eq:general_k_free} with
$\widehat H=\widehat H_{\mathrm{BK}}$, therefore diverges on the
spectral subspace of negative energies. Let
$P_+=\mathbf 1_{(0,\infty)}(\widehat H_{\mathrm{BK}})$ be the projector
onto the spectral subspace of positive energies,
$\mathcal H_+=\operatorname{Ran}P_+$, and let
$\widehat H_+=\widehat H_{\mathrm{BK}}|_{\mathcal H_+}$ be the
restriction to that subspace. As an operator on $\mathcal H_+$,
$\widehat H_+$ satisfies \textup{(H1)}--\textup{(H2)}, and by
\eqref{eq:k_scaled_integral}
\begin{equation}
\label{eq:BK_k_sector}
\left(\frac{1}{\hbar}\right)^{s}
\int_0^\infty\tau^{s-1}\,e^{-(k+a)\tau\widehat H_+/\hbar}\,d\tau
=\frac{\Gamma(s)}{(k+a)^{s}}\,\widehat H_+^{-s},
\end{equation}
as an identity on $\mathcal H_+$ and on the domain of
$\widehat H_+^{-s}$. In the spectral representation of
Remark~\ref{rem:bk_spectrum}, this operator acts as multiplication by
$\Gamma(s)(k+a)^{-s}E^{-s}$, with $E>0$. As an operator on
$\mathcal H_+$, $\widehat H_+$ has spectrum $[0,\infty)$, purely
continuous; the point $0$ belongs to the continuous spectrum, but is not
an eigenvalue. Therefore, it does not satisfy \textup{(H3)} and does
not possess the trace-class spectral zeta function used in this paper.
The product $\widehat H_{\mathrm{BK}}P_+$ considered on the whole space,
by contrast, vanishes on $\operatorname{Ran}(1-P_+)$ and would not
satisfy \textup{(H2)}; this is why it is essential to perform the
restriction.

\subsection{Real-time path integral}
\label{subsec:bk_path_integral}

For $\widehat H_{\mathrm{BK}}$ it is natural to construct the path
integral in real time, where the group \eqref{eq:bk_dilation_group} is
well defined. The interval $[0,t]$ is divided into $N$ steps of
duration $\varepsilon=t/N$, and the momentum representation
\eqref{eq:momentum_insertion_exact} is used, with
$e^{-i\varepsilon\widehat H/\hbar}$ in place of
$e^{-\tau\widehat H/\hbar}$. The symbol involved is that of
\eqref{eq:mixed_symbol}, with the momenta on the left and the positions
on the right, and for a Hamiltonian with products of $\widehat x$ and
$\widehat p$ it depends on the ordering, as noted after
\eqref{eq:elementary_kernel}. Since
$\langle p|\widehat p\widehat x|q\rangle=pq\,\langle p|q\rangle$ and
$\langle p|\widehat x\widehat p|q\rangle=(pq+i\hbar)\langle p|q\rangle$,
\begin{equation}
\label{eq:bk_symbol}
\frac{\langle p|\widehat H_{\mathrm{BK}}|q\rangle}{\langle p|q\rangle}
=pq+\frac{i\hbar}{2}.
\end{equation}
The Weyl symbol $pq$ corresponds, instead, to evaluating the
Hamiltonian at the midpoint of each interval. Using it at the initial
point, as is done with a Hamiltonian of the form
$\frac{p^{2}}{2m}+V(q)$, describes the operator
$\widehat p\widehat x=\widehat H_{\mathrm{BK}}-\frac{i\hbar}{2}$, which
is not symmetric.

With \eqref{eq:bk_symbol}, each step is
\begin{equation}
\label{eq:bk_step}
\big\langle q_{j+1}\big|e^{-i\varepsilon\widehat H_{\mathrm{BK}}/\hbar}\big|q_j\big\rangle
\simeq
\int\frac{dp_j}{2\pi\hbar}
\exp\left[\frac{i}{\hbar}p_j(q_{j+1}-q_j)
-\frac{i\varepsilon}{\hbar}\Big(p_jq_j+\frac{i\hbar}{2}\Big)\right]
=e^{\varepsilon/2}\,\delta\big(q_{j+1}-(1+\varepsilon)q_j\big).
\end{equation}
Since the symbol is linear in the momentum, the integral over $p_j$ is
not Gaussian: it gives a delta function of real argument, and poses no
problem regarding the definition of a measure. Integrating over
$q_1,\dots,q_{N-1}$,
\[
K_N(q_f,q_0;t)=e^{N\varepsilon/2}\,\delta\big(q_f-(1+\varepsilon)^{N}q_0\big),
\]
and in the limit $N\to\infty$ with $t=N\varepsilon$ fixed,
\begin{equation}
\label{eq:bk_kernel}
K(q_f,q_0;t)=e^{t/2}\,\delta\big(q_f-e^{t}q_0\big),
\end{equation}
which is exactly the kernel of \eqref{eq:bk_dilation_group}, since
$\int e^{t/2}\delta(x-e^{t}y)\psi(y)\,dy=e^{-t/2}\psi(e^{-t}x)$. The
formal path integral
\[
K(q_f,q_0;t)=\int_{q(0)=q_0}^{q(t)=q_f}\mathcal Dq\,\mathcal Dp\;
\exp\left[\frac{i}{\hbar}\int_0^t\big(p\,\dot q-pq\big)\,dt'\right],
\]
with the ordering \eqref{eq:bk_symbol}, is thus concentrated on a single
path: the classical trajectory $q(t)=q_0e^{t}$, the solution of
$\dot q=\partial H/\partial p=q$. The factor $e^{t/2}$ comes from the
term $\frac{i\hbar}{2}$ of \eqref{eq:bk_symbol}, that is, from the same
$\frac12$ of the symmetrization that, in the next subsection, places the
spectral parameter on the line $\Re(s)=\frac12$.

The continuation $t=-i\tau$ of the above kernel would formally suggest
the expression $e^{-i\tau/2}\,\delta\big(q_f-e^{-i\tau}q_0\big)$.
However, the ordinary Dirac delta is not defined for a complex argument:
this expression is not a distribution in the real variables $q_f,q_0$,
nor does it provide, by itself, a Euclidean kernel. The correct
operatorial formulation is the analytic continuation of the group action
on suitable analytic vectors, as in \eqref{eq:bk_complex_dilation}; its
domain must be controlled spectrally. In particular,
$e^{-\tau\widehat H_{\mathrm{BK}}/\hbar}$ is not a bounded operator on
the full Hilbert space. Unlike the free particle and the oscillator,
there is no contractive Euclidean semigroup here, and the natural object
is the real-time path integral, which does admit the exact computation
above.

\subsection{Spectral problem and critical line}
\label{subsec:bk_spectral_problem}

The eigenvalue equation
\begin{equation}
\label{eq:bk_eigenvalue}
\widehat H_{\mathrm{BK}}\psi_E=E\,\psi_E
\end{equation}
is, by \eqref{eq:bk_action}, the first-order equation
$x\psi_E'=\big(\frac{iE}{\hbar}-\frac12\big)\psi_E$, whose solutions
for $x>0$ are
\begin{equation}
\label{eq:bk_eigenfunctions}
\psi_E(x)=C\,x^{-1/2+iE/\hbar}.
\end{equation}
For $E\in\mathbb R$, the function $|\psi_E(x)|^{2}=|C|^{2}x^{-1}$ is not
integrable on $(0,\infty)$, so the $\psi_E$ are generalized
eigenfunctions; with $C=1$ they satisfy
$\int_0^\infty\psi_E(x)\overline{\psi_{E'}(x)}\,dx=2\pi\hbar\,\delta(E-E')$.
With the parameter
\begin{equation}
\label{eq:bk_complex_parameter}
s=\frac12+\frac{iE}{\hbar}
\end{equation}
one has
\begin{equation}
\label{eq:bk_eigenfunction_s}
\psi_E(x)=x^{s-1},
\qquad
\psi_{-E}(x)=x^{-s},
\end{equation}
and for real $E$ the parameter lies on the critical line,
$\Re(s)=\frac12$. The generalized eigenfunctions are therefore the
kernels of the Mellin transform $\int_0^\infty x^{s-1}\psi(x)\,dx$ on
that line, and the transformation that diagonalizes
$\widehat H_{\mathrm{BK}}$ is the Mellin transform on
$\Re(s)=\frac12$ (Remark~\ref{rem:bk_spectrum}). The line appears
because the Mellin transform is unitary on it in
$L^{2}(\mathbb R_+,dx)$, a property of the dilation group that is
independent of the zeta function: in $L^{2}(\mathbb R_+,dx/x)$, whose
measure is dilation invariant, the symmetric generator is
$-i\hbar\,x\,d/dx$, its eigenfunctions are $x^{iE/\hbar}$, and the
corresponding line is $\Re(s)=0$.

The Dirichlet series of $\zeta$ is related to this group in a precise
way. The integer dilations
$(V_n\psi)(x)=n^{1/2}\psi(nx)=\big(\widehat U_{\mathrm{BK}}(-\ln n)\psi\big)(x)$
satisfy
\[
\int_0^\infty x^{s-1}(V_n\psi)(x)\,dx
=n^{1/2-s}\int_0^\infty x^{s-1}\psi(x)\,dx,
\]
and in the spectral representation $V_n=n^{i\widehat H_{\mathrm{BK}}/\hbar}$.
Therefore, for $\Re(w)>1$,
\begin{equation}
\label{eq:bk_zeta_operator}
\sum_{n=1}^{\infty}n^{-w}\,V_n
=\zeta\big(w-i\widehat H_{\mathrm{BK}}/\hbar\big),
\end{equation}
a bounded operator that acts as multiplication by $\zeta(w-iE/\hbar)$:
the Dirichlet series is a function of the dilation generator. On the
spectrum, the argument of $\zeta$ has real part $\Re(w)>1$, where
$\zeta$ does not vanish; reaching the critical line requires analytic
continuation, and in no case do the zeros of $\zeta$ become eigenvalues
of $\widehat H_{\mathrm{BK}}$.

A complete spectral realization should also explain the fluctuations of
the zeros, which are linked to the prime numbers through the Euler
product $\zeta(s)=\prod_p(1-p^{-s})^{-1}$, $\Re(s)>1$. Berry and Keating
pointed out that the corresponding classical dynamics should be chaotic,
without time-reversal symmetry, and have periodic orbits whose periods
are the logarithms of the primes \cite{BerryKeating1999}. The
Hamiltonian $xp$ only reproduces the smooth part of the counting: in the
region $x\ge\ell_x$, $p\ge\ell_p$, the area under the hyperbola $xp=E$
is $E\ln(E/\ell_x\ell_p)-E+\ell_x\ell_p$, which, measured in units of
$\ell_x\ell_p=2\pi\hbar$, gives the semiclassical number of states
$N_{\mathrm{sc}}(E)$ of
Subsection~\ref{subsec:hilbert_polya_connection}, and says nothing about
the oscillating term $S(T)$ of \eqref{riemann_von_mangoldt}.

\subsection{Scope and limitations of the model}
\label{subsec:bk_scope}

The model
$\widehat H_{\mathrm{BK}}=\frac12(\widehat x\widehat p+\widehat p\widehat x)$
provides three suggestive coincidences, whose scope should be made
precise:
\begin{enumerate}
\item the symmetric quantization produces the power
$x^{-1/2+iE/\hbar}$, because the term $\frac12$ makes the dilation group
unitary in $L^{2}(\mathbb R_+,dx)$;
\item the relation \eqref{eq:bk_complex_parameter} places the spectral
parameter on the critical line, which is the line of unitarity of the
Mellin transform and not a property of $\zeta$;
\item the semiclassical regularization of $xp$ reproduces the smooth
part of the counting law of the zeros, but not their fluctuations.
\end{enumerate}
None of them establishes $E_n=\hbar\gamma_n$. For the formalism of this
paper, moreover, $\widehat H_{\mathrm{BK}}$ does not satisfy
\textup{(H1)}: its Euclidean semigroup is unbounded, and on the subspace
of positive energies the terms \eqref{eq:BK_k_sector} have continuous
spectrum, with neither a trace nor a spectral zeta function. The
representation \eqref{heat_kernel_zeta} of a spectral zeta function
requires a modified operator, with discrete spectrum bounded below.
Several modifications and alternative realizations have been proposed,
such as Connes's trace formula in noncommutative geometry
\cite{Connes1999}, the Landau-level realization of Sierra and Townsend
\cite{SierraTownsend2008}, or the non-Hermitian operator of Bender,
Brody, and Müller \cite{BenderBrodyMuller2017}, but none has
established that its spectrum is the set of the $\gamma_n$.

The interest of the model for the present work therefore lies in the
fact that it provides a concrete setting in which the dilation group,
the Mellin transform, and an exact path integral can be studied
together, and in which one sees clearly what separates these structures
from a spectral realization of the zeros.

\section{Heat flow, spectral evolution, and connection with the theory of the zeta function}
\label{sec:heat_flow}

The construction developed so far relates the Hurwitz zeta function,
and for $a=1$ the Riemann zeta function, as well as spectral zeta
functions, to Mellin transforms of the Euclidean semigroup
$e^{-\tau\widehat H/\hbar}$. In the analytic theory of the zeta function
a second form of evolution arises naturally: the heat flow of de Bruijn
and Newman. Both formalisms introduce an evolution parameter, but of a
different nature: in our case, $\tau$ controls the evolution generated
by $\widehat H$ in the Hilbert space of a quantum system, whereas in the
heat flow a parameter $t$ deforms an entire function and, with it, the
location of its zeros.

\subsection{The heat flow associated with the zeta function}
\label{subsec:heat_flow_definition}

Let
\begin{equation}
\label{eq:Phi_def}
\Phi(u)=\sum_{n=1}^{\infty}\big(2\pi^{2}n^{4}e^{9u}-3\pi n^{2}e^{5u}\big)\exp\big(-\pi n^{2}e^{4u}\big),
\end{equation}
which decays faster than any exponential as $u\to\infty$, and, for
$t\in\mathbb R$,
\begin{equation}
\label{eq:Ht_def}
H_t(z)=\int_0^\infty e^{tu^{2}}\,\Phi(u)\cos(zu)\,du .
\end{equation}
Each $H_t$ is an entire function of $z$, and $H_0(z)=\frac18\,\Xi(z/2)$,
with $\Xi$ the function of \eqref{xi_function}. The zeros of $H_0$ are
therefore the numbers $2\gamma_n$, and the Riemann hypothesis is
equivalent to all of them being real. Differentiating under the
integral sign gives
\begin{equation}
\label{eq:heat_flow}
\frac{\partial H_t(z)}{\partial t}
=-\frac{\partial^{2} H_t(z)}{\partial z^{2}},
\end{equation}
a backward heat equation in the variable $z$: the parameter $t$
multiplies the integrand of \eqref{eq:Ht_def} by the Gaussian
$e^{tu^{2}}$. As $t$ varies, $H_t$ changes continuously and, with it,
the configuration of its zeros.

\subsection{The de Bruijn--Newman constant}
\label{subsec:dbn_constant}

De Bruijn proved that, if $H_{t_0}$ has only real zeros, the same holds
for $H_t$ for every $t>t_0$, and that all the zeros of $H_t$ are real
for $t\ge\frac12$ \cite{deBruijn1950}. Newman \cite{Newman1976} proved
that there exists a real constant $\Lambda$, the de Bruijn--Newman
constant, such that
\begin{equation}
\label{eq:dbn}
\text{all the zeros of }H_t\text{ are real}
\quad\Longleftrightarrow\quad
t\ge\Lambda ;
\end{equation}
by de Bruijn's result, $\Lambda\le\frac12$. Since $H_0$ is, up to a
factor, the function $\Xi$, the Riemann hypothesis is equivalent to
\begin{equation}
\label{eq:RH_Lambda}
\Lambda\le 0 .
\end{equation}
Newman conjectured the opposite inequality, which Rodgers and Tao
proved \cite{RodgersTao2020}:
\begin{equation}
\label{eq:Lambda_positive}
\Lambda\ge 0 .
\end{equation}
Their argument assumes $\Lambda<0$ and studies the dynamics of the zeros
of $H_t$ for $\Lambda<t\le0$: the zeros of $H_0$ would have to be in
local equilibrium and behave like an arithmetic progression, which
contradicts the fluctuations of their spacings that follow from the
work of Montgomery \cite{Montgomery1973}. On the other hand, the
Polymath project obtained the unconditional upper bound
$\Lambda\le0.22$ \cite{Polymath2019}. Consequently,
\begin{equation}
\boxed{\Lambda=0
\quad\Longleftrightarrow\quad
\text{Riemann hypothesis}}
\end{equation}
that is, the Riemann hypothesis is equivalent to the critical value of
the flow parameter being exactly zero. This provides a dynamical
interpretation of the hypothesis: if it is true, it is only ``barely''
so, in the sense that the backward flow, with $t<0$, produces non-real
zeros.

\subsection{Relation to the semigroup used in this paper}
\label{subsec:heat_flow_relation}

In the previous sections, the fundamental object is the Euclidean
semigroup $e^{-\tau\widehat H/\hbar}$, which is contractive for a
positive self-adjoint operator. Its Mellin transform gives the complex
powers $\Gamma(s)\hbar^{s}\widehat H^{-s}$, by \eqref{H_inverse_power},
and, taking the trace when it exists, the spectral zeta function
\eqref{heat_kernel_zeta}: the zeta function appears as the Mellin
transform of a spectral evolution.

The flow \eqref{eq:heat_flow} is related to this structure in a
concrete way. With $x=e^{4u}$ and $\psi(x)=\frac12\big(\theta(x)-1\big)$,
where $\theta$ is the function of Remark~\ref{rem:gamma_half},
\[
\Phi(u)=2x^{9/4}\psi''(x)+3x^{5/4}\psi'(x),
\]
and $\theta$ is the trace of the heat kernel of the free particle on a
circle, with $x$ proportional to the Euclidean time
(Section~\ref{sec:free_k2}, \eqref{eq:circle_zeta}). Thus,
$H_0=\frac18\,\Xi(\cdot/2)$ is a Mellin-type transform of the trace of a
semigroup like those of this paper, and the de Bruijn--Newman flow
multiplies its integrand by $e^{tu^{2}}$, with $u=\frac14\ln x$. But
this deformation acts on the logarithm of the Euclidean time, not on the
Hilbert space of a quantum system. In the variable $z$, the flow is
$H_t=e^{-t\,\partial_z^{2}}H_0$, which for $t>0$ corresponds to a
backward heat equation and is not contractive; it is therefore not the
Euclidean semigroup of any Hamiltonian satisfying \textup{(H1)}. The
analogy between the two evolutions is structural, and suggests
investigating whether both can be formulated within a common
operatorial framework.

\subsection{Spectral perspective}
\label{subsec:heat_flow_perspective}

The connection becomes particularly interesting when combined with the
Berry--Keating proposal. There one seeks a self-adjoint operator whose
eigenvalues are the numbers $\gamma_n$ of the zeros
$\rho_n=\frac12+i\gamma_n$. In our construction, by contrast, the
spectral information of an operator $\widehat H$ appears through the
semigroup $e^{-\tau\widehat H/\hbar}$, whose Mellin transform generates
zeta-type functions. This provides a link between three structures,
\begin{equation}
\boxed{
\text{Hamiltonian}
\;\longrightarrow\;
\text{spectral semigroup}
\;\longrightarrow\;
\text{zeta function}
}
\end{equation}
while the de Bruijn--Newman flow provides a second, dynamical
perspective:
\begin{equation}
\boxed{
\text{heat flow}
\;\longrightarrow\;
\text{evolution of the zeros}
\;\longrightarrow\;
\text{Riemann hypothesis}
}
\end{equation}
The comparison suggests a line of research: determining whether the
representation of the zeta function by means of semigroups and path
integrals can be related more deeply to the flows that control the
distribution of its zeros, and to the statistical models of that
distribution.

\section{Future directions}
\label{sec:future}

The framework developed in this paper suggests several research
directions. Although the analysis is mainly formal, the structures that
appear connect ideas from quantum mechanics, spectral theory, and
analytic number theory, and make it possible to pose more concrete
realizations of the suggested relations.

\subsection{Operatorial realizations and Hilbert--Pólya-type programs}

A natural direction is the search for operatorial realizations whose
spectral properties reproduce structures of the Riemann zeta function.
The appearance of Mellin transforms of propagators and heat kernels
shows that Hamiltonians with arithmetic spectra generate spectral zeta
functions with the structure of a Dirichlet series, such as the
harmonic oscillator (Section~\ref{sec:harmonic_oscillator}) or the free
particle on a circle (Section~\ref{sec:free_k2}). What the
Hilbert--Pólya program requires, however, is a spectrum formed by the
$\gamma_n$ (Subsection~\ref{subsec:hilbert_polya}), and the zeta
functions built on the zeros themselves, studied by Voros
\cite{Voros2010}, are the spectral zeta functions that such an operator
would have to have.

In this context, scale-invariant Hamiltonians, such as
$\widehat H_{\mathrm{BK}}=\frac12(\widehat x\widehat p+\widehat p\widehat x)$,
are natural starting points. Studying how boundary conditions,
regularization procedures, or phase-space restrictions modify their
continuous spectrum (Section~\ref{sec:berry_keating}), as in
\cite{SierraTownsend2008,BenderBrodyMuller2017}, may clarify whether
discrete spectra related to arithmetic structures can arise.

\subsection{Heat flow and dynamics of the zeros}

Another direction concerns the role of heat kernels and diffusive
flows. The results on the de Bruijn--Newman constant
\cite{RodgersTao2020,Polymath2019} show the importance of heat
equations for understanding the dynamics of the zeros of the zeta
function (Section~\ref{sec:heat_flow}). Since the present formulation
leads naturally to representations with heat kernels and Mellin
transforms, and since $\Xi$ is obtained from the trace of the heat
kernel on a circle, it would be interesting to explore whether the
propagator structures obtained here can be related to those
descriptions of the flow, and whether spectral or path-integral
formulations offer alternative perspectives on the evolution equations
that govern the distribution of the zeros.

\subsection{Spectral traces and quantum statistical models}

Another direction consists in interpreting the heat-kernel traces that
appear in this framework as partition functions of quantum statistical
systems. In this interpretation,
\begin{equation}
Z(\beta)=\operatorname{Tr}\big(e^{-\beta\widehat H}\big),
\qquad
\beta=\tau/\hbar,
\end{equation}
plays the role of a partition function, and its Mellin transform
generates the spectral zeta function; in
\eqref{eq:zeta_partition_function}, $\Gamma(s)\zeta(s,a)$ is the Mellin
transform of the partition function of an oscillator. A different
realization is Julia's primon gas, whose single-particle states, indexed
by the primes, have energies $\ln p$. By unique factorization, the
many-particle states correspond to the integers $n$, with energies
$\ln n$, so that the partition function is the zeta function itself,
$Z(\beta)=\sum_n n^{-\beta}=\zeta(\beta)$, and the Euler product is its
factorization into bosonic modes \cite{Julia1990}. This point of view
suggests that the methods of quantum statistical mechanics and quantum
chaos may be useful for analyzing these structures, in particular
through the connections with random matrix theory, semiclassical trace
formulas, and periodic-orbit expansions
\cite{Berry1986,BerryKeating1999}.

\subsection{Outlook}

The appearance of path integrals, Mellin transforms, and heat kernels
within a single framework suggests that the analytic structures
associated with $\Gamma(s)\zeta(s)$ admit interpretations that combine
elements of quantum dynamics and spectral geometry. Although many
aspects of this picture are speculative, the formal connections
identified here indicate that the techniques of quantum mechanics and
mathematical physics may continue to contribute ideas to problems
traditionally studied in analytic number theory.

\section{Conclusion}
\label{sec:conclusion}

In this paper we have developed an operatorial representation for
expressions associated with the product $\Gamma(s)\zeta(s)$ and, more
generally, $\Gamma(s)\zeta(s,a)$, starting from the integral structure
of zeta functions and constructing Mellin transforms of the evolution
generated by a quantum Hamiltonian. This procedure is based on the
spectral functional calculus, and not on replacing a scalar integration
variable by an operator. The central idea is to keep explicit the sum
that defines the zeta function while interpreting each term as an
operatorial contribution.

The main results are the following.
\begin{enumerate}
\item The Mellin transform of the evolution group, normalized with
$(\frac{i}{\hbar}\widehat H)^{s}$, equals $\Gamma(s)(n+a)^{-s}\mathbf 1$
for every Hamiltonian satisfying the hypotheses, and its sum over $n$
gives $\Gamma(s)\zeta(s,a)\mathbf 1$, with no information about
$\widehat H$. The unnormalized transform retains this information: its
sum is proportional to $\zeta(s,a)\widehat H^{-s}$ and, when the
spectrum is discrete, its trace in the Euclidean version is
$\Gamma(s)\hbar^{s}\zeta(s,a)\zeta_{\widehat H}(s)$.
\item Each term of the series is written as an exact chain of Euclidean
kernels and, in phase space, as a formal path integral. The index $k$
identifies the term of the Dirichlet series, and $N$ is the number of
steps of the discretization. For fixed $k$, the limit $N\to\infty$
gives the path integral of the Euclidean kernel with total time
$T_k=(k+a)\tau$, and the change of variable $T=(k+a)\tau$ shows that it
is the same for every $k$ up to the factor $(k+a)^{-s}$.
\item For the free particle, the $k=2$ term is computed in closed form.
Each term converges only for $\Re(s)<\frac12$ and the series only for
$\Re(s)>1$, so the relation with $\zeta(s,a)$ requires analytic
continuation. In finite volume, on a circle, the spectral zeta function
$2(mL^{2}/2\pi^{2}\hbar^{2})^{s}\zeta(2s)$ appears.
\item For the harmonic oscillator, the Mehler kernel is obtained as the
exact limit of the discretized integral, and the spectral gap makes all
the terms and the series converge for $\Re(s)>1$. The spectral zeta
function is
\[
\zeta_{\widehat H}(s)=(\hbar\omega)^{-s}(2^{s}-1)\zeta(s),
\]
so the Riemann zeta function appears inside a spectral zeta function,
because of the arithmetic structure of the spectrum.
\item For the dilation Hamiltonian
$\widehat H_{\mathrm{BK}}=\frac12(\widehat x\widehat p+\widehat p\widehat x)$,
the real-time path integral is exact and concentrated on the classical
trajectory, and the generalized eigenfunctions $\psi_E(x)=x^{s-1}$, with
$s=\frac12+iE/\hbar$, are the kernels of the Mellin transform on the
critical line. Its spectrum is continuous and not bounded below, so the
Euclidean semigroup is unbounded and there is no spectral zeta function.
The semiclassical regularization of the $xp$ model reproduces the
smooth part of the counting formula for the Riemann zeros. These
coincidences are relevant, but they do not constitute a proven spectral
identification.
\end{enumerate}

The relation between the present construction and the zeta function
must therefore be formulated precisely. The Riemann zeta function
$\zeta(s)$, the Hurwitz zeta function $\zeta(s,a)$, and the spectral
zeta function $\zeta_{\widehat H}(s)$ are distinct objects. The
formalism developed here establishes connections between them by means
of Dirichlet series, operator evolution, and Mellin transforms, but
it does not prove that there exists a Hamiltonian whose spectrum is
exactly $\{\gamma_n\}$, nor that the path integral constructed here
resolves the Riemann hypothesis by itself. In all the cases studied,
the zeta function appears through its Dirichlet series or through
arithmetic spectra, and not through its zeros.

In this sense, the main result of the paper is structural: one obtains
a unified framework,
\begin{equation}
\begin{aligned}
&\text{Dirichlet series in }k
\;\longrightarrow\;\text{terms with the factor }(k+a)^{-s},\\[1mm]
&\text{limit }N\to\infty
\;\longrightarrow\;\text{formal path integral, common to all }k,\\[1mm]
&\text{Mellin transform}
\;\longrightarrow\;\widehat H^{-s}\text{ and, with the trace, }\zeta_{\widehat H}(s),
\end{aligned}
\end{equation}
in which these structures can be studied together.

Finally, the relation with the de Bruijn--Newman heat flow, through the
trace of the heat kernel on a circle that enters the function $\Xi$,
suggests an additional dynamical perspective. However, this relation
should be regarded as a direction for future research and not as a
proven result of the present work. Determining whether the operatorial
formalism developed here can lead to a genuine spectral realization of
the Riemann zeros is the central open problem that remains.

\end{document}